\documentclass[3p,times]{elsarticle}
\usepackage{fix-cm}

\usepackage[T1]{fontenc}
\usepackage[utf8]{inputenc}
\usepackage{amsmath,amssymb,amsfonts,amsthm,bm}
\usepackage{booktabs,multirow,array}
\usepackage{graphicx}
\usepackage{subcaption}
\usepackage{xcolor}
\usepackage{siunitx}
\usepackage{microtype}
\usepackage{placeins}
\usepackage{xurl}

\usepackage[linesnumbered,vlined,ruled]{algorithm2e}
\DontPrintSemicolon
\SetAlgoCaptionSeparator{.}
\SetAlgorithmName{ALGORITHM}{ALGORITHM}{List of Algorithms}
\SetNlSty{textnormal}{}{}
\SetAlgoNlRelativeSize{0}
\SetAlCapFnt{\small\sffamily\bfseries}
\SetAlCapNameFnt{\small\sffamily\mdseries}
\SetAlFnt{\small}
\makeatletter
\def\ps@pprintTitle{%
  \let\@oddhead\@empty
  \let\@evenhead\@empty
  \def\@oddfoot{\hbox to \textwidth{\@myfooterfont \hfill\@date}}%
  \let\@evenfoot\@oddfoot}
\renewcommand{\@algocf@pre@ruled}{}
\renewcommand{\algocf@caption@ruled}{%
  \box\algocf@capbox\kern 4pt%
  \hrule width\algocf@ruledwidth height 1.0pt depth 0pt\kern 1.8pt%
  \hrule width\algocf@ruledwidth height 0.7pt depth 0pt\kern 5pt}
\renewcommand{\@algocf@post@ruled}{%
  \kern 5pt%
  \hrule width\algocf@ruledwidth height 0.7pt depth 0pt\kern 1.8pt%
  \hrule width\algocf@ruledwidth height 1.0pt depth 0pt\relax}
\renewcommand{\algocf@Hlne}{\hrule height 1.2pt depth 0pt width .55em}
\renewcommand{\algocf@Vline}[1]{%
  \strut\par\nointerlineskip%
  \algocf@push{\skiprule}%
  \hbox{\vrule width 1.2pt%
    \vtop{\algocf@push{\skiptext}%
      \vtop{\algocf@addskiptotal #1}\Hlne}}\vskip\skiphlne%
  \algocf@pop{\skiprule}%
  \nointerlineskip}
\makeatother
\usepackage[colorlinks=true,linkcolor=blue!70!black,citecolor=blue!70!black,urlcolor=blue!70!black,plainpages=false,pdfpagelabels]{hyperref}
\newcommand{\mppinn}{\mathrm{MP\text{-}PINN}}
\newcommand{\qresh}{\mathrm{QRes\text{-}H}}
\newcommand{\bu}{\bm{u}}
\newcommand{\bx}{\bm{x}}

\begin{document}
\hypersetup{pageanchor=false}

\begin{frontmatter}

\title{Multi-Plane Decomposed Physics-Informed Neural Networks for Flow Reconstruction, Extrapolation, and PDE Solving}

\author[aff1]{Yuanzhe He}
\author[aff1]{Shijie Xu}
\author[aff1]{Yutao Zheng}
\author[aff1]{Ning Liu}
\author[aff1]{Weiwei Cai\corref{cor1}}
\ead{cweiwei@sjtu.edu.cn}
\cortext[cor1]{Corresponding author.}
\address[aff1]{School of Mechanical Engineering, Shanghai Jiao Tong University, Shanghai 200240, China}

\begin{abstract}
Physics-informed neural networks (PINNs) embed governing equations into mesh-free residuals for sparse flow assimilation and forward partial differential equation (PDE) solving, yet global coordinate networks often blur small eddies and drift in phase outside the observation window. Localized feature grids improve spatial capacity, but bilinear grids lose interior pure second derivatives, single-scale fine grids yield stiff curvature operators, and nested automatic differentiation (AD) incurs substantial overhead. We propose \emph{Multi-Plane Decomposed Physics-Informed Neural Networks} ($\mppinn$), representing fields on unwarped $C^2$ cubic B-spline planes decoded by compact quadratic-residual (QRes) blocks and differentiated analytically in one forward pass ($C^2$-Jet). Guided by a local spectral-conditioning and direct-curvature analysis, $\mppinn$ adapts to three regimes: orthogonal $\mathrm{SO}(C)$ latent temporal flows for out-of-window forecasting of oscillatory wakes (Class~I), nonperiodic space--time multi-plane decompositions for within-window reconstruction of transients and turbulence (Class~II), and multiscale spline pyramids for data-free forward PDEs (Class~III).

Across five benchmarks, Class~I lowers out-of-window velocity forecast errors to $0.392\%$ on an isothermal wake and $6.21\%$ on a heated wake under a simplified constant-property effective prior, remaining stable on Case~2 under $2\%\text{--}5\%$ noise. For within-window withheld-frame turbulence reconstruction, Class~II lowers velocity and vorticity errors across all $50$ paired 2D comparisons and reaches $10.51\%$ and $8.35\%$ 3D velocity errors ($0.1\%$ and $1.0\%$ sensing) in $0.51\text{--}0.56\,\mathrm{h}$. On four data-free forward PDEs, Class~III averages $3.01\%$ error with $8.08\text{--}14.04\times$ matched-optimizer projected speedups over uncompiled AD.
\end{abstract}


\end{frontmatter}
\hypersetup{pageanchor=true}

\section{Introduction}
\label{sec:intro}

Reconstructing dynamically consistent velocity, pressure, and scalar fields from sparse Eulerian measurements is central to experimental fluid mechanics, variational data assimilation, and non-intrusive flow diagnostics~\cite{foures2014assimilation,mons2016assimilation,manohar2018sensors,callaham2019sparse,brunton2020arfm}. In limited-access diagnostics (such as sparse or subsampled particle image velocimetry [PIV], hot-wire anemometry, and pointwise or planar thermometry), measurements often cover only $0.1\%\text{--}2.0\%$ of spatial nodes while pressure and viscous stress gradients remain unmeasured~\cite{dekat2012pressure,vanoudheusden2013pressure}. Physics-informed neural networks (PINNs)~\cite{raissi2019pinn,karniadakis2021pim,cuomo2022sciml} address such inverse and forward problems by penalizing strong-form Navier--Stokes and scalar-transport residuals directly at collocation points~\cite{raissi2020hfm,jin2021nsfnets,cai2021pinnsfluid,cai2021heat,sun2020bayesian,eivazi2022rans}, with extensions to tasks such as spatiotemporal super-resolution~\cite{ren2023physr}, physics-conditioned diffusion~\cite{shu2023pidm}, sparse reactive flames~\cite{yadav2025rfpinn}, model-misspecification correction~\cite{zou2024misspec}, and multi-head priors~\cite{zou2025multihead}.

The central idea of this work is simple: rather than forcing a single global coordinate network to represent all spatial and temporal scales simultaneously, we anchor the flow representation on low-rank two-dimensional feature planes interpolated by smooth cubic B-splines and decoded by a lightweight nonlinear network. Assigning degrees of freedom to local spline knots allows nearby control points to resolve sharp shear layers and vortices directly without global spectral smoothing. At the same time, cubic B-splines possess continuous second derivatives across cell boundaries, enabling viscous diffusion terms ($\nu\Delta\bu$) and other axial second-order PDE operators to be propagated analytically in a single forward pass without building nested automatic-differentiation (AD) graphs. Because periodic vortex shedding, broadband turbulence, and data-free boundary-value PDEs obey distinct temporal and boundary physics, we pair this smooth spline-plane backbone with regime-matched temporal and multiscale structures so that each physical setting is solved within its proper scope.

Existing neural solvers and reduced-order models illustrate why spatial locality, second-order smoothness, and temporal structure must be designed together. Global coordinate multilayer perceptrons (MLPs) often suffer from spectral bias toward low frequencies~\cite{rahaman2019spectral,jacot2018ntk,wang2022ntk} alongside training pathologies such as gradient imbalance, causal stiffness, and ill-conditioned loss landscapes~\cite{wang2021gradient,krishnapriyan2021failure,wang2024causality,rathore2024landscape,hao2024pinnacle}. Building on standard PINNs~\cite{raissi2019pinn}, architectural extensions such as adaptive activations~\cite{jagtap2020adaptive}, quadratic residual networks (QRes)~\cite{bu2021qres}, sinusoidal networks (SIREN)~\cite{sitzmann2020siren}, random Fourier features (RFF-PINN)~\cite{tancik2020fourier,wang2021eigenvector}, first-layer sinusoidal PINNs (FLS-PINN)~\cite{wong2024sinusoidal}, PirateNets~\cite{wang2025piratenets}, and variable-scaling PINNs~\cite{ko2025vspinn}, among others, can improve high-frequency representation; yet when physical time $t$ enters aperiodic coordinate layers without structural periodicity~\cite{dong2021periodic}, forecasts tend to drift rapidly once sensor supervision ends ($29\%\text{--}70\%$ out-of-window error for the tested aperiodic coordinate baselines in Tables~\ref{tab:f1_s12}--\ref{tab:f2_s9}). Neural ODEs~\cite{chen2018neuralode,rubanova2019latentode,sholokhov2023pinode} and parametric operator surrogates~\cite{gao2021phygeonet,sun2020surrogate,lu2021deeponet,wang2021pideeponet,li2021fno,li2024blood} primarily target latent dynamics or multi-trajectory ensembles rather than single-instance sparse assimilation.

Classical modal reduced-order models (ROMs) take a different approach: proper orthogonal decomposition (POD)~\cite{sirovich1987pod,everson1995gappy}, dynamic mode decomposition (DMD)~\cite{schmid2010dmd,kutz2016dmdbook}, and related modal or sparse-identification methods~\cite{taira2017modal,rowley2017arfm,brunton2016sindy,erichson2020shallow} extrapolate clean oscillations at minimal cost. However, in their standard data-driven formulations, they do not enforce governing PDE residuals across wide sensor gaps, and historical cross-validation over modal rank can select an unstable discrete eigenvalue that diverges during forecasting (Section~\ref{sec:res_f2}).

Localized and tensor-factorized grids offer a promising alternative by replacing global coordinate layers with spatially indexed parameters. Multi-resolution hash encodings~\cite{muller2022instant} and factorized radiance planes (e.g., TensoRF~\cite{chen2022tensorf}, K-Planes~\cite{fridovichkeil2023kplanes}, and HexPlane~\cite{cao2023hexplane}) have inspired physics-informed grid methods including $C^1$ Hermite Spline-PINNs~\cite{wandel2022splinepinn}, finite-difference hash PINNs~\cite{huang2024hash}, multigrid PIXEL~\cite{kang2023pixel}, domain-decomposed FBPINNs~\cite{moseley2023fbpinn}, Separable PINNs (SPINN)~\cite{cho2023separable}, and spline Kolmogorov--Arnold networks~\cite{shukla2024pikan,wang2024kinn}. In parallel, derivative overhead has been reduced through strategies such as finite-difference hybrids~\cite{chiu2022canpinn,sharma2022dtpinn}, Taylor-mode AD~\cite{griewank2008evaluating,bettencourt2019taylor}, forward Laplacian propagation~\cite{li2024forwardlaplacian}, and stochastic Taylor estimators~\cite{shi2024stde}, while factorized space--time grids have also accelerated applications such as 4D background-oriented Schlieren tomography~\cite{he2026bost}.

A natural question is how to retain the spatial locality and compactness of factorized feature grids while evaluating strong-form viscous PDEs accurately and efficiently. Directly deploying standard feature planes on viscous PDEs runs into three concrete numerical obstacles: (i)~piecewise bilinear ($C^0$) grids have discontinuous slopes across cell edges and zero pure second derivatives inside cells, removing direct grid-level viscous curvature; (ii)~refining a single grid increases second-derivative operator stiffness at rate $O(R^4)$ while leaving unsampled cells without direct sensor gradients; and (iii)~differentiating multi-plane hierarchies twice via nested reverse-mode AD builds costly double-backward graphs.

To overcome these obstacles, we develop \emph{Multi-Plane Decomposed Physics-Informed Neural Networks} ($\mppinn$), combining unwarped $C^2$ uniform cubic B-spline planes~\cite{deboor2001splines}, compact two-bias QRes decoders, smoothness or total-variation (TV) plane regularization~\cite{rudin1992tv}, and an analytical second-order Taylor-mode derivative engine ($C^2$-Jet) that propagates values, first derivatives, and pure axial second derivatives in one forward pass. Guided by a local linearized kernel analysis of spline support, direct versus indirect curvature, and multiscale conditioning (Section~\ref{sec:ntk_analysis}), $\mppinn$ is instantiated in three task-specific configurations with explicit physical boundaries (Table~\ref{tab:three_tasks}, Figure~\ref{fig:arch}):
\begin{enumerate}\setlength{\itemsep}{2pt}\setlength{\topsep}{3pt}
\item \textbf{Out-of-window forecasting of oscillatory wakes (Class~I):} Two-level spatial spline planes are modulated in time by an orthogonal matrix-exponential flow $\mathbf{R}(t)=\exp(\tau\mathbf{A})$ initialized from historical sensor spectra. Preserving latent feature norms prevents amplitude blow-up or decay during long-horizon wake extrapolation, while nonperiodic wake startup marks the natural boundary of this periodic prior.
\item \textbf{Within-window sparse reconstruction of transients and turbulence (Class~II):} Nonperiodic space--time cubic B-spline planes (and multi-resolution 4D disjoint plane pairs in 3D+t) reconstruct developing startup flow and withheld intermediate frames in 2D and 3D turbulence from sparse sensors without assuming temporal periodicity.
\item \textbf{Data-free forward PDE solving (Class~III):} Tapered coarse-to-fine cubic B-spline pyramids couple global boundary propagation on coarse grids with local continuous curvature on fine grids when no interior observations are available.
\end{enumerate}

We evaluate these three regimes across five benchmarks while keeping the conclusions strictly aligned with what each task tests. On oscillatory wakes, Class~I lowers out-of-window forecast velocity error to $0.392\%$ on the isothermal cylinder wake (Case~1) and $6.21\%$ on a variable-density heated channel wake assimilated under an intentionally simplified constant-property effective transport prior (Case~2), maintaining its margin over harmonic coordinate baselines under $2\%\text{--}5\%$ Gaussian sensor noise. On 2D pseudospectral turbulence (Case~3) and 3D Johns Hopkins Turbulence Database (JHTDB) isotropic turbulence~\cite{li2008jhtdb,perlman2007jhtdb} (Case~4), where observations sample even frames and evaluation scores withheld odd frames within the window, Class~II consistently reduces velocity and vorticity reconstruction errors relative to coordinate baselines while clarifying the trade-off between bulk velocity accuracy and high-wavenumber spectral retention. Finally, on four boundary- and initial-value PDEs without interior data (Case~5), Class~III achieves a $3.01\%$ four-task mean error at $8.08\text{--}14.04\times$ matched-optimizer projected speedups over uncompiled AD, and controlled $C^0$ versus $C^2$ ablations align with the direct-curvature mechanism.

Section~\ref{sec:method} presents the governing equations, $\mppinn$ formulation, analytical $C^2$-Jet propagation, and spectral-conditioning analysis; Section~\ref{sec:benchmarks} details the five benchmark setups; Sections~\ref{sec:results} and~\ref{sec:scope} report sparse flow assimilation and forward-PDE results; Section~\ref{sec:discussion} discusses physical boundaries, practical trade-offs, and limitations; and Section~\ref{sec:conclusions} summarizes conclusions, with supplementary ablations and mathematical derivations in \ref{sec:appendix}--\ref{sec:appendix_proofs}.

\section{Mathematical Formulation and Methodology}
\label{sec:method}

\subsection{Governing Equations and Problem Statement}
\label{sec:governing}

We consider unsteady incompressible and thermally varying viscous fluid flows on a bounded spatial domain $\Omega \subset \mathbb{R}^d$ ($d \in \{2,3\}$) over $[t_0, t_{\mathrm{end}}]$. In dimensionless or reference-scaled form, the incompressible Navier--Stokes equations governing velocity $\bu(\bx,t)$ and pressure $p(\bx,t)$ are
\begin{align}
\nabla \cdot \bu &= 0, \label{eq:continuity} \\
\frac{\partial \bu}{\partial t} + \alpha (\bu \cdot \nabla)\bu + \nabla p - \nu \Delta \bu &= \bm{f}(\bx,t), \label{eq:momentum}
\end{align}
where $\alpha=1$ and $\nu = 1/Re$ for constant-property isothermal flows (Cases~1, 3, and~4), with $\bm{f}=\mathbf{0}$ except forced Kolmogorov flow in Case~3 ($\bm{f}=(\sin(4y),0)^\top - 0.1\,\bu$).

Two deliberate physical approximations enter the inverse benchmarks to reflect realistic diagnostic conditions. First, Case~2 uses variable-density low-Mach heated wake data in the confined German Research Foundation (DFG~2D-2) channel~\cite{schaefer1996benchmark} ($T\in[300.0, 942.7]\,\mathrm{K}$, density ratio $3.14$). To evaluate sparse assimilation under physical model misspecification, all neural models enforce an intentionally simplified \emph{constant-property effective transport prior}: Eqs.~\eqref{eq:continuity}--\eqref{eq:momentum} with $\bm{f}=\mathbf{0}$ and $\nu=\nu_{\mathrm{eff}}=U_0L_{\mathrm{ref}}\hat{\nu}$, coupled with passive advection--diffusion energy transport,
\begin{equation}
\frac{\partial T}{\partial t} + \alpha (\bu \cdot \nabla)T - \kappa_{\mathrm{eff}} \Delta T = 0,
\label{eq:energy}
\end{equation}
where $\kappa_{\mathrm{eff}}=U_0L_{\mathrm{ref}}\hat{\kappa}$ and dimensionless parameters $(\alpha,\hat{\nu},\hat{\kappa})$ are learned jointly~\cite{zou2024misspec}. Historical output scales ($L_{\mathrm{ref}}=2.19\,\mathrm{m}$, historical RMS speed $U_0=\sqrt{\mathrm{mean}(u^2+v^2)}$, $T_{\mathrm{center}}$, $T_{\mathrm{scale}}$) normalize residuals by $U_0/L_{\mathrm{ref}}$, $U_0^2/L_{\mathrm{ref}}$, and $T_{\mathrm{scale}}U_0/L_{\mathrm{ref}}$ while outputting physical $(u,v,p,T)$ with kinematic pressure scaled by $U_0^2$. Second, in Case~4 (3D JHTDB forced isotropic turbulence at $\nu=1.85\times 10^{-4}$), because the low-wavenumber forcing field is unavailable at collocation points, all neural models enforce the unforced ($\bm{f}=\mathbf{0}$) Navier--Stokes prior with $\lambda_{\mathrm{PDE}}=10^{-3}$.

Across the benchmarks, the inverse and forward tasks fall into three distinct protocols. In wake forecasting (Cases~1 and~2), sparse Eulerian observations $\mathcal{D}_{\mathrm{obs}} = \{(\bx_i, t_j, \bm{y}^{\mathrm{obs}}_{i,j})\}$ are provided over a historical window $[t_0, t_H]$ to reconstruct $[t_0,t_H]$ and extrapolate beyond $t_H$. In temporally aperiodic turbulence (Cases~3 and~4), sparse sensors sample only even frames to reconstruct the withheld odd frames ($24$ interpolated interior frames plus $1$ terminal one-step frame in Case~3; $22$ plus $1$ in Case~4). In forward PDE solving (Case~5, Section~\ref{sec:scope}), no interior observations are given ($\mathcal{D}_{\mathrm{obs}}=\emptyset$), and boundary conditions (BCs), initial conditions (ICs), and PDE residuals determine the field. Pressure $p$ is unobserved in all inverse cases and coupled solely through Eq.~\eqref{eq:momentum} (gauge-fixed at $p(0.5,0.5)=0$ in the Case~5 cavity).

Primary accuracy in Cases~1--4 is the mean framewise discrete relative $L_2$ error over unweighted spatial nodes,
\begin{equation}
E_{\bu} = \frac{1}{|\mathcal{T}_{\mathrm{eval}}|} \sum_{t \in \mathcal{T}_{\mathrm{eval}}} \frac{\|\hat{\bu}(\cdot, t) - \bu^{\mathrm{ref}}(\cdot, t)\|_2}{\|\bu^{\mathrm{ref}}(\cdot, t)\|_2},
\label{eq:rel_l2}
\end{equation}
defined analogously for vorticity $E_{\omega_z}$ and Kelvin temperature $E_{T,\mathrm{abs}}$, while Case~5 uses the global discrete relative $L_2$ error $\|\hat{\bm{y}}-\bm{y}^{\mathrm{ref}}\|_2/\|\bm{y}^{\mathrm{ref}}\|_2$. Because ambient temperature near $300\,\mathrm{K}$ dilutes absolute Kelvin error in Case~2, we also report the \emph{temperature-anomaly relative $L_2$ error},
\[
E_{T,\mathrm{anom}} = \frac{1}{|\mathcal{T}_{\mathrm{eval}}|} \sum_{t \in \mathcal{T}_{\mathrm{eval}}} \frac{\|\hat{T}(\cdot, t) - T^{\mathrm{ref}}(\cdot, t)\|_2}{\|T^{\mathrm{ref}}(\cdot, t) - T_{\mathrm{center}}\|_2},
\]
alongside framewise $\mathrm{RMSE}/T_{\mathrm{scale}}$ using fixed historical temperature scales ($T_{\mathrm{center}}=311.2\,\mathrm{K}$, $T_{\mathrm{scale}}=28.1\,\mathrm{K}$ in periodic/noisy runs; $310.9\,\mathrm{K}$ and $28.3\,\mathrm{K}$ in startup).

To assess multiscale flow fidelity beyond bulk velocity norms, we additionally evaluate vorticity Pearson correlation $r(\omega_z)$ ($\omega_z=\partial_x v-\partial_y u$), far-wake endpoint RMS retention over $2{,}337$ downstream nodes in Case~2, and bandwise $\log_{10}$ 2D Fourier-shell spectral RMSE in Cases~3 and~4:
\begin{equation}
\begin{aligned}
\mathrm{RMSE}_{\mathrm{spec}}^{(\mathrm{C3})}(k_1, k_2) &= \sqrt{\frac{1}{k_2 - k_1 + 1}\sum_{k=k_1}^{k_2} \Big(\log_{10}\frac{\max(\bar{E}_{\mathrm{pred}}(k), 10^{-16})}{\max(\bar{E}_{\mathrm{true}}(k), 10^{-16})}\Big)^2}, \\
\mathrm{RMSE}_{\mathrm{spec}}^{(\mathrm{C4})} &= \sqrt{\frac{1}{39}\sum_{k=10}^{48} \Big(\log_{10}\frac{\max(E_{\mathrm{pred}}(k), 10^{-30})}{\max(E_{\mathrm{DNS}}(k), 10^{-30})}\Big)^2}.
\end{aligned}
\label{eq:spec_rmse}
\end{equation}
In Case~3 (periodic $128^2$ grid), $\bar{E}(k)$ sums $0.5(|\hat{u}|^2+|\hat{v}|^2)/128^4$ over unwindowed FFT shells $k\in\{1,\dots,32\}$, averaged across the $25$ withheld odd frames (primary band $k=8\text{--}28$ below the dealiasing cutoff $k_{\max}=42$). In Case~4 ($128^2$ $z=\pi/8$ midplane at $t=0.46\,\mathrm{s}$), mean-subtracted $(u,v,w)$ is multiplied by a separable 2D Hann window $W$, normalized by $\mathrm{mean}(W^2)$, and summed over shells $k\in\{1,\dots,48\}$. Table~\ref{tab:three_tasks} summarizes the $\mppinn$ configurations across all five benchmarks.

\begin{table}[!hbp]
\centering
\caption{Summary of evaluated $\mppinn$ architectural and discretization configurations across Cases~1--5. All five primary configurations unify unwarped $C^2$ cubic B-splines, two-bias QRes decoders (coordinate-augmented across unsteady fluid Cases~1--4; pure multiplane features without direct coordinate skip in Case~5), and analytical $C^2$-Jet differentiation (Section~\ref{sec:c2_jet}). Procedures appear in Algorithms~\ref{alg:class1}--\ref{alg:class3}.}
\label{tab:three_tasks}
{\fontsize{7.4}{8.8}\selectfont
\setlength{\tabcolsep}{2.5pt}
\renewcommand{\arraystretch}{1.12}
\begin{tabular}{>{\raggedright\arraybackslash}p{2.30cm}>{\raggedright\arraybackslash}p{2.05cm}>{\raggedright\arraybackslash}p{3.45cm}>{\raggedright\arraybackslash}p{2.80cm}>{\raggedright\arraybackslash}p{3.00cm}>{\raggedright\arraybackslash}p{1.80cm}}
\toprule
Class / Case & Interpolation \& Normalization & Grid / Plane Factorization & Decoder & PDE Operator \& Regularization & Parameters (Algorithm) \\
\midrule
\textbf{Class~I} (Case~1): Isothermal Wake & Replicated-edge $C^2$ cubic B-spline; unwarped + $[-1,1]^2$ coords & 2-level 2D planes $(20{\times}12,\allowbreak 40{\times}24)$, $C_{\mathrm{dc}}{=}12, C_{\mathrm{dyn}}{=}24$ + shared $\mathrm{SO}(C)$ $\exp(\tau\mathbf{A})$ + $\bm{r}(t)$ ($98$ in) & 4-block (1 in + 3 hid.), width-160 two-bias QRes ($u,v,p$) & 2D incompressible NS ($\nu=0.01$, $\lambda_{\mathrm{PDE}}=10^{-2}$, no $\partial_{tt}$); squared-$L_2$ smoothness ($\lambda_{\mathrm{TV}}=10^{-4}$) & $230.5\mathrm{k}$ (Algorithm~\ref{alg:class1}) \\
\midrule
\textbf{Class~I} (Case~2): Periodic \& Noisy Wake & Replicated-edge $C^2$ cubic B-spline; unwarped + $[-1,1]^2$ coords & 2-level 2D planes $(24{\times}8,\allowbreak 48{\times}16)$, $C_{\mathrm{dc}}{=}12, C_{\mathrm{dyn}}{=}24$ + shared $\mathrm{SO}(C)$ $\exp(\tau\mathbf{A})$ + $\bm{r}(t)$ ($98$ in) & 4-block (1 in + 3 hid.), width-160 two-bias QRes ($u,v,p,T$) & Approx.\ 2D NS + passive $T$ (learned $\alpha,\hat{\nu},\hat{\kappa}$, $\lambda_{\mathrm{PDE}}=10^{-4}$, no $\partial_{tt}$); squared-$L_2$ smoothness ($\lambda_{\mathrm{TV}}=10^{-4}$) & $222.0\mathrm{k}$ (Algorithm~\ref{alg:class1}) \\
\midrule
\textbf{Class~II} (Case~2): Startup Transient & Replicated-edge $C^2$ cubic B-spline; unwarped + $[-1,1]^3$ coords & 2-level nonperiodic $xy,xt,yt$ $(24,8,25)$/\allowbreak$(48,16,50)$, $C_\ell{=}12$, Hadamard ($72$ ch.) + $3$ coords ($75$ in) & 4-block (1 in + 3 hid.), width-160 two-bias QRes ($u,v,p,T$) & Approx.\ 2D NS + passive $T$ (learned $\alpha,\hat{\nu},\hat{\kappa}$, $\lambda_{\mathrm{PDE}}=10^{-4}$, no $\partial_{tt}$); squared-$L_2$ smoothness ($\lambda_{\mathrm{TV}}=10^{-4}$); Eq.~\eqref{eq:lin_extrap} / persistence & $239.0\mathrm{k}$ (Algorithm~\ref{alg:class2}) \\
\midrule
\textbf{Class~II} (Case~3): 2D Turbulence & Uniform cardinal cubic B-spline; unwarped (periodic $xy$, clamped $t$) + periodic coords & \emph{QRes-sized:} $xy$ ($40^2$), $xt,yt$ ($40{\times}25$), $C_P{=}32$; \emph{Higher-res.:} $xy$ ($56^2$), $xt,yt$ ($56{\times}25$), $C_P{=}32$; Hadamard ($96$ ch.) + $5$ coords & 3-block (1 in + 2 hid.), width-88 two-bias QRes ($u,v,p$) & 2D incompressible NS ($\lambda_{\mathrm{PDE}}=0.01$, no $\partial_{tt}$); squared-$L_2$ smoothness ($\lambda_{\mathrm{TV}}=10^{-4}$ [$40^2$], $10^{-3}$ [$56^2$]) & $164.7\mathrm{k}$ ($40^2$) / $239.5\mathrm{k}$ ($56^2$) (Algorithm~\ref{alg:class2}) \\
\midrule
\textbf{Class~II} (Case~4): 3D Turbulence & Replicated-edge $C^2$ cubic B-spline; unwarped + $[-1,1]^4$ coords & 3-level 4D disjoint plane pairs $(10,12,24)$/\allowbreak$(20,24,16)$/\allowbreak$(40,46,12)$ ($156$ ch.) + $4$ coords & 5-block (1 in + 4 hid.), width-256 two-bias QRes ($u,v,w,p$) & Unforced 3D NS ($\nu=1.85\times 10^{-4}$, $\lambda_{\mathrm{PDE}}=10^{-3}$, no $\partial_{tt}$); normalized $L_1$ spatial TV ($\lambda_{\mathrm{TV}}=10^{-4}$) & $791.7\mathrm{k}$ (Algorithm~\ref{alg:class2}) \\
\midrule
\textbf{Class~III} (Case~5): Forward PDEs & $C^2$ cubic B-spline; unwarped ($[0,1]$), no coord.\ skip & \emph{2D:} tapered grids $(R_\ell,C_\ell)\in\{(8,24),\allowbreak (16,20),\allowbreak (32,16),\allowbreak (64,12)\}$ ($72$ ch.); \emph{4D:} 3-level disjoint plane pairs $(6,24),\allowbreak (12,16),\allowbreak (20,12)$ ($156$ ch.) & 4-block (1 in + 3 hid.), width-128 unified two-bias QRes ($u$ or $u,v,p$) & Pure-axis 2nd-order PDEs (no mixed $\partial_{x_i x_j}$); no plane TV; $5\times$ plane LR; optional Triton fused kernel verified in Sec.~\ref{sec:scope} & $190.1\mathrm{k}$ (2D) / $190.3\mathrm{k}$ (cav.) / $187.2\mathrm{k}$ (4D) (Algorithm~\ref{alg:class3}) \\
\bottomrule
\end{tabular}}
\end{table}

\subsection{History-Only Continuous Spectral Frequency Identification}
\label{sec:freq_init}

When an oscillatory wake is observed over a finite historical window $[t_0, t_H]$ ($N_t$ snapshots spaced by $\Delta t$, span $T_{\mathrm{span}} = t_H - t_0$), standard discrete Fourier transform (DFT) bins are separated by $\Delta f = 1/(N_t\Delta t)$. Rounding the dominant vortex-shedding frequency to the nearest DFT bin accumulates substantial phase error during long-horizon extrapolation: on Case~1 ($T_{\mathrm{DFT}}=9.90\,\mathrm{s}$), the DFT peak lands at $1.269\,\mathrm{rad/s}$ instead of $\approx 1.065\,\mathrm{rad/s}$ ($\approx 117^\circ$ phase drift over $10\,\mathrm{s}$), and on Case~2 ($T_{\mathrm{DFT}}=2.00\,\mathrm{s}$) it lands at $25.13\,\mathrm{rad/s}$ instead of $\approx 25.65\,\mathrm{rad/s}$ ($\approx 60^\circ$ drift over $2\,\mathrm{s}$).

To remove bin-quantization drift before neural training without enforcing integer harmonics, we identify $K=6$ continuous off-grid angular frequencies $\{\omega_{k,0}\}_{k=1}^{K}$ strictly on $t\le t_H$ via greedy \emph{multi-frequency orthogonal matching pursuit} (MF-OMP) with Rayleigh mode separation $\Delta f_{\min} = 1/T_{\mathrm{span}}$ (using historical $(u,v)$ in Case~1 and $(u,v,T)$ in Case~2 Class~I, while harmonic controls use velocity-only initialization; the Class~I collocation horizon is $t_{\mathrm{cut}} := t_H + \Delta t$, Table~\ref{tab:benchmarks}). On normalized historical sensor series $\{y_{i,c}(t_j)\}$, the single-frequency detrended residual diagnostic is
\begin{equation}
J(f) = \frac{\sum_{i=1}^{N_s}\sum_{c} \min_{\bm{\beta}_{i,c}} \sum_{j=1}^{N_t} \left( y_{i,c}(t_j) - \bm{\phi}_f(t_j)^\top \bm{\beta}_{i,c} \right)^2}{\sum_{i=1}^{N_s}\sum_{c} \sum_{j=1}^{N_t} \left( y_{i,c}(t_j) - \bar{y}_{i,c} \right)^2},
\label{eq:freq_scan}
\end{equation}
with $\bm{\phi}_f(t) = [1,\, 2(t-t_0)/T_{\mathrm{span}}-1,\, \cos(2\pi f(t-t_0)),\, \sin(2\pi f(t-t_0))]^\top$ and $f^* = \arg\min_f J(f)$. Velocity-only $J(f^*)$ separates periodic wakes ($5.21\%\text{--}5.64\%$ in Case~1; $6.66\%\text{--}7.11\%$ in Case~2 periodic) cleanly from developing startup flow ($48.28\%\text{--}48.65\%$ in Case~2 startup, motivating the nonperiodic Class~II representation). MF-OMP searches a logarithmic-and-linear candidate grid across the resolved Nyquist frequency band, masks a $\Delta f_{\min}$ neighborhood around each selected peak, and refines the frequencies jointly via nonlinear least squares on $t\le t_H$. The sorted frequencies $\{\omega_{k,0}\}$ seed the skew-symmetric generator $\mathbf{A}\in\mathfrak{so}(C_{\mathrm{dyn}})$, which refines freely during training; on four of the six Case~2 layouts, one mode settles at the lower frequency bound $f_{\min}$ to accommodate slow background drift (Section~\ref{sec:res_f2}).

\subsection{Cubic B-Spline Feature Planes and Orthogonal \texorpdfstring{$\mathrm{SO}(C)$}{SO(C)} Temporal Flow}
\label{sec:multiplane}

\begin{figure}[!tbp]
\centering
\includegraphics[width=\linewidth,height=0.72\textheight,keepaspectratio]{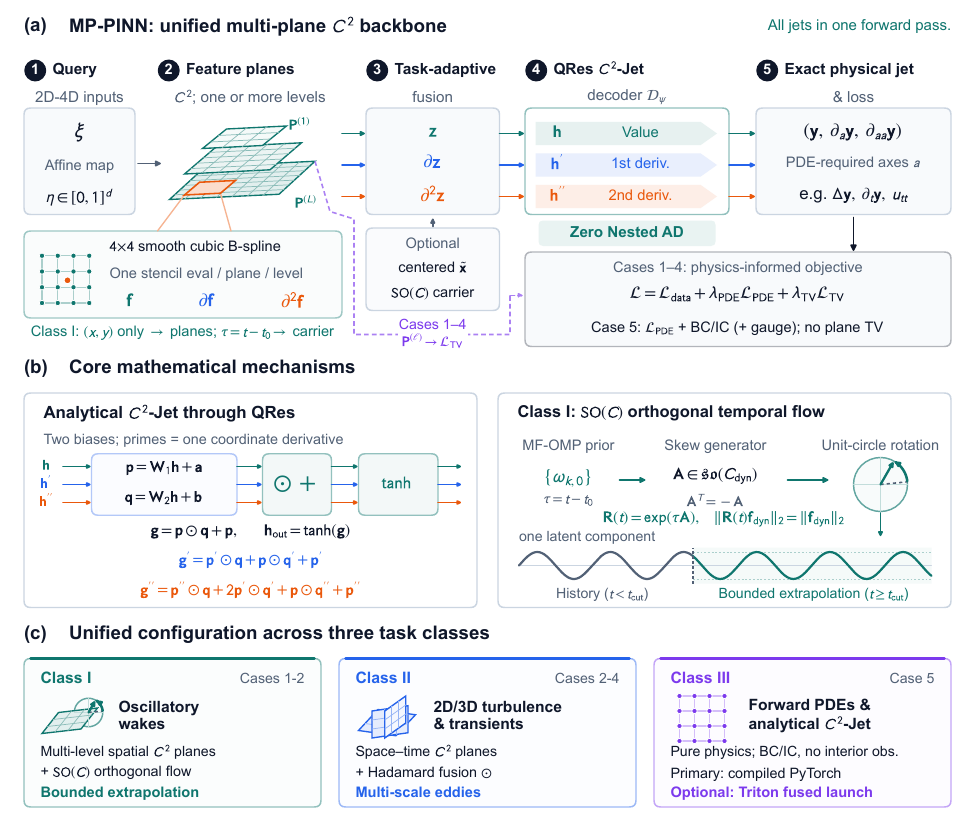}
\caption{$\mppinn$ architecture, core mechanisms, and task configurations. (a)~Unified multiplane $C^2$ backbone computing field values and derivatives in one forward pass: (1)~affine normalization $\bm{\xi}\mapsto\boldsymbol{\eta}\in[0,1]^d$; (2)~$4\times 4$ cubic B-spline sampling across $L$ plane levels emitting $(\bm{f},\partial\bm{f},\partial^2\bm{f})$; (3)~task-matched fusion (Class~I $\mathrm{SO}(C)$ modulation, Class~II space--time Hadamard products, Class~III disjoint pyramids, Eq.~\eqref{eq:mrmp_pyr}); (4)~two-bias QRes jet propagation without nested AD; and (5)~composite physics loss (with plane TV in Cases~1--4 and BC/IC+PDE in Case~5). (b)~Left: analytical $C^2$-Jet recurrence through one QRes block (Eqs.~\eqref{eq:qres_jet}--\eqref{eq:tanh_jet}). Right: Class~I $\mathrm{SO}(C)$ orthogonal flow $\mathbf{R}(t)=\exp(\tau\mathbf{A})$ seeded by MF-OMP frequencies ($t\le t_H$), ensuring norm-preserving latent evolution past $t_{\mathrm{cut}}$ (Eq.~\eqref{eq:so2_rot}). (c)~Summary of Classes~I--III (Table~\ref{tab:three_tasks}).}
\label{fig:arch}
\end{figure}

To evaluate viscous diffusion ($\nu\Delta\bu$) and thermal conduction ($\kappa_{\mathrm{eff}}\Delta T$) directly in primitive variables $(u,v[,w],p[,T])$ with continuous second derivatives across cell boundaries, we represent fields on uniform cubic B-spline grids (only aperiodic Case~1 standard PINN/QRes baselines use a streamfunction; Table~\ref{tab:three_tasks}, Figure~\ref{fig:arch}). Piecewise bilinear ($C^0$) grids have linear profiles inside each cell, so their pure second derivatives vanish everywhere in open cell interiors. By contrast, uniform cubic B-spline grids~\cite{deboor2001splines} provide continuous values, slopes, and curvatures ($C^2$ continuity) across all interior cell boundaries, allowing localized grid control points to represent sharp vortices while supporting direct second-order PDE evaluation. Physical coordinates map affinely to unit-interval spline coordinates $\eta_a=(x_a-x_{a,\min})/(x_{a,\max}-x_{a,\min})\in[0,1]$ and centered decoder coordinates $\tilde{x}_a=2\eta_a-1\in[-1,1]$, preserving constant Jacobians without coordinate warping. On each plane $\mathbf{P}\in\mathbb{R}^{C_P\times R_1\times R_2}$ with continuous grid indices $g_1 = i_0 + s_1$ and $g_2 = j_0 + s_2$ ($i_0,j_0\in\mathbb{Z}$, $s_1,s_2\in[0,1)$), 16-neighbor tensor-product uniform cubic B-spline interpolation uses the 1D basis weights
\begin{equation}
\begin{aligned}
w_0(s) &= \frac{(1-s)^3}{6}, & w_1(s) &= \frac{3s^3 - 6s^2 + 4}{6}, \\
w_2(s) &= \frac{-3s^3 + 3s^2 + 3s + 1}{6}, & w_3(s) &= \frac{s^3}{6},
\end{aligned}
\label{eq:bspline}
\end{equation}
to evaluate
\begin{equation}
\mathcal{S}_{\mathrm{B3}}(\mathbf{P};\, \eta_1, \eta_2) = \sum_{a=-1}^{2} \sum_{b=-1}^{2} w_{a+1}(s_1)\, w_{b+1}(s_2)\, \mathbf{P}[:, i_0+a,\, j_0+b].
\label{eq:plane_sample}
\end{equation}
Boundary indexing follows domain geometry: Cases~1, 2, and~4 use $g_a=(R_a-1)\eta_a$ with replicated boundary control points (endpoint weights $(5/6,1/6)$); Case~3 uses periodic indexing $g_a = R_a\eta_a \bmod R_a$ along $(x,y)$ and shifted interior indexing $g_a=(R_a-3)\eta_a+1$ along $t$ (also used on all axes in Case~5 with boundary clamping/replication). Controlled Case~5 $C^0$ ablations replace $\mathcal{S}_{\mathrm{B3}}$ with the four-neighbor bilinear operator $\mathcal{S}_{\mathrm{B1}}$ under reverse-mode AD to test the direct-curvature mechanism (Section~\ref{sec:ntk_analysis}).

For oscillatory wakes (Class~I), feeding raw time $t$ into unconstrained coordinate layers tends to cause forecast drift once sensor supervision ends at $t_H$. Instead, we keep the spatial spline planes independent of $t$ and evolve dynamic latent channels through a norm-preserving orthogonal rotation on $\mathrm{SO}(C_{\mathrm{dyn}})$ (Figure~\ref{fig:arch}(b), right), extending single-frequency periodic embeddings~\cite{dong2021periodic} to coupled multi-frequency oscillations. Projecting a trainable matrix $\mathbf{M}\in\mathbb{R}^{C_{\mathrm{dyn}}\times C_{\mathrm{dyn}}}$ onto the skew-symmetric matrix $\mathbf{A}$ gives, at $\tau := t-t_0$,
\begin{equation}
\begin{aligned}
\mathbf{A} &= \frac{1}{2}\big(\mathbf{M} - \mathbf{M}^\top\big) \in \mathfrak{so}(C_{\mathrm{dyn}}), \qquad
\mathbf{R}(t) = \exp\!\big(\tau\,\mathbf{A}\big) \in \mathrm{SO}(C_{\mathrm{dyn}}), \\
\partial_t \mathbf{R}(t) &= \mathbf{A}\,\mathbf{R}(t), \qquad
\partial_{tt} \mathbf{R}(t) = \mathbf{A}^2\,\mathbf{R}(t).
\end{aligned}
\label{eq:so2_rot}
\end{equation}
Because $\mathbf{A}^\top=-\mathbf{A}$, the generator $\mathbf{A}$ has purely imaginary eigenvalues $\{\pm\mathrm{i}\omega_m\}$ (allowing zero modes), so $\mathbf{R}(t)=\exp(\tau\mathbf{A})$ is orthogonal ($\|\mathbf{R}(t)\bm{f}_{\mathrm{dyn}}\|_2\equiv\|\bm{f}_{\mathrm{dyn}}\|_2$ for all $t\in\mathbb{R}$) with unit-modulus eigenvalues $\{e^{\pm\mathrm{i}\tau\omega_m}\}$, preventing artificial amplitude growth or damping while representing commensurate or incommensurate frequency sets. Using $C_{\mathrm{dyn}} = 2 n_{\mathrm{rep}} K = 24$ ($n_{\mathrm{rep}}=2$, $K=6$) lets duplicated channel pairs learn off-diagonal mode mixing and frequency adjustments during PDE training. Diagonalizing the Hermitian matrix $\mathbf{H}:=\mathrm{i}\mathbf{A}=\mathbf{U}\operatorname{diag}(\bm{\lambda})\mathbf{U}^*$ once per update evaluates $\mathbf{R}(t)=\operatorname{Re}(\mathbf{U}\operatorname{diag}(e^{-\mathrm{i}\tau\bm{\lambda}})\mathbf{U}^*)$ in closed form, with exact parameter gradients computed via the Daleckii--Krein spectral Fr\'echet multiplier $\Phi_{pq}(\tau)=\tau\,e^{-\mathrm{i}\tau(\lambda_p+\lambda_q)/2}\,\operatorname{sinc}_{\pi}(\tau(\lambda_p-\lambda_q)/(2\pi))$ for $\delta\mathbf{A}$ (using its conjugate $\overline{\Phi}_{pq}(\tau)$ for the Frobenius adjoint followed by skew-symmetric projection onto $\mathbf{M}$, where $\operatorname{sinc}_\pi(z)=\sin(\pi z)/(\pi z)$ avoids division-by-zero singularities at repeated eigenvalues).

\subsection{Analytical Forward Second-Order Differentiation (\texorpdfstring{$C^2$}{C2}-Jet)}
\label{sec:c2_jet}

In standard PINNs, computing second-order viscous operators ($\Delta\bu$, $\Delta T$) via reverse-mode AD differentiates backwards through the network twice, creating nested double-backward graphs that inflate memory and impede compiler fusion~\cite{chiu2022canpinn,sharma2022dtpinn,shi2024stde}. Because our affine cubic B-spline planes have closed-form first and second derivatives, we instead propagate each feature together with its first and axial second derivatives as an analytical second-order Taylor jet $(\bm{f},\partial_a\bm{f},\partial_{aa}\bm{f})$~\cite{griewank2008evaluating,bettencourt2019taylor,li2024forwardlaplacian} in a single forward pass ($C^2$-Jet, Figure~\ref{fig:arch}(a)). Parameter updates then require only one standard first-order backward pass.

\paragraph{Spline Basis Jets and Feature-Composition Rules}
Under unwarped affine maps, differentiating Eq.~\eqref{eq:bspline} provides closed-form 1D basis jets $(w_r, w'_r, w''_r)$ scaled by constant affine chain-rule factors; contracting them via Eq.~\eqref{eq:plane_sample} yields plane jets $(\bm{f},\partial_a\bm{f},\partial_{aa}\bm{f})$ with zero nested AD. Feature-composition jets assemble analytically per class: (i)~in Class~I, $\mathbf{R}(t)$ is spatially constant and $\bm{f}_{\mathrm{dyn}}^{(\ell)}$ is time-independent, so spatial derivatives commute ($\partial_x(\mathbf{R}\bm{f}_{\mathrm{dyn}})=\mathbf{R}\partial_x\bm{f}_{\mathrm{dyn}}$, $\partial_{xx}(\mathbf{R}\bm{f}_{\mathrm{dyn}})=\mathbf{R}\partial_{xx}\bm{f}_{\mathrm{dyn}}$) while time derivatives satisfy $\partial_t(\mathbf{R}\bm{f}_{\mathrm{dyn}})=\mathbf{A}\mathbf{R}\bm{f}_{\mathrm{dyn}}$ and $\partial_t\bm{r}=\mathbf{A}\bm{r}$; (ii)~in Class~II 2D+t shared-axis products (Case~2 startup and Case~3), axial derivatives follow the 1D Leibniz rule,
\[
\begin{aligned}
\partial_a(\bm{f}^{ab}\odot\bm{f}^{ac}) &= \bm{f}^{ab}_a\odot\bm{f}^{ac} + \bm{f}^{ab}\odot\bm{f}^{ac}_a, \\
\partial_{aa}(\bm{f}^{ab}\odot\bm{f}^{ac}) &= \bm{f}^{ab}_{aa}\odot\bm{f}^{ac} + 2\bm{f}^{ab}_a\odot\bm{f}^{ac}_a + \bm{f}^{ab}\odot\bm{f}^{ac}_{aa},
\end{aligned}
\]
paired with closed-form coordinate jets; and (iii)~in 4D multi-plane factorizations (Cases~4--5), paired planes on disjoint coordinate-index sets $I_1,I_2$ decouple with zero cross-factor Leibniz terms:
\begin{equation}
\partial_{a}\big(\bm{a}(\bm{\xi}_{I_1}) \odot \bm{b}(\bm{\xi}_{I_2})\big) = (\partial_{a}\bm{a}) \odot \bm{b}, \quad
\partial_{aa}\big(\bm{a}(\bm{\xi}_{I_1}) \odot \bm{b}(\bm{\xi}_{I_2})\big) = (\partial_{aa}\bm{a}) \odot \bm{b}
\quad (a \in I_1,\; a \notin I_2).
\label{eq:hexplane_jet}
\end{equation}

\paragraph{Shared Two-Bias QRes Jet Recurrences and Execution Backends}
The assembled feature jet $\bm{h}^{(0)}$ enters a $D$-block two-bias QRes decoder (Table~\ref{tab:three_tasks}, Figure~\ref{fig:arch}(b), left) with linear readout $\bm{y}_{\mppinn}=\mathbf{W}_{\mathrm{out}}\bm{h}^{(D)}+\bm{b}_{\mathrm{out}}$. For each block $j=0,\dots,D-1$ and active PDE derivative axis $a\in\mathcal{A}$ (pruning unused orders such as $\partial_{tt}$ in Navier--Stokes), exact pre-activation recurrences are:\nopagebreak[4]
\begin{equation}
\begin{aligned}
\bm{p}^{(j)} &= \mathbf{W}_{1,j}\bm{h}^{(j)}+\bm{a}_j, \qquad \bm{q}^{(j)} = \mathbf{W}_{2,j}\bm{h}^{(j)}+\bm{b}_j, \\
\bm{g}^{(j)} &= \bm{p}^{(j)}\odot\bm{q}^{(j)}+\bm{p}^{(j)}, \qquad \bm{h}^{(j+1)} = \tanh(\bm{g}^{(j)}), \\
\partial_a \bm{g}^{(j)} &= (\partial_a\bm{p}^{(j)})\odot\bm{q}^{(j)} + \bm{p}^{(j)}\odot(\partial_a\bm{q}^{(j)}) + \partial_a\bm{p}^{(j)}, \\
\partial_{aa}\bm{g}^{(j)} &= (\partial_{aa}\bm{p}^{(j)})\odot\bm{q}^{(j)} + 2(\partial_a\bm{p}^{(j)})\odot(\partial_a\bm{q}^{(j)}) + \bm{p}^{(j)}\odot(\partial_{aa}\bm{q}^{(j)}) + \partial_{aa}\bm{p}^{(j)},
\end{aligned}
\label{eq:qres_jet}
\end{equation}
with $\partial_a\bm{p}^{(j)}=\mathbf{W}_{1,j}\partial_a\bm{h}^{(j)}$, $\partial_{aa}\bm{p}^{(j)}=\mathbf{W}_{1,j}\partial_{aa}\bm{h}^{(j)}$ (and analogously for $\bm{q}^{(j)}$), propagated through $\tanh$ at cost linear in $|\mathcal{A}|$ via
\begin{equation}
\partial_a \tanh(z) = \mathrm{sech}^2(z)\,\partial_a z, \qquad
\partial_{aa}\tanh(z) = \mathrm{sech}^2(z)\,\partial_{aa} z - 2\tanh(z)\,\mathrm{sech}^2(z)\,(\partial_a z)^2.
\label{eq:tanh_jet}
\end{equation}
Here $C^2$-Jet specializes to the pure axial operators $(\partial_a,\partial_{aa})$ arising across Cases~1--5; mixed partials $\partial_{x_i x_j}$ ($i\ne j$) can be handled analogously via combined-direction passes ($2\partial_{x_i x_j}f = D^2_{\bm{e}_i+\bm{e}_j}f - D^2_{\bm{e}_i}f - D^2_{\bm{e}_j}f$). All primary benchmarks (Cases~1--5, Table~\ref{tab:s11_forward}) run a pure-PyTorch compiled backend (\texttt{torch.compile(..., mode="default")}) using batched matrix contractions and stacked QRes projections. As a supplementary operator-level extension on Case~5 (Section~\ref{sec:scope}, Table~\ref{tab:s11_triton}), a pure-Python/Triton four-point gather kernel fuses multi-level $4\times 4$ lookups into one launch per pyramid with deterministic zero-atomic backward accumulation and optional \texttt{reduce-overhead} CUDA-Graph replay.

\subsection{Three Classes of \texorpdfstring{$\mppinn$}{MP-PINN} Configurations and Procedures}
\label{sec:mp_arch}

All three configurations combine the $C^2$ multiplane representations of Section~\ref{sec:multiplane} with the analytical $C^2$-Jet engine of Section~\ref{sec:c2_jet} (Table~\ref{tab:three_tasks}, Figure~\ref{fig:arch}(c)), differing in temporal parameterization, plane factorization, and decoder dimensions (Algorithms~\ref{alg:class1}--\ref{alg:class3}).

\subsubsection{Class I: Orthogonal Temporal Flows for Oscillatory Wakes}
\label{sec:arch_class1}

For periodic and multi-frequency wakes (Cases~1 and~2), Class~I separates stationary spatial structure from norm-preserving temporal evolution. Two coarse-to-fine replicated-edge $C^2$ spatial plane levels split channelwise into static mean-flow features $\bm{f}_{\mathrm{dc}}^{(\ell)}$ and dynamic oscillating features $\bm{f}_{\mathrm{dyn}}^{(\ell)}$ ($C_{\mathrm{dc}}=12$, $C_{\mathrm{dyn}}=24$). Multiplying the dynamic channels by the orthogonal matrix exponential $\mathbf{R}(t)=\exp(\tau\mathbf{A})$ and concatenating centered spatial coordinates $\tilde{\bx}$ with a direct orthogonal carrier $\bm{r}(t)=\mathbf{R}(t)\bm{v}_0$ yields the $98$-dimensional decoder input:
\begin{equation}
\begin{aligned}
\bm{y}_{\mppinn}(\bx, t) &= \mathcal{D}_{\psi}^{\mathrm{QRes}}\!\big(\bm{z}_{\mathrm{MP}}(\bx, t;\, \mathbf{A})\big), \\
\bm{z}_{\mathrm{MP}}(\bx, t;\, \mathbf{A}) &= \Big[\big\{\bm{f}_{\mathrm{dc}}^{(\ell)}(\boldsymbol{\eta}),\; \mathbf{R}(t)\bm{f}_{\mathrm{dyn}}^{(\ell)}(\boldsymbol{\eta})\big\}_{\ell=1}^{L},\; \tilde{\bx},\; \mathbf{R}(t)\bm{v}_0\Big] \in \mathbb{R}^{d_z},
\end{aligned}
\label{eq:class1_mp_detail}
\end{equation}
where $\bm{v}_0\in\mathbb{R}^{24}$ concatenates $12$ unit pairs $(1,0)^\top$. To balance spatial grid features against direct coordinates in the input QRes layer, the $d_{\mathrm{aug}}=26$ columns acting on $(\tilde{\bx},\bm{r}(t))$ are initialized at scale $\pm d_{\mathrm{aug}}^{-1/2}$, while plane levels follow the tapered initialization $\sigma_\ell=0.15(R_{x,\ell}/R_{x,1})^{-0.75}$ motivated in Section~\ref{sec:ntk_analysis}. Full grid dimensions, parameter counts ($230.5\mathrm{k}$ and $222.0\mathrm{k}$), output scalings, and training schedules appear in Table~\ref{tab:three_tasks} and Algorithm~\ref{alg:class1}.

To verify that Class~I is not restricted to integer harmonics, we also ran a standalone synthetic test (observation plus smoothness loss) on a 2D flow combining two incommensurate fundamentals ($\omega_1=\sqrt{3}\,\mathrm{rad/s}$, $\omega_2=1.5e\,\mathrm{rad/s}$) and their nonlinear sum and difference frequencies $\omega_1\pm\omega_2$ (observed on $[0,9.9]\,\mathrm{s}$, forecast on $[10.0,19.9]\,\mathrm{s}$). MF-OMP recovered all four frequencies within $3.29\times 10^{-8}\,\mathrm{rad/s}$ (trained generator within $4.85\times 10^{-4}\,\mathrm{rad/s}$), yielding $2.69\%$ full-grid ($0.92\%$ sensor) forecast velocity error.
\begin{algorithm}[!tbp]
\caption{$\mppinn$ for oscillatory sparse wakes (Class~I: $\mathrm{SO}(C)$ $C^2$-Jet, Cases~1--2).}
\label{alg:class1}
Normalize $\bx\mapsto\boldsymbol{\eta}\in[0,1]^2$ and $\tilde{\bx}\in[-1,1]^2$, fix Case~2 historical output scales, and normalize sensor histories on $t\le t_H$ ($(u,v)$ in Case~1; $(u,v,T)$ in Case~2)\;
Extract $K=6$ frequencies $\{\omega_{k,0}\}$ strictly on $t\le t_H$ via Rayleigh MF-OMP ($\Delta f_{\min}=f_{\min}=1/T_{\mathrm{span}}$) with bounded nonlinear least-squares refinement\;
Initialize Class~I $\mppinn$ (Eqs.~\eqref{eq:so2_rot}--\eqref{eq:class1_mp_detail}, Table~\ref{tab:three_tasks}): $L=2$ $C^2$ planes ($\sigma_\ell=0.15(R_{x,\ell}/R_{x,1})^{-0.75}$), $\mathbf{M}\in\mathbb{R}^{24\times 24}$ seeded with $n_{\mathrm{rep}}=2$ copies of $\{\omega_{k,0}\}$, and width-160 QRes decoder ($\pm 26^{-1/2}$ fan-in on $(\tilde{\bx},\bm{r}(t))$)\;
\For{$n=0$ \KwTo $T_{\max}-1$}{
  Sample sensor batch ($t\le t_H$) and collocation points on $[t_0,t_{\mathrm{cut}})$ ($5{,}000/5{,}000$ LHS in Case~1; $2{,}500/2{,}500$ stratified fluid nodes in Case~2)\;
  Form $\mathbf{A}=\tfrac{1}{2}(\mathbf{M}-\mathbf{M}^\top)$, diagonalize $\mathrm{i}\mathbf{A}$, and evaluate $\mathbf{R}(t),\partial_t\mathbf{R}$ with the Daleckii--Krein $\operatorname{sinc}_\pi$ adjoint\;
  Run $C^2$-Jet forward pass (Eq.~\eqref{eq:class1_mp_detail}) for $(u,v,p[,T])$ and $(\partial_t,\partial_x,\partial_y,\partial_{xx},\partial_{yy})$, evaluate $\mathcal{L}=\mathcal{L}_{\mathrm{data}}+\lambda_{\mathrm{PDE}}\mathcal{L}_{\mathrm{PDE}}+\lambda_{\mathrm{TV}}\mathcal{L}_{\mathrm{TV}}$ (Eq.~\eqref{eq:total_loss}), clip parameter gradient norm to $1.0$ (excluding Case~2 thermal coeffs), and update via Adam ($9{,}950$ power-decay / $20{,}000$ cosine-decay steps; LRs $5\times 10^{-3}$ planes, $2\times 10^{-5}$ $\mathbf{M}$, $2\times 10^{-3}/10^{-3}$ decoder, $10^{-3}$ thermal coeffs)\;
}
Fix parameters and evaluate Eq.~\eqref{eq:class1_mp_detail} at arbitrary $(\bx,t)$ via $\mathbf{R}(t)=\exp(\tau\mathbf{A})$\;
\end{algorithm}

\paragraph{Harmonic Coordinate Controls ($\qresh$ and $\mathrm{PINN\text{-}H}$)}
Both harmonic controls use the four-harmonic embedding $\bm{\phi}_\omega(t)=[\cos(k\omega\tau),\sin(k\omega\tau)]_{k=1}^4$ with velocity-only initialization $\omega_0$, primitive outputs, and $[0,1]^2$ spatial normalization ($5\%$-padded box in Case~2), evaluating complete configurations against $\mppinn$. The eight-layer harmonic MLP ($\mathrm{PINN\text{-}H}$, $464.1\text{--}464.4\mathrm{k}$ parameters) begins with
\begin{equation}
\bm{h}_1^{\mathrm{MLP}} = \tanh\!\big(\mathbf{W}_x \tilde{\bm{n}}(\bx) + \mathbf{W}_t \bm{\phi}_\omega(t) + \bm{b}\big),
\label{eq:pinn_h_additive}
\end{equation}
and the five-block, width-256 harmonic QRes ($\qresh$, $532.7\text{--}533.0\mathrm{k}$ parameters~\cite{bu2021qres}) propagates $\bm{h}_0=[\tilde{\bm{n}}(\bx),\bm{\phi}_\omega(t)]\in\mathbb{R}^{10}$ via
\begin{equation}
\bm{h}_{\ell+1}^{\mathrm{QRes}} = \tanh\!\Big(\big(\mathbf{W}_{1,\ell}\bm{h}_\ell + \bm{a}_\ell\big) \odot \big(\mathbf{W}_{2,\ell}\bm{h}_\ell + \bm{b}_\ell\big) + \mathbf{W}_{1,\ell}\bm{h}_\ell + \bm{a}_\ell\Big).
\label{eq:qres_h_bilinear}
\end{equation}
Class~I $\mppinn$ uses less than half $\qresh$'s parameters ($41.7\%\text{--}43.3\%$) and achieves lower forecast velocity error on all layouts in both wakes (Sections~\ref{sec:res_f1}--\ref{sec:res_f2}).

\subsubsection{Class II: Nonperiodic Space--Time Instantiation of \texorpdfstring{$\mppinn$}{MP-PINN} (Turbulence and Transients)}
\label{sec:arch_class2}

For broadband turbulence (Cases~3--4) and developing wake startup (Case~2 startup), Class~II omits $\mathbf{R}(t)$ and encodes time directly on unwarped nonperiodic $C^2$ space--time planes fused by Hadamard products and coordinate augmentation into a two-bias QRes decoder with $C^2$-Jet (Table~\ref{tab:three_tasks}, Algorithm~\ref{alg:class2}).
\paragraph{Two-Dimensional Multi-Scale Turbulence}
In doubly periodic 2D+t turbulence on $[0,2\pi)^2\times[0,1.96]$, three cubic B-spline planes ($xy$, $xt$, and $yt$) use periodic indexing in $(x,y)$ and clamped interior indexing in $t$. Fusing their pairwise Hadamard products with periodic coordinates $\bm{c}_{\mathrm{per}}(x,y,t)=[\cos x,\sin x,\cos y,\sin y,2\eta_t-1]^\top$ feeds a compact three-block QRes decoder:
\begin{equation}
\bm{y}_{\mppinn}^{(2\mathrm{D}+t)}(x,y,t) = \mathcal{D}_\psi^{\mathrm{QRes}}\!\Big(\big[\bm{f}^{xy}\!\odot\!\bm{f}^{xt},\; \bm{f}^{xy}\!\odot\!\bm{f}^{yt},\; \bm{f}^{xt}\!\odot\!\bm{f}^{yt},\; \bm{c}_{\mathrm{per}}(x,y,t)\big]\Big),
\label{eq:mp0_2d}
\end{equation}
where $\bm{f}^{ab}=\mathcal{S}_{\mathrm{B3}}(\mathbf{P}^{ab};\eta_a,\eta_b)$ and derivatives follow Section~\ref{sec:c2_jet}. We evaluate both a QRes-sized $40^2$ spatial plane ($164.7\mathrm{k}$ parameters) and a finer $56^2$ plane ($239.5\mathrm{k}$ parameters; Table~\ref{tab:three_tasks}, Algorithm~\ref{alg:class2}) to probe the trade-off between bulk velocity accuracy and high-wavenumber spectral retention.

\paragraph{Three-Dimensional Isotropic Turbulence}
In 3D+t turbulence on $[0,\pi/4]^3\times[0,0.90\,\mathrm{s}]$, dense 4D grids are memory-prohibitive. We therefore factorize 4D space--time into three coarse-to-fine levels of disjoint coordinate-plane pairs ($\bm{z}_{\mathrm{MR}}$, Eq.~\eqref{eq:mrmp_pyr}) with replicated boundary control points so that boundary nodes remain directly supported inside the domain while preserving exact interior $C^2$ smoothness:
\begin{equation}
\bm{y}_{\mppinn}^{(3\mathrm{D}+t)}(\bx,t) = \mathcal{D}_\psi^{\mathrm{QRes}}\!\Big(\big[\bm{z}_{\mathrm{MR}}(\bx,t),\; \tilde{\bm{\xi}}(\bx,t)\big]\Big).
\label{eq:mp0_3d}
\end{equation}
Complete level resolutions, tapered initialization ($\sigma_\ell=0.35(R_{s,\ell}/10)^{-0.75}$), five-block width-256 QRes dimensions ($791.7\mathrm{k}$ total parameters), and four-batch update schedules are listed in Table~\ref{tab:three_tasks} and Algorithm~\ref{alg:class2}.

\paragraph{Nonperiodic Startup Transient}
During developing wake startup on $[1.00, 2.98]\,\mathrm{s}$, Class~II replaces the periodic carrier $\mathbf{R}(t)$ with two coarse-to-fine nonperiodic $C^2$ space--time plane levels ($239.0\mathrm{k}$ total parameters, sharing the Class~I width-160 QRes decoder and physics loss; Table~\ref{tab:three_tasks}). Because nonperiodic time planes possess no spline knots beyond $t_H=2.98\,\mathrm{s}$, out-of-window evaluation over $[3.00, 3.98]\,\mathrm{s}$ compares two-frame linear continuation,
\begin{equation}
\widehat{\bm{y}}(\bx, t) = \widehat{\bm{y}}(\bx, t_H) + \frac{t - t_H}{\Delta t}\Big[\widehat{\bm{y}}(\bx, t_H) - \widehat{\bm{y}}(\bx, t_H - \Delta t)\Big],
\label{eq:lin_extrap}
\end{equation}
($\Delta t=0.02\,\mathrm{s}$) against last-frame persistence from the exact same checkpoint (Section~\ref{sec:res_noise_transient}).

\begin{algorithm}[!tbp]
\caption{$\mppinn$ for nonperiodic turbulence and startup transients (Class~II: Case~2 startup, Cases~3--4).}
\label{alg:class2}
Select unwarped nonperiodic $C^2$ space--time planes and coordinate-augmented QRes decoder from Table~\ref{tab:three_tasks}, initializing planes ($\sigma_0=0.20$ Case~3; $\sigma_\ell=0.35(R_{s,\ell}/10)^{-0.75}$ Case~4; $\sigma_\ell=0.15(R_{x,\ell}/24)^{-0.75}$ Case~2 startup) and coordinate fan-in scaling\;
\For{$n=0$ \KwTo $T_{\max}-1$}{
  Sample sensor and collocation batches ($2{,}048/4{,}096$ Case~3; $10{,}000/10{,}000$ over 4 batches Case~4; $2{,}500/2{,}500$ inside $[1.00,2.98]\,\mathrm{s}$ Case~2 startup)\;
  Interpolate via $\mathcal{S}_{\mathrm{B3}}$, apply Hadamard fusion with coordinate augmentation (Eqs.~\eqref{eq:mp0_2d}--\eqref{eq:mp0_3d}), evaluate $\mathcal{L}_{\mathrm{data}}$, $C^2$-Jet $\mathcal{L}_{\mathrm{PDE}}$, and $\mathcal{L}_{\mathrm{TV}}$ (Table~\ref{tab:three_tasks}), and update via cosine-decayed Adam ($10\mathrm{k}$ steps Case~3, LRs $5/2\times 10^{-3}$; $20\mathrm{k}$ Case~4, $2/1\times 10^{-3}$; $20\mathrm{k}$ Case~2 startup, $5/1\times 10^{-3}$)\;
}
Fix parameters and evaluate withheld odd frames (Cases~3--4), or history and Eq.~\eqref{eq:lin_extrap} / persistence forecasts (Case~2 startup)\;
\end{algorithm}

\subsubsection{Class III: Multi-Resolution \texorpdfstring{$C^2$}{C2} Spline Pyramids for Forward PDEs Without Interior Data}
\label{sec:arch_class3}

Without interior observations ($\mathcal{D}_{\mathrm{obs}}=\emptyset$, Case~5), coarse-to-fine uniform $C^2$ cubic B-spline pyramids couple global boundary propagation with continuous cell-interior direct basis curvature (Section~\ref{sec:ntk_analysis}, Eq.~\eqref{eq:laplacian_chain}), using full 2D grids ($d_{\mathrm{tot}}=2$) or three disjoint coordinate-plane pairs per level ($d_{\mathrm{tot}}=4$):
\begin{equation}
\begin{aligned}
\bm{z}_{\mathrm{MR}}(\bm{\xi}) &= \Big\|_{\ell=1}^{L} \bm{z}^{(\ell)}(\bm{\xi}), \\
\bm{z}^{(\ell)}(\bm{\xi}) &=
\begin{cases}
\mathcal{S}_{\mathrm{B3}}\!\big(\mathbf{P}^{(\ell)};\, \eta_1, \eta_2\big), & d_{\mathrm{tot}}=2, \\[4pt]
\big[\bm{f}^{xy}_\ell\!\odot\!\bm{f}^{zt}_\ell,\; \bm{f}^{xz}_\ell\!\odot\!\bm{f}^{yt}_\ell,\; \bm{f}^{xt}_\ell\!\odot\!\bm{f}^{yz}_\ell\big], & d_{\mathrm{tot}}=4.
\end{cases}
\end{aligned}
\label{eq:mrmp_pyr}
\end{equation}
Case~5 employs a four-level 2D pyramid ($72{,}192$ plane entries, $72$ channels) and a three-level 4D pyramid ($47{,}808$ plane entries, $156$ channels; shapes and total parameter counts $190.1\mathrm{k}/190.3\mathrm{k}/187.2\mathrm{k}$ in Table~\ref{tab:three_tasks}), initialized via $\sigma_{\mathrm{std}}(R_\ell)=\sigma_0(R_\ell/R_0)^{-0.75}$ ($\sigma_0=0.15,R_0=8$ in 2D; $\sigma_0=0.35,R_0=6$ in 4D). Pure multiplane features $\bm{z}_{\mathrm{MR}}$ (no direct coordinate skip) enter a four-block, width-128 two-bias QRes decoder ($\bm{h}^{(0)}=\bm{z}_{\mathrm{MR}}$), differentiated by Section~\ref{sec:c2_jet} ($C^2$-Jet; optional Triton backend in Table~\ref{tab:s11_triton}) as summarized in Algorithm~\ref{alg:class3}.

\begin{algorithm}[!tbp]
\caption{$\mppinn$ for forward 2D/4D PDEs without interior data (Class~III: Case~5).}
\label{alg:class3}
Build the tapered $L$-level $C^2$ pyramid (Eq.~\eqref{eq:mrmp_pyr}, Table~\ref{tab:three_tasks}) with $\sigma_{\mathrm{std}}(R_\ell)=\sigma_0(R_\ell/R_0)^{-0.75}$ and four-block, width-128 two-bias QRes decoder (no coordinate skip) with analytical $C^2$-Jet along active PDE axes $\mathcal{A}$\;
\For{$n=0$ \KwTo $T_{\max}-1$}{
  Sample matched LHS batches ($\mathcal{D}_{\mathrm{obs}}=\emptyset$): $1{,}024$ interior, $256$ BC ($512$ periodic pairs on Allen--Cahn), $256$ IC (time-dependent PDEs), and cavity gauge $(0.5,0.5)$\;
  Evaluate 1D $C^2$ basis jets, contract pyramid (Eq.~\eqref{eq:hexplane_jet}), and propagate $(\bm{h},\partial_a\bm{h},\partial_{aa}\bm{h})$ through QRes blocks (Eqs.~\eqref{eq:qres_jet}--\eqref{eq:tanh_jet})\;
  Minimize $\mathcal{L}=w_{\mathrm{PDE}}\mathcal{L}_{\mathrm{PDE}}+w_{\mathrm{BC}}\mathcal{L}_{\mathrm{BC}}+w_{\mathrm{IC}}\mathcal{L}_{\mathrm{IC}}+w_{\mathrm{gauge}}p(0.5,0.5)^2$ (omitting absent terms) via two-group cosine-decayed Adam ($20\mathrm{k}$ steps, $\beta=(0.9,0.99)$, planes $5\times 10^{-3}$, decoder $10^{-3}$)\;
}
Fix parameters and evaluate $\hat{\bm{y}}(\bm{\xi})$ on the reference grid\;
\end{algorithm}

\subsection{Spectral Conditioning and Direct Curvature of Spline Feature Grids}
\label{sec:ntk_analysis}

Why do multiscale cubic B-spline planes train reliably on viscous PDEs where global coordinate MLPs often blur fine eddies and piecewise bilinear grids can break down on curvature-dominated tasks? We analyze this question by linearizing the coupled data and PDE residuals around a fixed parameter state $\theta$ via the neural tangent kernel (NTK)~\cite{jacot2018ntk,wang2022ntk} (Figure~\ref{fig:ntk_mechanism}; full mathematical derivations and regularity conditions are given in \ref{sec:appendix_proofs}). Section~\ref{sec:ntk_blocks} decomposes the kernel into localized spline-plane blocks, Section~\ref{sec:ntk_stiffness} contrasts well-conditioned data fitting against $O(R^4)$ single-grid curvature stiffness, Section~\ref{sec:ntk_bilinear} explains why piecewise bilinear grids lose direct interior curvature, and Section~\ref{sec:ntk_h1} motivates coarse-to-fine pyramid initialization.

Under preconditioned gradient flow $\frac{d\theta}{ds}=-\mathbf{M}_{\mathrm{opt}}\nabla_\theta(\tfrac{1}{2}\|\bm{r}\|_2^2)$ on the stacked residual $\bm{r}(s)=[\bm{r}_u(s)^\top,\,\sqrt{\lambda_{\mathrm{PDE}}}\,\bm{r}_r(s)^\top]^\top$ ($\bm{r}_u=\bm{y}_\theta-\bm{y}^{\mathrm{obs}}$, $\bm{r}_r=\mathcal{N}[\bm{y}_\theta]-\bm{f}$), residual errors evolve as
\begin{equation}
\frac{d}{ds}\begin{pmatrix}\bm{r}_u(s) \\ \sqrt{\lambda_{\mathrm{PDE}}}\,\bm{r}_r(s)\end{pmatrix} =
-\underbrace{\begin{pmatrix}\mathbf{K}_{uu}(s) & \sqrt{\lambda_{\mathrm{PDE}}}\,\mathbf{K}_{ur}(s) \\ \sqrt{\lambda_{\mathrm{PDE}}}\,\mathbf{K}_{ru}(s) & \lambda_{\mathrm{PDE}}\,\mathbf{K}_{rr}(s)\end{pmatrix}}_{\displaystyle \mathbf{K}_{\mathbf{M}_{\mathrm{opt}}}(s)}
\begin{pmatrix}\bm{r}_u(s) \\ \sqrt{\lambda_{\mathrm{PDE}}}\,\bm{r}_r(s)\end{pmatrix},
\label{eq:ntk_flow}
\end{equation}
where $\mathbf{K}_{uu}(\bm{\xi},\bm{\xi}')=\nabla_\theta\bm{y}_\theta(\bm{\xi})\mathbf{M}_{\mathrm{opt}}\nabla_\theta\bm{y}_\theta(\bm{\xi}')^\top$ governs data fitting and $\mathbf{K}_{rr}(\bm{\xi},\bm{\xi}')=\nabla_\theta\mathcal{N}[\bm{y}_\theta](\bm{\xi})\mathbf{M}_{\mathrm{opt}}\nabla_\theta\mathcal{N}[\bm{y}_\theta](\bm{\xi}')^\top$ governs PDE residual reduction. When $\mathbf{K}_{\mathbf{M}_{\mathrm{opt}}}(0)$ is frozen locally, each residual eigenmode decays as $e^{-\lambda_k s}$. In global coordinate MLPs, kernel eigenvalues fall steeply with wavenumber $k$ (at least as $k^{-(d+1)}$ for two-layer ReLU networks on $S^d$~\cite{bietti2019inductive}, shown by the $k^{-3}$ reference in Figure~\ref{fig:ntk_mechanism}(b), and exponentially faster for smooth $\tanh$ layers~\cite{rahaman2019spectral,wang2021eigenvector,wang2022ntk}), slowing convergence on fine-scale vortices.

\subsubsection{Additive Parameter Blocks and Localized Spline Support}
\label{sec:ntk_blocks}

Because $\mppinn$ partitions parameters into disjoint groups (feature planes $\theta_{\mathrm{P}}$, decoder weights $\theta_{\mathrm{D}}$, the Class~I temporal generator $\theta_{\mathrm{G}}$, and Case~2 effective transport coefficients $\tilde{\theta}_{\mathrm{phys}}$), a block-diagonal step-size metric $\mathbf{M}_{\mathrm{opt}} = \mathrm{diag}(\alpha_{\mathrm{P}}\mathbf{I}, \alpha_{\mathrm{D}}\mathbf{I}, \alpha_{\mathrm{G}}\mathbf{I}, \alpha_{\mathrm{phys}}\mathbf{I}_3)$ splits the total kernel into four additive positive semidefinite blocks without cross-terms (\ref{sec:app_ntk_decomp}):
\begin{equation}
\mathbf{K}_{\mathbf{M}_{\mathrm{opt}}}(\bm{\xi}, \bm{\xi}') = \big(\mathbf{K}_{\mathrm{plane}} + \mathbf{K}_{\mathrm{dec}} + \mathbf{K}_{\mathrm{G}} + \mathbf{K}_{\mathrm{phys}}\big)(\bm{\xi}, \bm{\xi}'),
\label{eq:ntk_additive}
\end{equation}
where $\mathbf{K}_{\mathrm{G}}\equiv\mathbf{0}$ in Classes~II--III (and has rank at most $\binom{C_{\mathrm{dyn}}}{2}=276$ in Class~I), while $\mathbf{K}_{\mathrm{phys}}$ enters only the PDE block $\lambda_{\mathrm{PDE}}\mathbf{K}_{rr}$ with rank at most~$3$ in Case~2.

Within the plane block, holding other parameters fixed makes each plane feature linear in its grid coefficients $\mathbf{P}^{(p)}$. Letting $\mathbf{G}^{(p)}(\bm{\xi})=\partial\bm{y}_\theta(\bm{\xi})/\partial\bm{f}^{(p)}$ denote the downstream decoder sensitivity to plane~$p$, the plane data kernel separates into a downstream modulation times a purely geometric spline overlap kernel $\kappa_{\mathrm{grid}}^{(p)}$ (\ref{sec:app_ntk_support}):
\begin{equation}
\mathbf{K}_{\mathrm{plane},uu}(\bm{\xi}, \bm{\xi}') = \sum_{p \in \mathcal{P}} \alpha_{\mathrm{P}}\,\Big(\mathbf{G}^{(p)}(\bm{\xi})\,\mathbf{G}^{(p)}(\bm{\xi}')^\top\Big)\,\kappa_{\mathrm{grid}}^{(p)}\!\big(\bm{\eta}^{(p)}(\bm{\xi}),\, \bm{\eta}^{(p)}(\bm{\xi}')\big),
\label{eq:ntk_plane_uu}
\end{equation}
which away from boundary replication takes the tensor-product form
\begin{equation}
\kappa_{\mathrm{grid}}^{(p)}(\bm{\eta}, \bm{\eta}') = \prod_{m=1}^{2} \sum_{i\in\mathbb Z} B_q\!\big(h_{p,m}^{-1}\eta_m - i\big)\, B_q\!\big(h_{p,m}^{-1}\eta'_m - i\big),
\label{eq:bspline_kernel}
\end{equation}
for centered bilinear ($q=1$) or cubic B-spline ($q=3$) cardinal bases of spacing $h_{p,m}$. Because $B_q$ has compact support width $(q+1)h_{p,m}$, direct within-plane coupling vanishes identically once two points are separated by at least four grid cells ($4h_{p,m}$) for cubic splines or two cells ($2h_{p,m}$) for bilinear hats (measured in shortest periodic distance on periodic axes). Spatial updates are therefore localized within each plane, while shared QRes weights and orthogonal coordinate planes maintain global coupling. Averaging $\kappa_{\mathrm{grid}}^{(p)}$ over uniform sub-cell grid shifts yields a smooth spectral envelope $\prod_{m=1}^2 h_{p,m}\operatorname{sinc}_0^8(h_{p,m}k_m/2)$ ($\operatorname{sinc}_0(z)=\sin(z)/z$) that retains $(2/\pi)^8\approx 0.027$ of its DC value at the axial Nyquist wavenumber $|k_m|=\pi/h_{p,m}$ (Figure~\ref{fig:ntk_mechanism}(b)).

\subsubsection{Data-Kernel Conditioning versus Single-Grid Curvature Stiffness}
\label{sec:ntk_stiffness}

Evaluating Eq.~\eqref{eq:bspline_kernel} on lattice knots $\eta_n=nh$ explains why localized spline grids avoid high-frequency data-fitting decay yet require multiscale preconditioning for second-order PDEs (\ref{sec:app_ntk_toeplitz}). Along one infinite lattice axis, the scalar knot Gram matrix $G_{m,n}^{(q)}=\sum_j B_q(m-j)B_q(n-j)$ is a Toeplitz convolution operator with Fourier symbol
\begin{equation}
\sigma_{uu}^{(q=3)}(\theta) = \left(\frac{2 + \cos\theta}{3}\right)^{\!2} \in \left[\frac{1}{9},\, 1\right], \qquad
\sigma_{uu}^{(q=1)}(\theta) \equiv 1 \qquad (\theta \in [-\pi,\pi]).
\label{eq:ntk_spectrum}
\end{equation}
Unlike the rapid spectral decay of global MLPs, the cubic spline data symbol stays uniformly bounded away from zero ($[1/9,1]$ in 1D and $[1/81,1]$ in 2D for every finite subset of distinct unmodified interior lattice knots).

\begin{figure}[!tbp]
\centering
\includegraphics[width=0.94\textwidth]{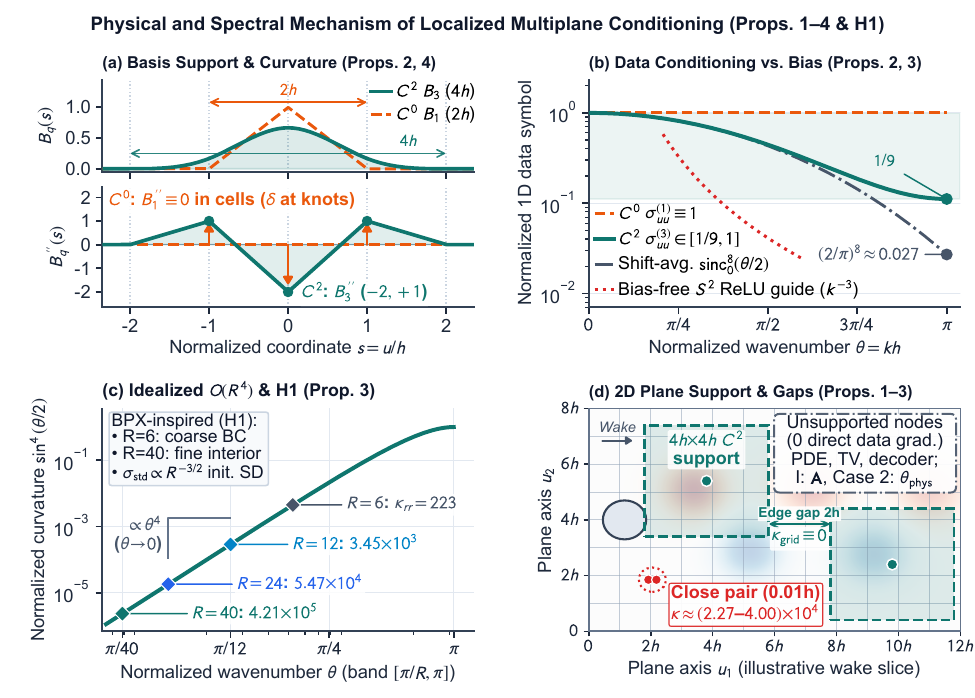}
\caption{Physical and spectral conditioning of localized multiplanes (Section~\ref{sec:ntk_analysis}; analytic curves). (a)~1D cardinal $C^0$ hat $B_1$ (support $2h$) vs.\ $C^2$ cubic B-spline $B_3$ (support $4h$) and $B_q''(s)$: $B_1''\equiv 0$ on open cells with knot impulses $(+1,-2,+1)$ (orange arrows), whereas $B_3''$ is continuous. (b)~Lattice-aligned Toeplitz data symbols $\sigma_{uu}^{(q=1)}\equiv 1$ and $\sigma_{uu}^{(q=3)}\in[1/9,1]$ (Eq.~\eqref{eq:ntk_spectrum}), shift-averaged envelope $\operatorname{sinc}_0^8(\theta/2)$ ($0.027$ at Nyquist), and $k^{-3}$ ReLU NTK guide on $S^2$~\cite{bietti2019inductive}. (c)~Normalized curvature symbol $\sin^4(\theta/2)$ (Eq.~\eqref{eq:ntk_rr_symbol}) and single-grid ratios $\kappa_{rr}(R)=\sin^{-4}(\pi/(2R))$ at $R\in\{6,12,24,40\}$ ($223$ to $4.21\times 10^5$), motivating Principle~H1. (d)~2D wake-plane slice contrasting well-separated probes ($6h$, disjoint supports), closely spaced probes ($0.01h$, scalar Gram $\kappa\approx(2.27\text{--}4.00)\times 10^4$), and unsupported nodes coupled via $\mathcal{L}_{\mathrm{PDE}}$, $\mathcal{L}_{\mathrm{TV}}$, and shared decoders.}
\label{fig:ntk_mechanism}
\end{figure}

Differentiating the cubic spline twice ($h^{-2}B_3''(0)=-2h^{-2}$, $h^{-2}B_3''(\pm 1)=h^{-2}$), however, produces the fourth-order high-pass curvature symbol
\begin{equation}
\sigma_{rr}^{(q=3)}(\theta) = \Big(h^{-2}(2\cos\theta - 2)\Big)^{\!2} = 16\,h^{-4}\sin^4\!\left(\frac{\theta}{2}\right),
\label{eq:ntk_rr_symbol}
\end{equation}
which vanishes on constants ($\theta=0$) and defines a reference-band spectral ratio $\kappa_{rr}(R):=\sin^{-4}(\pi/(2R))\sim(2R/\pi)^4=O(R^4)$ across $\theta\in[\pi/R,\pi]$ (climbing from $223$ at $R=6$ to $4.21\times 10^5$ at $R=40$, Figure~\ref{fig:ntk_mechanism}(c)). Refining a single grid therefore makes PDE curvature updates increasingly stiff against smooth low-wavenumber modes. Under off-grid sparse sensors, two practical effects also arise (Figure~\ref{fig:ntk_mechanism}(d)): sensors falling within a small fraction of one cell produce nearly collinear basis rows (e.g., $\kappa\approx(2.27\text{--}4.00)\times 10^4$ at $0.01\,h_p$ separation in 1D), while grid cells far from all sensors receive no direct data gradient and rely on PDE collocation residuals, plane smoothness penalties, and shared decoder weights.

\subsubsection{Why Bilinear Grids Lose Direct Viscous Curvature}
\label{sec:ntk_bilinear}

Cubic B-spline planes provide continuous second derivatives across cells so viscous operators $\Delta\bu$ are computed directly from the grid, whereas unwarped piecewise bilinear grids lose this direct curvature path (\ref{sec:app_ntk_vanish}). Applying the chain rule through a smooth decoder $\mathcal{D}_\psi(\bm{f})$ splits the output Laplacian $\Delta=\sum_{a\in\mathcal{I}}\partial_{\xi_a}^2$ into two distinct terms:
\begin{equation}
\Delta \mathcal{D}_\psi(\bm{f}) = \underbrace{\mathbf{J}_{\mathcal{D}}(\bm{f})\,\Delta\bm{f}}_{\text{direct linear curvature}} + \underbrace{\sum_{a\in\mathcal I} \mathbf{H}_{\mathcal{D}}(\bm{f})\big[\partial_a\bm{f},\,\partial_a\bm{f}\big]}_{\text{indirect nonlinear Hessian}}.
\label{eq:laplacian_chain}
\end{equation}
Differentiating the within-plane direct curvature term $\mathbf{G}^{(p)}(\bm{\xi})\mathbf{P}_{\mathrm{flat}}^{(p)}\Delta_{\bm{\xi}}\bm{\beta}_p$ with respect to the grid coefficients $\mathbf{P}_{\mathrm{flat}}^{(p)}$ at fixed $\mathbf{G}^{(p)}$ gives the direct differential kernel block
\begin{equation}
\mathbf{K}_{\mathrm{plane},rr}^{\mathrm{direct}}(\bm{\xi}, \bm{\xi}') = \sum_{p \in \mathcal{P}} \alpha_{\mathrm{P}}\,\Big(\mathbf{G}^{(p)}(\bm{\xi})\,\mathbf{G}^{(p)}(\bm{\xi}')^\top\Big)\,\big\langle \Delta\bm{\beta}_p(\bm{\eta}^{(p)}(\bm{\xi})),\, \Delta\bm{\beta}_p(\bm{\eta}^{(p)}(\bm{\xi}')) \big\rangle.
\label{eq:ntk_plane_rr}
\end{equation}

On axis-aligned bilinear planes ($q=1$), $B_1''\equiv 0$ on open cells avoiding projected knots (curvature concentrates as Dirac impulses along cell edges, Figure~\ref{fig:ntk_mechanism}(a)), so $\Delta_{\bm{\xi}}\bm{\beta}_p\equiv\mathbf{0}$ and $\mathbf{K}_{\mathrm{plane},rr}^{\mathrm{direct}}\equiv\mathbf{0}$ at all cell-interior collocation points. Without shared-axis products or external curved inputs, a bilinear grid can therefore generate nonzero PDE curvature only indirectly through the second term of Eq.~\eqref{eq:laplacian_chain} (bending first-order grid slopes through the nonlinear QRes Hessian $\mathbf{H}_{\mathcal{D}}$; when two bilinear planes share an axis, their product's cross term $2\partial_a\bm{f}^{(p)}\odot\partial_a\bm{f}^{(\neg p)}$ also enters the first term, \ref{sec:app_ntk_vanish}), whereas $C^2$ cubic B-splines ($q=3$) supply a continuous, positive semidefinite direct curvature block $\mathbf{K}_{\mathrm{plane},rr}^{\mathrm{direct}}$ everywhere in the interior. This explains why equal-parameter bilinear grids in Case~5 fail on curvature-dominated Helmholtz and cavity flows yet retain partial accuracy on low-diffusivity Allen--Cahn ($\nu=10^{-4}$) and Klein--Gordon (Section~\ref{sec:scope}).

\subsubsection{Multiscale Pyramid Scaling (Principle H1)}
\label{sec:ntk_h1}

To counteract the $O(R^4)$ single-grid curvature stiffness in Eq.~\eqref{eq:ntk_rr_symbol}, we superpose coarse-to-fine $C^2$ spline levels (Table~\ref{tab:three_tasks}) analogous to hierarchical-basis and Bramble--Pasciak--Xu (BPX) multilevel preconditioning~\cite{yserentant1986multilevel,bramble1990parallel}: coarse levels propagate domain-wide boundary and pressure coupling rapidly, while fine levels resolve sharp shear layers. Scaling per-level initialization standard deviations as $\sigma_{\mathrm{std}}(R_\ell)\propto R_\ell^{-p}$ with $p=0.75$ across Cases~1--2, 4, and~5 (Figure~\ref{fig:ntk_mechanism}(c) also plots $p=3/2$ as an analytical reference) moderates initial fine-grid curvature growth in $\bm{r}(0)$ from $O(R_\ell^2)$ to $O(R_\ell^{1.25})$ on 2D planes and $O(R_\ell^{0.5})$ on two-factor 4D plane pairs while preserving early fine-level gradient responsiveness (tested across $p\in\{0.00,0.50,0.75,1.00\}$ in \ref{sec:appendix}, Table~\ref{tab:app_case5_ablations}).

\subsection{Composite Loss, Training Protocol, and Paired Statistical Inference}
\label{sec:training_stats}

Inverse Cases~1--4 minimize the composite objective
{\setlength{\abovedisplayskip}{5pt}\setlength{\belowdisplayskip}{5pt}
\begin{equation}
\mathcal{L}(\theta) = \mathcal{L}_{\mathrm{data}}(\theta) + \lambda_{\mathrm{PDE}}\,\mathcal{L}_{\mathrm{PDE}}(\theta) + \lambda_{\mathrm{TV}}\,\mathcal{L}_{\mathrm{TV}}(\theta),
\label{eq:total_loss}
\end{equation}}
where $\mathcal{L}_{\mathrm{data}}$ is normalized observation MSE, $\mathcal{L}_{\mathrm{PDE}}$ penalizes governing residuals, and $\mathcal{L}_{\mathrm{TV}}$ denotes plane regularization (quadratic adjacent-difference smoothness in Cases~1--3; normalized $L_1$ spatial TV divided by $2/(R_a-1)$ in Case~4; omitted in Case~5, which weights BC/IC/PDE/gauge terms per Algorithm~\ref{alg:class3}). Case-specific weights, step counts, and clipping schedules follow Table~\ref{tab:three_tasks} and Algorithms~\ref{alg:class1}--\ref{alg:class3}.

To control for sensor-placement variance across $n$ random sensor layouts (Table~\ref{tab:benchmarks}), on each layout $i$ we compute the error ratio $R_i = E_{\mathrm{model},i}/E_{\mathrm{control},i}$ and report the geometric-mean ratio and two-sided Student-$t$ $95\%$ confidence interval (CI) on $\ell_i = \ln R_i$:
\begin{equation}
\mathrm{GM} = \exp\!\left(\bar{\ell}\right), \qquad \mathrm{CI}_{95\%} = \left[\exp\!\left(\bar{\ell} - t_{0.975,n-1}\frac{s_\ell}{\sqrt{n}}\right),\; \exp\!\left(\bar{\ell} + t_{0.975,n-1}\frac{s_\ell}{\sqrt{n}}\right)\right],
\label{eq:paired_gm}
\end{equation}
where $\bar{\ell}=\frac{1}{n}\sum_i \ell_i$ and $s_\ell$ uses denominator $n-1$ (computed for $n\ge 2$; single-layout tests report point estimates). Ratios below one favor $\mppinn$ for errors and runtimes, and above one for correlation; intervals are accompanied by the number of layouts favoring $\mppinn$ ($w/n$).

\FloatBarrier
\section{Benchmark Problems and Baseline Configurations}
\label{sec:benchmarks}

We evaluate five benchmark cases spanning wakes, noise, startup transients, 2D/3D turbulence, and forward PDEs (Table~\ref{tab:benchmarks}, Block~A), executed under strict FP32 (TF32 disabled) with FP64 verification and analytical $C^2$-Jet on RTX~4090 GPUs (hardware and software stack in Table~\ref{tab:benchmarks}, Block~B). Across inverse Cases~1--4, each benchmark is evaluated on $n$ independent random sensor layouts (Layouts~$1\text{--}n$, with $n\in\{3,5,6\}$ in Table~\ref{tab:benchmarks}). To avoid tuning bias, $\mppinn$ hyperparameters are selected solely on Layout~1 and then fixed without further tuning; Sections~\ref{sec:res_f1}--\ref{sec:res_3dturb} therefore report both the overall mean across all $n$ layouts and the unseen-layout results excluding Layout~1 (Layouts~$2\text{--}n$).

\begin{table}[!hbp]
\centering
\caption{Summary of the five benchmark cases (Cases~1--5) and software execution environment.}
\label{tab:benchmarks}
{\fontsize{7.0}{8.2}\selectfont
\setlength{\tabcolsep}{2.2pt}
\renewcommand{\arraystretch}{1.00}
\begin{tabular}{>{\raggedright\arraybackslash}p{1.55cm}>{\raggedright\arraybackslash}p{2.90cm}>{\raggedright\arraybackslash}p{2.25cm}>{\raggedright\arraybackslash}p{2.80cm}>{\raggedright\arraybackslash}p{3.00cm}>{\centering\arraybackslash}p{0.95cm}>{\centering\arraybackslash}p{1.55cm}}
\toprule
\multicolumn{7}{@{}l@{}}{\textit{Block A: Benchmark cases, domains, observation protocols, and paired replication}} \\
\midrule
Case & Physical System & Domain / Grid & Observation Protocol & Evaluation Target & Steps & Paired $n$ \\
\midrule
Case~1 & 2D Isothermal Cylinder Wake ($Re=100$)~\cite{raissi2019pinn} & $[1,8]\times[-2,2]$, 5,000 wake nodes & $N_s=100$ random ($2.0\%$), $t \in [0.1, 9.9]\,\mathrm{s}$ ($99$ frames) & Future $t \in [10.0, 19.9]\,\mathrm{s}$ (100 frames) & 9,950 & 6 layouts \\
Case~2 (periodic) & 2D Variable-Density Heated Wake (DFG~2D-2 geometry~\cite{schaefer1996benchmark}) & $2.20\times 0.41\,\mathrm{m}$, 13,246 nodes & $N_s=265$ uniform ($2.0\%$), $t \in [3.50, 5.48]\,\mathrm{s}$ & Future $t \in [5.50, 7.48]\,\mathrm{s}$ (100 frames) & 20,000 & 6 layouts \\
Case~2 (noise) & 2D Heated Wake + Gaussian Sensor Noise & 13,246 nodes & $N_s=265$, $\sigma \in \{0\%, 2\%, 5\%\}$ & Future $t \in [5.50, 7.48]\,\mathrm{s}$ (clean truth) & 20,000 & 6 layouts \\
Case~2 (startup) & 2D Heated Wake Nonperiodic Startup & 13,246 nodes & $N_s=265$, $t \in [1.00, 2.98]\,\mathrm{s}$ (100 frames) & History $[1.00,2.98]\,\mathrm{s}$ \& Future $[3.00,3.98]\,\mathrm{s}$ (50 frames) & 20,000 & 3 layouts \\
Case~3 & 2D Forced Kolmogorov ($Re=500$) \& Decaying ($Re=1000$) & $[0,2\pi]^2$, $128^2$ self-generated DNS & $1.0\%$ ($164$ nodes), 25 even frames & 25 withheld odd frames ($24$ interior + terminal $t=1.96$) & 10,000 & 5 layouts \\
Case~4 & 3D JHTDB Isotropic Turbulence~\cite{li2008jhtdb,perlman2007jhtdb} & $[0,\pi/4]^3$, $128^3$, $N_t=46$ ($0.90\,\mathrm{s}$) & $0.1\%$ ($2{,}097$) \& $1.0\%$ ($20{,}972$) even frames & 23 withheld odd frames ($22$ interior + terminal $t=0.90\,\mathrm{s}$; $232{,}768$/frame) & 20,000 & $0.1\%/1.0\%$: 3 each ($n=1$ SPINN) \\
Case~5 & Four Forward PDEs, No Interior Data (Table~\ref{tab:case5_pdes}) & 2D, 1D+t, 3D+t & No interior observations (BC/IC + PDE only) & Dense reference / exact fields & 20,000 & 3 runs \\
\midrule
\multicolumn{7}{@{}l@{}}{\textit{Block B: Verified software, compiler, precision, and optimizer configuration}} \\
\midrule
\multicolumn{7}{@{}p{15.8cm}@{}}{Hardware: NVIDIA GeForce RTX~4090 ($24\,\mathrm{GB}$) GPU server, Linux. Stack: PyTorch~2.9.1+cu128, CUDA~12.8, cuDNN~9.10. Compiler: \texttt{torch.compile} (Inductor) for $\mppinn$ ($C^2$-Jet); standard reverse-mode AD for external baselines and internal AD controls. Precision: strict IEEE-754 FP32 (TF32 disabled) for training, with FP64 used for frequency fitting, scoring, classical ROMs, and gradient verification. Optimizer: Adam ($\beta=(0.9,0.99)$), with matched-optimizer timing controls in Sections~\ref{sec:res_3dturb} and~\ref{sec:scope}.} \\
\bottomrule
\end{tabular}}
\end{table}

\subsection{Oscillatory Wakes, Sensor Noise, and Startup Transient}
\label{sec:bench_wakes}

Case~1 uses the 2D isothermal spectral/hp cylinder-wake benchmark of Raissi et al.~\cite{raissi2019pinn} ($\Delta t=0.1\,\mathrm{s}$; domain and sensor protocols in Table~\ref{tab:benchmarks}). Full-field velocity accuracy is scored across all $5{,}000$ wake nodes, while distance-stratified error diagnostics exclude the $100$ observed sensor locations.

Case~2 models a variable-density heated cylinder wake in the confined DFG~2D-2 channel~\cite{schaefer1996benchmark} ($2.20\times 0.41\,\mathrm{m}$, cylinder diameter $D=0.10\,\mathrm{m}$ centered at $(0.20,0.20)\,\mathrm{m}$, parabolic inlet $U_{\mathrm{mean}}=1.00\,\mathrm{m/s}$, $13{,}246$ cell centers at $z=0.016\,\mathrm{m}$). Across the $801$ CFD snapshots (subsampled to $\Delta t=0.02\,\mathrm{s}$ under an ideal-gas state at $p_{\mathrm{abs}}\approx 10^5\,\mathrm{Pa}$), temperature spans $[299.5,952.9]\,\mathrm{K}$ with density ratio $3.19$ ($3.14$ and $99$th-percentile $T\approx 404\,\mathrm{K}$ on the periodic window). All neural models enforce the shared constant-property effective prior (Eqs.~\eqref{eq:continuity}--\eqref{eq:energy}). For sensor-noise tests, zero-mean Gaussian perturbations at $\sigma\in\{2\%,5\%\}$ of each variable's historical SD ($\approx 34$ and $26\,\mathrm{dB}$ SNR) are added strictly to training observations. Classical POD-ROM~\cite{sirovich1987pod,everson1995gappy} and DMD~\cite{schmid2010dmd,kutz2016dmdbook} are evaluated under both standard scaling and isotropic physical-coordinate RBF interpolation ($\mathrm{POD\text{-}iso}$, $\mathrm{DMD\text{-}iso}$) with historical cross-validation over ranks $r\in\{4,8,16,32\}$.

\subsection{Two-Dimensional and Three-Dimensional Turbulence}
\label{sec:bench_turb}

Case~3 generates two $128^2$ dealiased ($2/3$-rule, $k_{\max}=42$) pseudospectral RK4 ($\Delta t=0.002$) DNS flows on $[0,2\pi]^2$ ($50$ snapshots, $\Delta t_{\mathrm{snap}}=0.04$): forced Kolmogorov flow ($Re=500$, $f_x=\sin(4y)$, linear drag $0.1$, pre-integration $12.0$) and unforced decaying turbulence ($Re=1000$, initial peak $k_0=5$, pre-integration $1.0$). Across five $1.0\%$ layouts (Table~\ref{tab:benchmarks}), $40^2$ and $56^2$ Class~II $\mppinn$ ($C^2$-Jet) are compared against QRes~\cite{bu2021qres}, RFF-PINN~\cite{tancik2020fourier,wang2021eigenvector}, FLS-PINN~\cite{wong2024sinusoidal}, SPINN~\cite{cho2023separable}, and standard PINN~\cite{raissi2019pinn} ($50$ baseline runs), plus Layout~1 same-network AD and uncompiled controls.

Case~4 evaluates 3D JHTDB forced isotropic turbulence~\cite{li2008jhtdb,perlman2007jhtdb} ($\nu=1.85\times 10^{-4}$; Table~\ref{tab:benchmarks}), scoring $23$-frame holdout velocity alongside $t=0.46\,\mathrm{s}$ single-frame 3D error and $z=\pi/8$ midplane ($128^2$ interpolated DNS) vorticity correlation and $k=10\text{--}48$ spectral RMSE (Eq.~\eqref{eq:spec_rmse}). Multi-resolution 4D $\mppinn$ (MR, $C^2$-Jet; $791.7\mathrm{k}$) is benchmarked against QRes ($529.9\mathrm{k}$), standard PINN ($462.9\mathrm{k}$), and $n=1$ SPINN pilots ($10.27\mathrm{M}$, $\approx 27\text{--}29\,\mathrm{h}$ per run). In both Cases~3 and~4, $\mppinn$ keeps a fixed random initialization across layouts while coordinate baselines use per-layout initializations.

\begin{table}[!tbp]
\centering
\caption{Governing equations, domains, boundary and initial conditions, reference solutions, and loss weights for the four Case~5 forward PDEs without interior observations. The lid-driven cavity reference uses Newton--generalized minimal residual (Newton--GMRES) iteration.}
\label{tab:case5_pdes}
{\fontsize{7.4}{8.8}\selectfont
\setlength{\tabcolsep}{2.6pt}
\renewcommand{\arraystretch}{1.14}
\begin{tabular}{>{\raggedright\arraybackslash}p{2.15cm}>{\raggedright\arraybackslash}p{1.55cm}>{\raggedright\arraybackslash}p{3.95cm}>{\raggedright\arraybackslash}p{4.55cm}>{\raggedright\arraybackslash}p{3.25cm}}
\toprule
Problem & Domain & Governing PDE \& Parameters & Exact / Reference Solution \& Grid & BCs, ICs \& Loss Weights \\
\midrule
\textbf{Oblique Helmholtz} (2D) & $[-1,1]^2$ & $\Delta u + k^2 u = f(x,y)$, $k=4\pi$ ($\approx 12.57$); $f=(k^2-20\pi^2)u_1+(k^2-72\pi^2)u_2$ & Exact: $u=u_1+u_2$ with $u_1=\sin(2\pi x)\sin(4\pi y)$, $u_2=0.5\sin(6\pi(x+y))$; $257\times 257$ evaluation grid & Dirichlet on 4 edges; $w_{\mathrm{PDE}}=1/(8\pi^2)^2$, $w_{\mathrm{BC}}=1$ \\
\textbf{Stiff Allen--Cahn} (1D+t) & $[-1,1]\times[0,1]$ & $u_t - \nu u_{xx} + \gamma(u^3-u)=0$, $\nu=10^{-4}$, $\gamma=5$ & Pseudospectral Strang split ($N_x=2048$, $\Delta t=1.25\times 10^{-4}$; rel.\ $L_2$ refinement diff.\ $2.2\times 10^{-6}$ vs.\ $N_x=1024$ and $1.05\times 10^{-9}$ vs.\ $\Delta t=2.5\times 10^{-4}$, tol.\ $2\times 10^{-5}$); $512\times 101$ grid (periodic $x$-endpoint excluded) & Periodic $u,u_x$ at $x=\pm 1$ ($t>0$); periodic-extension IC $u(x,0)=x^2\cos(\pi x)$; unit weights \\
\textbf{Lid-Driven Cavity} (2D, $Re=100$)~\cite{ghia1982cavity} & $[0,1]^2$ & $(\bu\cdot\nabla)\bu+\nabla p-\nu\Delta\bu=\mathbf{0}$, $\nabla\cdot\bu=0$, $\nu=0.01$ & $257^2$ finite-difference $\psi\text{--}\omega$ with Thom wall vorticity and damped Newton--GMRES (stopping tol.\ $3\times 10^{-7}$; interior $\ell_\infty$ steady vorticity-transport residual $2.6\times 10^{-8}$; $129^2\to 257^2$ rel.\ $L_2$ velocity diff.\ $0.77\%$); $(u,v)$ scored & Lid $y=1$: $(1,0)$ (corners excluded); 3 walls $(0,0)$; gauge $p(0.5,0.5)=0$; unit weights \\
\textbf{Oblique Klein--Gordon} (3D+t) & $[0,1]^3\times[0,1]$ & $u_{tt}-\Delta u+u^3=f(\bx,t)$, $f=8\pi^2 u_{\mathrm{ex}}+u_{\mathrm{ex}}^3$ & Exact: $\cos(2\pi t)[\prod_{d=1}^3\sin(2\pi x_d) + \allowbreak 0.5\sin(2\pi\sum_{d=1}^3 x_d)]$; $33^3\times 21$ & Dirichlet on 6 faces; IC $u(\bx,0)=u_{\mathrm{ex}}$, $u_t(\bx,0)=0$; $w_{\mathrm{PDE}}=1/(8\pi^2)^2$, unit BC/IC \\
\bottomrule
\end{tabular}}
\end{table}

\subsection{Forward PDEs Without Interior Observations}
\label{sec:bench_forward}

Across four forward PDEs and three random initializations (Table~\ref{tab:case5_pdes}), Case~5 compares Class~III $\mppinn$ (Algorithm~\ref{alg:class3}), five coordinate baselines (RFF-PINN, QRes, SPINN, FLS-PINN, and standard PINN), and a single-scale $C^0$ baseline ($64^2$/$64\times 101$ planes with a $\tanh$ MLP), alongside same-network $C^2$-AD ($n=1$) and equal-parameter multi-resolution $C^0$ ($\mathcal{S}_{\mathrm{B1}}$, $n=3$) ablations. All models train for $20{,}000$ cosine-decayed pure-Adam updates on identical Latin-hypercube collocation batches. Learning rates are selected strictly from physics residuals over $\{3\times 10^{-4}, 10^{-3}\}$: most configurations select $10^{-3}$ (with a $5\times$ higher plane rate for $\mppinn$), whereas $3\times 10^{-4}$ is selected for standard PINN on Allen--Cahn and for SPINN, FLS-PINN, and standard PINN on Klein--Gordon.

\section{Numerical Results: Sparse Flow Reconstruction and Extrapolation}
\label{sec:results}

\subsection{Overview of Assimilation Regimes and Paired Accuracy}
\label{sec:res_overview}

The inverse fluid benchmarks in Cases~1--4 span two distinct physical tasks that should not be conflated: (i)~\emph{out-of-window temporal forecasting} on oscillatory cylinder wakes (Cases~1 and~2, Sections~\ref{sec:res_f1}--\ref{sec:res_noise_transient}), where sparse sensors are observed only over a historical window $[t_0, t_H]$ and models extrapolate across $100$ future frames without further sensor input; and (ii)~\emph{within-window sparse withheld-frame reconstruction} on temporally aperiodic 2D and 3D turbulence (Cases~3 and~4, Sections~\ref{sec:res_2dturb}--\ref{sec:res_3dturb}), where sensors sample even frames and evaluation scores the withheld odd frames ($24$ interpolated interior frames plus $1$ terminal one-step frame in Case~3; $22$ plus $1$ in Case~4).

\begin{figure}[!tbp]
\centering
\includegraphics[width=\textwidth,height=0.60\textheight,keepaspectratio]{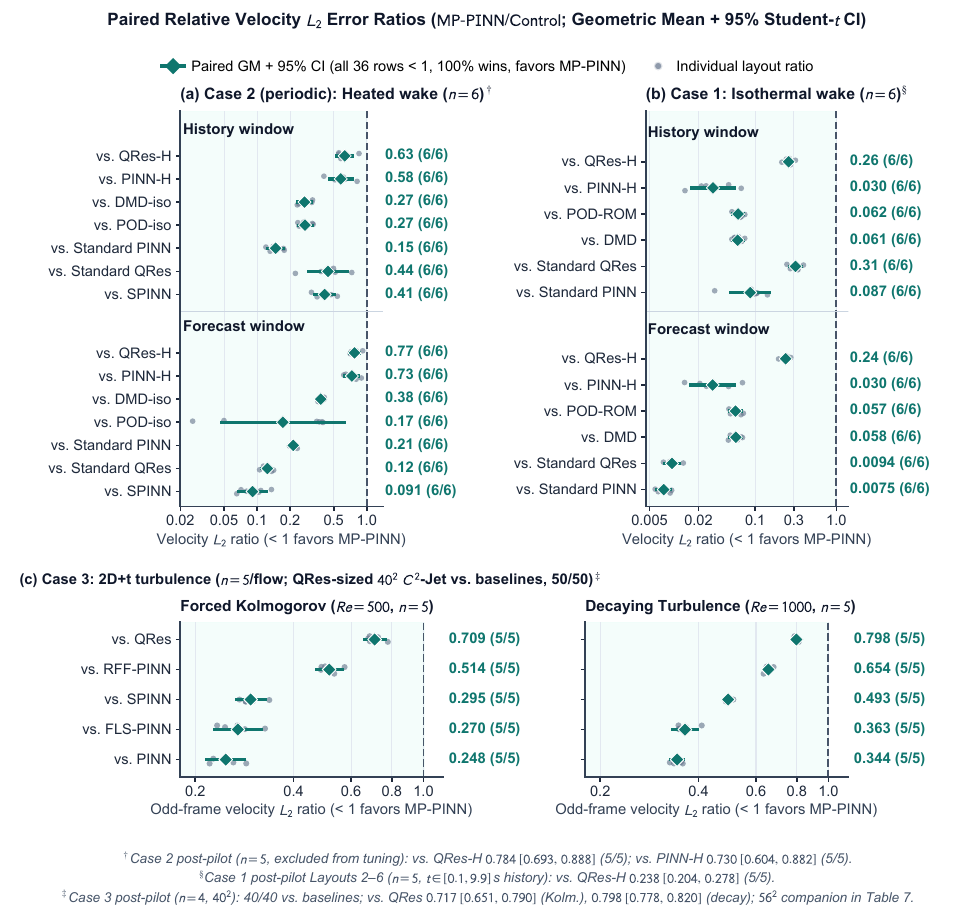}
\caption{Paired relative velocity error ratios across Cases~1--3 ($\mathrm{GM} < 1$, shaded, favors $\mppinn$; bars show $95\%$ Student-$t$ CIs; history top, forecast bottom in (a, b)). (a)~Case~2 periodic wake ($n=6$ layouts, $222.0\mathrm{k}$): $\mppinn$ achieves lower error than all controls on every layout, including the five unseen layouts (Layouts~2--6; Table~\ref{tab:f2_s9}). (b)~Case~1 isothermal wake ($n=6$ layouts, $230.5\mathrm{k}$): $\mppinn$ outperforms all controls on all six layouts and unseen Layouts~2--6 (Table~\ref{tab:f1_s12}). (c)~Case~3 2D turbulence ($n=5$ layouts per flow, $25$ withheld frames; $40^2$ Class~II, $164.7\mathrm{k}$): $\mppinn$ achieves lower velocity error across all $50$ paired comparisons (two flows $\times$ five layouts $\times$ five baselines), including unseen Layouts~2--5 ($56^2$ results in Table~\ref{tab:2d_turbulence_batch}).}
\label{fig:forest}
\end{figure}

\begin{figure}[!tbp]
\centering
\includegraphics[width=\textwidth]{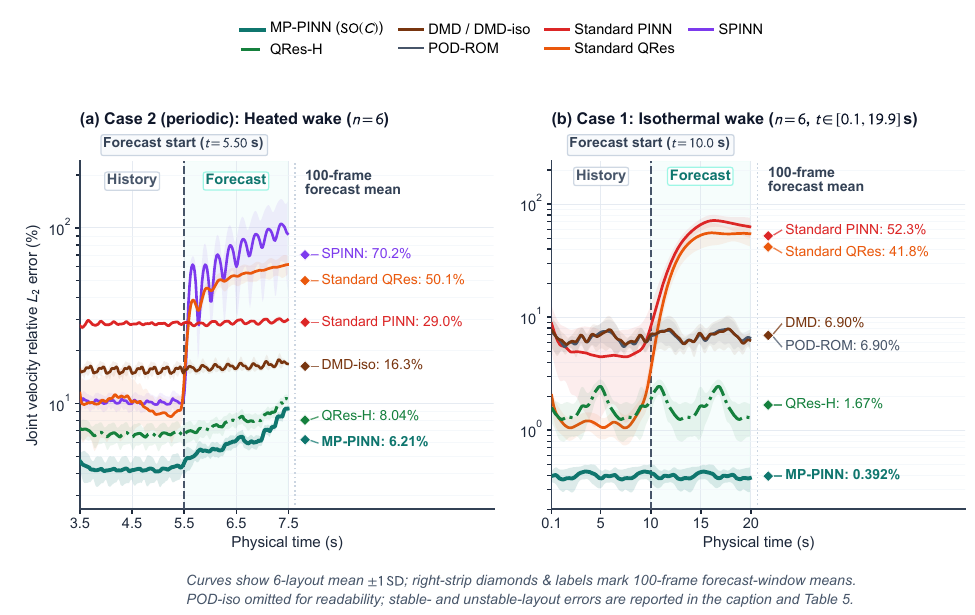}
\caption{Framewise joint velocity relative $L_2$ error trajectories $E(t)$ (mean $\pm 1\,\mathrm{SD}$ across $n=6$ layouts) from historical assimilation into extrapolation. Vertical dashed lines mark the first forecast frame ($5.50\,\mathrm{s}$ in Case~2; $10.0\,\mathrm{s}$ in Case~1), and right-hand diamonds and labels report $100$-frame forecast means. (a)~Case~2 periodic heated wake ($t \in [3.50, 7.48]\,\mathrm{s}$): Class~I $\mppinn$ ($4.24\%\to 6.21\%$) stays cleanly below $\qresh$ ($6.72\%\to 8.04\%$) across the entire window, whereas standard QRes and SPINN reach $50.1\%$ and $70.2\%$ ($\mathrm{POD\text{-}iso}$ is omitted for readability; it averages $16.77\%$ on four stable layouts and diverges to $232\%$ and $119\%$ on two unstable layouts, Table~\ref{tab:f2_s9}). (b)~Case~1 isothermal wake ($t \in [0.1, 19.9]\,\mathrm{s}$): Class~I $\mppinn$ maintains low error from history ($0.396\%$) through forecast ($0.392\%$; maximum of the six-layout mean trajectory, $0.431\%$), without evident secular growth, well below $\qresh$ ($1.671\%$).}
\label{fig:temporal}
\end{figure}

Figures~\ref{fig:forest} and~\ref{fig:temporal} summarize the cross-layout velocity comparisons across Cases~1--3 (detailed multi-layout means, paired geometric-mean ratios, $95\%$ confidence intervals, and held-out layout confirmations appear in Tables~\ref{tab:f1_s12}--\ref{tab:2d_turbulence_batch}). Across every paired sensor layout in Cases~1--3, $\mppinn$ achieves lower velocity error than all tested coordinate networks and modal ROMs, with all paired $95\%$ confidence intervals lying strictly below unity. In the periodic wakes (Figure~\ref{fig:temporal}), explicit harmonic embeddings ($\qresh$) largely suppress the severe out-of-window phase drift of aperiodic coordinate networks, and replacing the global coordinate trunk with two-level $C^2$ spatial spline planes plus an $\mathrm{SO}(C)$ latent rotation in Class~I $\mppinn$ lowers forecast velocity error further from $1.671\%$ to $0.392\%$ in Case~1 and from $8.04\%$ to $6.21\%$ in Case~2 using fewer than half the parameters of $\qresh$. In within-window 2D turbulence reconstruction (Case~3, Figure~\ref{fig:forest}(c)), the QRes-sized $40^2$ Class~II model outperforms all five coordinate baselines in velocity and vorticity on every layout, while the finer $56^2$ grid extends high-wavenumber spectral recovery.


\subsection{Out-of-Window Forecasting of an Isothermal Cylinder Wake (\texorpdfstring{$Re=100$}{Re=100})}
\label{sec:res_f1}

\begin{figure}[!tbp]
\centering
\includegraphics[width=0.95\textwidth]{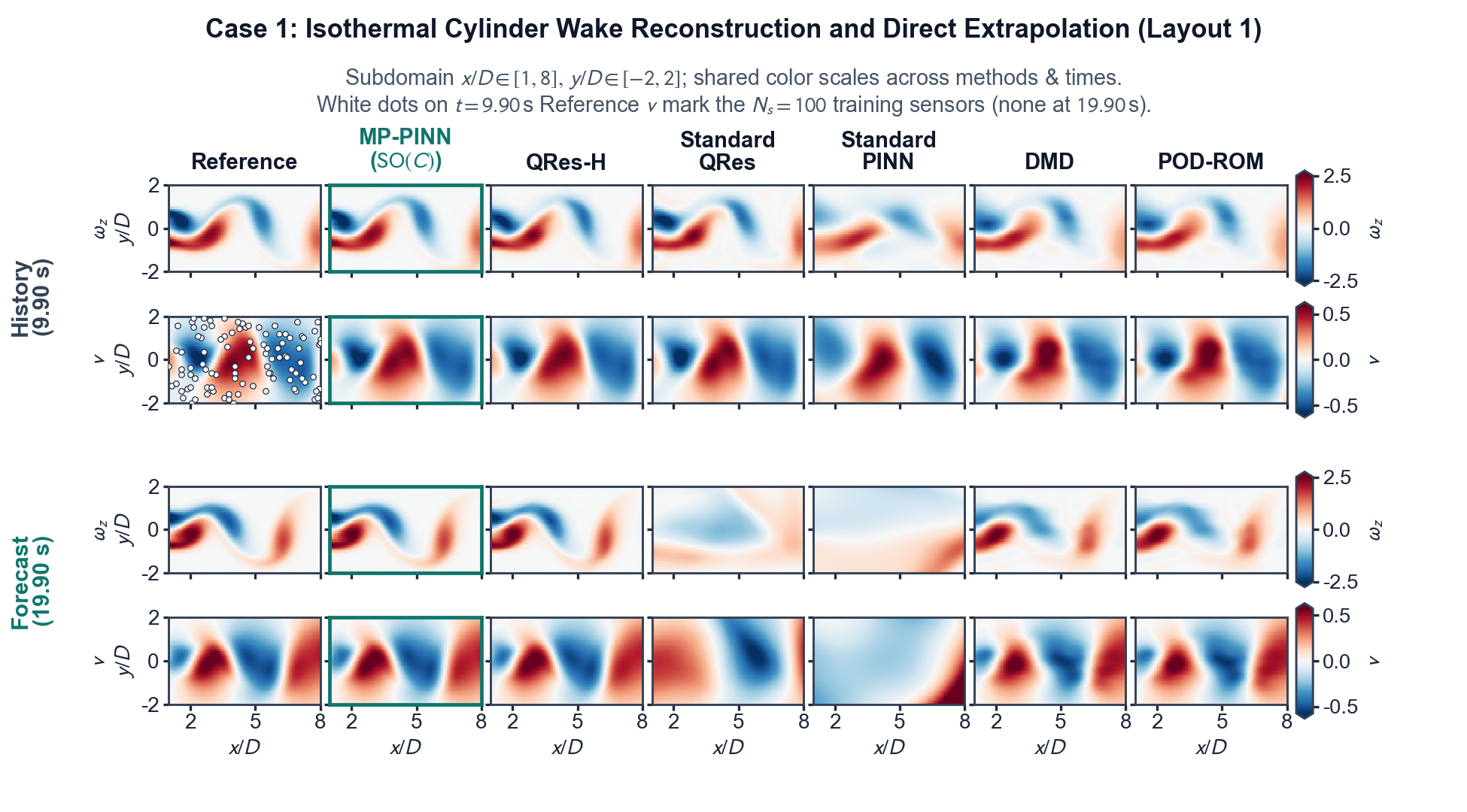}
\caption{Case~1 isothermal cylinder wake ($Re=100$, Layout~1, history $t\in[0.1,9.9]\,\mathrm{s}$, $x\in[1,8]$, $y\in[-2,2]$) across seven columns: Reference, $\mppinn$ ($\mathrm{SO}(C)$, $C^2$-Jet, $230.5\mathrm{k}$), $\qresh$, standard QRes, standard PINN, DMD, and POD-ROM. Rows~1--2 show end-of-history ($t=9.90\,\mathrm{s}$) vorticity $\omega_z$ and vertical velocity $v$; rows~3--4 show terminal forecast ($t=19.90\,\mathrm{s}$) fields. White dots mark the $N_s=100$ sensor locations. Layout~1 forecast velocity error for $\mppinn$ is $0.372\%$ ($r(\omega_z)=0.99964$; six-layout mean $0.392\%$, $r(\omega_z)=0.99952$, Table~\ref{tab:f1_s12}).}
\label{fig:f1_vortex}
\end{figure}

On the periodic K\'arm\'an vortex street ($99$ historical frames over $[0.1, 9.9]\,\mathrm{s}$ extrapolated across $100$ future frames $[10.0, 19.9]\,\mathrm{s}$ from $2.0\%$ spatial sensors; Table~\ref{tab:f1_s12} and Figure~\ref{fig:f1_vortex}), the tested aperiodic coordinate baselines fit the observed window accurately ($1.276\%$ for QRes and $5.100\%$ for standard PINN) but rapidly lose vortex phase coherence once sensor supervision stops, drifting above $41\%$ future error. The data-driven POD-ROM and DMD baselines preserve oscillation frequency through linear modal evolution but do not enforce Navier--Stokes residuals between sparse sensors, plateauing near $6.9\%$ future error.

Pairing off-grid MF-OMP frequency identification with the norm-preserving $\mathrm{SO}(C)$ temporal flow and $C^2$ spatial spline planes in Class~I $\mppinn$ ($230.5\mathrm{k}$ parameters) lowers future velocity error to $0.392\%$ and raises terminal vorticity correlation at $t=19.90\,\mathrm{s}$ to $r(\omega_z)=0.99952$ in $3.0\,\mathrm{min}$ of training ($179.6\pm 14.0\,\mathrm{s}$). Compared with the strongest harmonic coordinate control ($\qresh$, $1.671\%$ future error at $532.7\mathrm{k}$ parameters), local spline planes reduce forecast error on all six sensor layouts with a $4.21\times$ paired geometric-mean reduction (and $4.20\times$ on held-out Layouts~2--6, Table~\ref{tab:f1_s12}), with no evident secular error growth between historical assimilation ($0.396\%$) and the end of the $10\,\mathrm{s}$ forecast horizon (Figure~\ref{fig:temporal}(b)).

\paragraph{Analytical $C^2$-Jet Verification and Timing}
Because Class~I composes unwarped $C^2$ cubic B-splines, an analytic orthogonal exponential, and a smooth QRes decoder, interior $C^2$ velocity continuity ($C^1$ vorticity) holds everywhere. Gradient checks against identical-network reverse-mode AD confirm machine-level agreement in FP64 ($\le 1.6\times 10^{-14}$), while analytical $C^2$-Jet reduces per-step cost by $61.9\times$ uncompiled and $153.5\times$ compiled ($185.0\,\mathrm{s}$ full Layout~1 run).

\begin{table}[!hbp]
\centering
\caption{Case~1 isothermal cylinder wake ($Re=100$, $n=6$ random $N_s=100$ layouts; $99$-frame history $t \in [0.1, 9.9]\,\mathrm{s}$ to $100$-frame future $t \in [10.0, 19.9]\,\mathrm{s}$). Entries report history and future velocity relative $L_2$ errors (mean $\pm 1$ sample SD), terminal $r(\omega_z)$ at $t=19.90\,\mathrm{s}$, and paired future GM ratios $\mppinn/\mathrm{Control}$ ($<1$ favors $\mppinn$; $95\%$ Student-$t$ CIs). On the five unseen layouts (Layouts~2--6), $\mppinn$ averages $0.396\% \pm 0.067\%$ future velocity error (vs.\ $\qresh$: $\mathrm{GM}=0.2380\,[0.2036, 0.2783]$, $5/5$; vs.\ $\mathrm{PINN\text{-}H}$: $0.0321\,[0.0148, 0.0698]$, $5/5$). Aperiodic standard QRes and PINN use streamfunction outputs ($\mathrm{lr}=3\times 10^{-4}$ for PINN).}
\label{tab:f1_s12}
{\fontsize{7.5}{9.0}\selectfont
\setlength{\tabcolsep}{3.6pt}
\begin{tabular}{@{}lcccc@{}}
\toprule
Method (Configuration) & \shortstack{History\\$L_2$ (\%)} & \shortstack{Future\\$L_2$ (\%) $\downarrow$} & \shortstack{Terminal\\$r(\omega_z)$ $\uparrow$} & \shortstack{Paired Future GM\\{[95\% CI] (Favorable)}} \\
\midrule
$\mppinn$ ($\mathrm{SO}(C)$, $C^2$-Jet, $230.5\mathrm{k}$) & $\mathbf{0.396 \pm 0.063}$ & $\mathbf{0.392 \pm 0.061}$ & $\mathbf{0.99952}$ & --- \\
$\qresh$ (Harmonic QRes, $532.7\mathrm{k}$) & $1.562 \pm 0.401$ & $1.671 \pm 0.378$ & $0.99557$ & $0.2374\;[0.2109,\, 0.2672]$ ($6/6$) \\
$\mathrm{PINN\text{-}H}$ (Harmonic MLP, $464.1\mathrm{k}$) & $15.611 \pm 10.776$ & $15.627 \pm 10.584$ & $0.76219$ & $0.0299\;[0.0162,\, 0.0553]$ ($6/6$) \\
POD-ROM~\cite{sirovich1987pod,everson1995gappy} (Standard) & $6.436 \pm 1.131$ & $6.898 \pm 1.257$ & $0.95784$ & $0.0571\;[0.0481,\, 0.0677]$ ($6/6$) \\
DMD~\cite{schmid2010dmd,kutz2016dmdbook} (Standard) & $6.542 \pm 1.347$ & $6.904 \pm 1.736$ & $0.96244$ & $0.0577\;[0.0488,\, 0.0683]$ ($6/6$) \\
Standard QRes~\cite{bu2021qres} & $1.276 \pm 0.278$ & $41.783 \pm 7.574$ & $0.18145$ & $0.0094\;[0.0077,\, 0.0115]$ ($6/6$) \\
Standard PINN~\cite{raissi2019pinn} & $5.100 \pm 3.213$ & $52.300 \pm 6.472$ & $0.15548$ & $0.0075\;[0.0061,\, 0.0091]$ ($6/6$) \\
\bottomrule
\end{tabular}}
\end{table}

\FloatBarrier
\subsection{Heated Channel Wake Forecasting Under a Simplified Effective Prior}
\label{sec:res_f2}

\begin{figure}[!tbp]
\centering
\includegraphics[width=\textwidth,height=0.68\textheight,keepaspectratio]{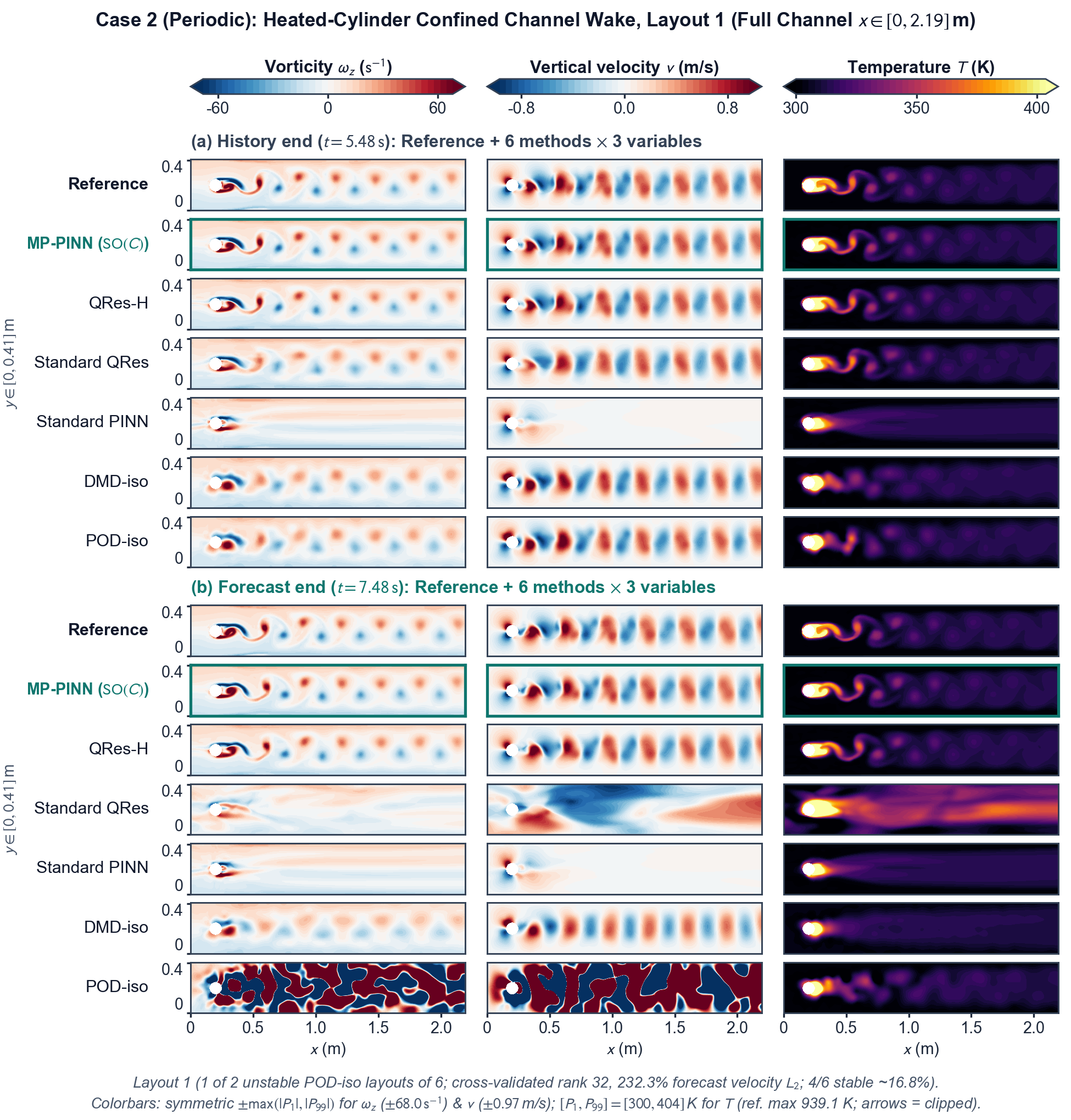}
\caption{Case~2 periodic heated channel wake on Layout~1 (one of the two layouts where $\mathrm{POD\text{-}iso}$ selects unstable rank $r=32$): (a)~end of history ($t=5.48\,\mathrm{s}$) above (b)~end of forecast ($t=7.48\,\mathrm{s}$), showing Reference and six methods across $\omega_z$, $v$, and $T$, with $\mppinn$ ($\mathrm{SO}(C)$, $C^2$-Jet, $222.0\mathrm{k}$) highlighted in teal. Signed $\omega_z$ and $v$ use symmetric limits $\pm 68.0\,\mathrm{s}^{-1}$ and $\pm 0.97\,\mathrm{m/s}$; $T$ uses $[300, 404]\,\mathrm{K}$ with saturation extensions, clipping the hot near-cylinder zone below the $939.1\,\mathrm{K}$ snapshot maximum ($942.7\,\mathrm{K}$ across all $200$ scored frames). Layout~1 forecast errors for $\mppinn$ are $6.01\%$ velocity and $46.69\%$ $T_{\mathrm{anom}}$ ($6.21\%$ and $47.94\%$ six-layout means, Table~\ref{tab:f2_s9}).}
\label{fig:f2_main}
\end{figure}

Case~2 evaluates out-of-window wake forecasting under deliberate physical model misspecification: the reference data come from a confined variable-density heated cylinder wake ($T\in[300.0, 942.7]\,\mathrm{K}$, density ratio $3.14$), whereas all neural models enforce an intentionally simplified constant-property incompressible Navier--Stokes and passive-advection--diffusion prior with jointly learned effective transport coefficients $(\alpha,\hat{\nu},\hat{\kappa})$ (Eqs.~\eqref{eq:continuity}--\eqref{eq:energy}). Across six $2.0\%$ uniform sensor layouts (Table~\ref{tab:f2_s9} and Figure~\ref{fig:f2_main}), Class~I $\mppinn$ ($222.0\mathrm{k}$ parameters) achieves the lowest velocity and temperature forecast errors on every layout while finishing in $613.2\pm 75.8\,\mathrm{s}$ ($10.2\,\mathrm{min}$, $8.5\text{--}9.2\times$ faster than $\qresh$ and $\mathrm{PINN\text{-}H}$). Mean $100$-frame future velocity error drops to $6.21\%$ (a $22.7\%$ paired reduction below $\qresh$ at $8.04\%$ and $26.8\%$ below $\mathrm{PINN\text{-}H}$ at $8.51\%$; held-out Layouts~2--6 average $6.25\%$, Table~\ref{tab:f2_s9}), maintaining coherent downstream vortex shedding throughout the forecast window (far-wake vorticity correlation $r(\omega_z)=0.9775$ and RMS retention $1.0057$).

\paragraph{Thermal Boundary-Layer Residual and Modal Rank Instability}
Reporting both absolute Kelvin error ($E_{T,\mathrm{abs}}=4.43\%$) and ambient-subtracted anomaly error ($E_{T,\mathrm{anom}}=47.94\%$, versus $55.03\%$ for $\qresh$ and $54.57\%$ for $\mathrm{PINN\text{-}H}$; Table~\ref{tab:f2_s9}) clarifies what the simplified thermal prior resolves and where it reaches its limit. Upstream of the cylinder, temperature RMSE is only $0.43\pm 0.61\,\mathrm{K}$, and Figure~\ref{fig:f2_main}(b) shows that the downstream convected thermal plumes remain well aligned in phase. By contrast, thermal error concentrates sharply inside the thin near-cylinder boundary layer ($128.2\pm 22.3\,\mathrm{K}$ local RMSE), where gas temperature peaks at $942.7\,\mathrm{K}$: at $2.0\%$ spatial sensor density, an unforced constant-property advection--diffusion prior is insufficient to resolve the steep variable-density wall thermal gradient. Among classical modal baselines, isotropic-RBF $\mathrm{POD\text{-}iso}$ illustrates a distinct failure mode: although four stable layouts average $16.77\%$ velocity error, historical cross-validation selects rank $r=32$ on Layouts~1 and~4 for a negligible historical validation gain, introducing an unstable discrete eigenvalue that amplifies forecast velocity error to $232.3\%$ and $118.9\%$.

\paragraph{Effective Transport Parameters and Spatial--Spectral Diagnostics}
Across all six layouts, Class~I $\mppinn$ converges to consistent effective prior coefficients ($\alpha = 0.981 \pm 0.003$, $\nu_{\mathrm{eff}} = (2.86 \pm 0.28)\times 10^{-4}\,\mathrm{m^2/s}$, $\kappa_{\mathrm{eff}} = (7.35 \pm 0.47)\times 10^{-4}\,\mathrm{m^2/s}$, giving $Re_D = 353 \pm 37$ and $Pr_{\mathrm{eff}} = 0.388 \pm 0.024$), closely matching the values inferred by $\qresh$ and $\mathrm{PINN\text{-}H}$. Because the governing prior omits variable-density dilatation and thermal expansion, $Pr_{\mathrm{eff}}\approx 0.39$ acts as an effective bulk-wake surrogate rather than a measurement of molecular air Prandtl number ($Pr\approx 0.7$). Direct AD verification confirms FP64 gradient parity ($\le 2.3\times 10^{-16}$) with a $25.4\times$ steady per-step speedup over identical-network AD ($470.1\,\mathrm{s}$ full Layout~1 run).

\begin{table}[!hbp]
\centering
\caption{Case~2 periodic heated channel wake ($n=6$ uniform $N_s=265$ layouts; all $13{,}246$ nodes over $100$ history frames $[3.50,5.48]\,\mathrm{s}$ and $100$ future frames $[5.50,7.48]\,\mathrm{s}$, mean $\pm 1$ sample SD; matched $\lambda_{\mathrm{PDE}}=10^{-4}$ approximate constant-property prior). Primary row reports Class~I $\mppinn$ ($C^2$-Jet, $222.0\mathrm{k}$ parameters, $10.2\,\mathrm{min}$ mean wall time) alongside external controls. On the five unseen layouts (Layouts~2--6, velocity $6.25\%$, $T_{\mathrm{anom}}$ $48.19\%$), paired GMs remain strictly below unity against $\qresh$ (vel.\ $0.7841\,[0.6928, 0.8875]$, $T_{\mathrm{anom}}$ $0.8869\,[0.8035, 0.9789]$, both $5/5$) and $\mathrm{PINN\text{-}H}$ (vel.\ $0.7298\,[0.6039, 0.8820]$, $T_{\mathrm{anom}}$ $0.8899\,[0.7952, 0.9959]$, both $5/5$). Block~B temperature GMs use $T_{\mathrm{anom}}$. $^*$On Layouts~1 and~4, $\mathrm{POD\text{-}iso}$ selects unstable rank $r=32$ (diverging to $232.3\%$ and $118.9\%$; the four stable layouts average $16.77\%\pm 0.90\%$).}
\label{tab:f2_s9}
{\fontsize{7.3}{8.6}\selectfont
\setlength{\tabcolsep}{2.2pt}
\renewcommand{\arraystretch}{1.16}
\begin{tabular}{@{}lccccc@{}}
\toprule
\multicolumn{6}{l}{\textit{Block A: History velocity and future velocity/temperature errors (\%, mean $\pm 1$ SD)}} \\
\midrule
Method (Category) & History Velocity & Future Velocity $\downarrow$ & Future $T_{\mathrm{abs}}$ $\downarrow$ & Future $T_{\mathrm{anom}}$ $\downarrow$ & $\mathrm{RMSE}/T_{\mathrm{scale}}$ $\downarrow$ \\
\midrule
$\mppinn$ ($\mathrm{SO}(C)$, $222.0\mathrm{k}$) & $\mathbf{4.24 \pm 0.65}$ & $\mathbf{6.21 \pm 0.42}$ & $\mathbf{4.43 \pm 0.65}$ & $\mathbf{47.94 \pm 7.08}$ & $\mathbf{49.19 \pm 7.27}$ \\
$\qresh$ (Harmonic QRes, $533.0\mathrm{k}$) & $6.72 \pm 0.86$ & $8.04 \pm 0.70$ & $5.08 \pm 0.59$ & $55.03 \pm 6.35$ & $56.46 \pm 6.51$ \\
$\mathrm{PINN\text{-}H}$ (Harmonic MLP, $464.4\mathrm{k}$) & $7.32 \pm 1.16$ & $8.51 \pm 0.93$ & $5.04 \pm 0.55$ & $54.57 \pm 5.94$ & $55.98 \pm 6.09$ \\
$\mathrm{DMD\text{-}iso}$ (Isotropic RBF) & $15.51 \pm 0.62$ & $16.31 \pm 0.52$ & $6.49 \pm 0.41$ & $70.26 \pm 4.48$ & $72.08 \pm 4.60$ \\
Standard PINN~\cite{raissi2019pinn} & $28.47 \pm 0.12$ & $29.01 \pm 0.35$ & $6.61 \pm 0.26$ & $71.56 \pm 2.79$ & $73.41 \pm 2.87$ \\
POD-ROM~\cite{sirovich1987pod} (Standard) & $32.41 \pm 0.19$ & $32.39 \pm 0.19$ & $7.60 \pm 0.26$ & $82.30 \pm 2.77$ & $84.43 \pm 2.84$ \\
DMD~\cite{schmid2010dmd} (Standard) & $32.43 \pm 0.18$ & $32.49 \pm 0.18$ & $7.65 \pm 0.31$ & $82.81 \pm 3.35$ & $84.95 \pm 3.44$ \\
Standard QRes~\cite{bu2021qres} & $9.87 \pm 3.14$ & $50.07 \pm 4.62$ & $8.39 \pm 0.80$ & $90.86 \pm 8.63$ & $93.23 \pm 8.86$ \\
$\mathrm{POD\text{-}iso}$ (Isotropic RBF)$^*$ & $15.35 \pm 0.60$ & $69.71 \pm 89.53^*$ & $6.98 \pm 0.39$ & $75.53 \pm 4.26$ & $77.49 \pm 4.37$ \\
SPINN~\cite{cho2023separable} & $10.21 \pm 1.01$ & $70.23 \pm 18.61$ & $10.82 \pm 4.35$ & $117.05 \pm 47.06$ & $120.11 \pm 48.28$ \\
\midrule
\multicolumn{6}{l}{\textit{Block B: Paired geometric-mean error ratios $\mppinn$ ($\mathrm{SO}(C)$) / Control (GM [95\% CI] and favorable counts)}} \\
\midrule
Method (Category) & \multicolumn{2}{c}{Paired Velocity GM [95\% CI] (Favorable)} & \multicolumn{3}{c}{Paired Temperature GM [95\% CI] (Favorable)} \\
\midrule
$\mppinn$ ($\mathrm{SO}(C)$, $222.0\mathrm{k}$) & \multicolumn{2}{c}{---} & \multicolumn{3}{c}{---} \\
$\qresh$ (Harmonic QRes) & \multicolumn{2}{c}{$0.7734\;[0.6996,\, 0.8548]$ ($6/6$)} & \multicolumn{3}{c}{$0.8678\;[0.7906,\, 0.9526]$ ($6/6$)} \\
$\mathrm{PINN\text{-}H}$ (Harmonic MLP) & \multicolumn{2}{c}{$0.7319\;[0.6341,\, 0.8447]$ ($6/6$)} & \multicolumn{3}{c}{$0.8745\;[0.7944,\, 0.9628]$ ($6/6$)} \\
$\mathrm{DMD\text{-}iso}$ (Isotropic RBF) & \multicolumn{2}{c}{$0.3802\;[0.3576,\, 0.4042]$ ($6/6$)} & \multicolumn{3}{c}{$0.6769\;[0.5965,\, 0.7682]$ ($6/6$)} \\
Standard PINN~\cite{raissi2019pinn} & \multicolumn{2}{c}{$0.2137\;[0.2003,\, 0.2279]$ ($6/6$)} & \multicolumn{3}{c}{$0.6640\;[0.5805,\, 0.7596]$ ($6/6$)} \\
POD-ROM~\cite{sirovich1987pod} (Standard) & \multicolumn{2}{c}{$0.1913\;[0.1791,\, 0.2044]$ ($6/6$)} & \multicolumn{3}{c}{$0.5773\;[0.4804,\, 0.6936]$ ($6/6$)} \\
DMD~\cite{schmid2010dmd} (Standard) & \multicolumn{2}{c}{$0.1908\;[0.1785,\, 0.2039]$ ($6/6$)} & \multicolumn{3}{c}{$0.5738\;[0.4826,\, 0.6823]$ ($6/6$)} \\
Standard QRes~\cite{bu2021qres} & \multicolumn{2}{c}{$0.1242\;[0.1108,\, 0.1393]$ ($6/6$)} & \multicolumn{3}{c}{$0.5245\;[0.4273,\, 0.6437]$ ($6/6$)} \\
$\mathrm{POD\text{-}iso}$ (Isotropic RBF)$^*$ & \multicolumn{2}{c}{$0.1722\;[0.0473,\, 0.6275]$ ($6/6$)} & \multicolumn{3}{c}{$0.6295\;[0.5407,\, 0.7329]$ ($6/6$)} \\
SPINN~\cite{cho2023separable} & \multicolumn{2}{c}{$0.0910\;[0.0679,\, 0.1220]$ ($6/6$)} & \multicolumn{3}{c}{$0.4291\;[0.2890,\, 0.6371]$ ($6/6$)} \\
\bottomrule
\end{tabular}}
\end{table}
\FloatBarrier

\begin{figure}[!tbp]
\centering
\includegraphics[width=\textwidth]{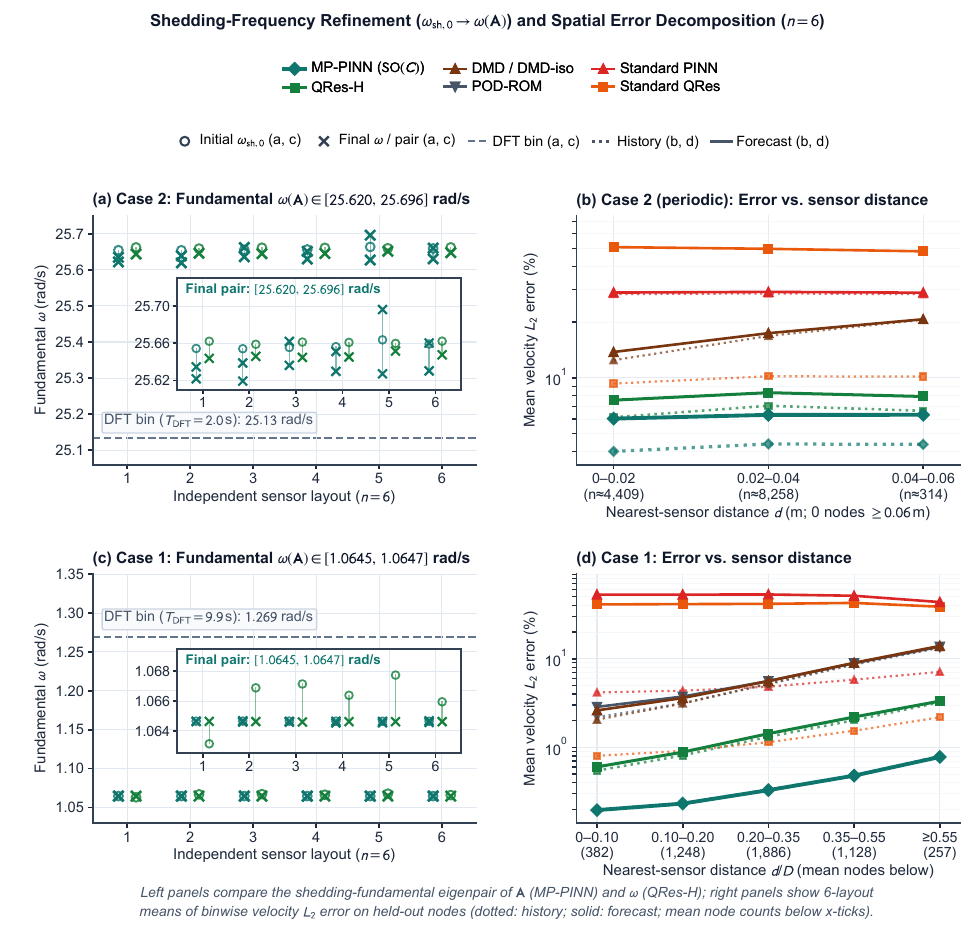}
\caption{Shedding-frequency refinement and distance-stratified error diagnostics across six layouts in Case~2 periodic forecasting (top) and Case~1 (bottom). Left~(a, c): history-only initialized shedding mode $\omega_{\mathrm{sh},0}$ ($\circ$, reserved distinct from the smallest sorted mode $\omega_{1,0}$) and trained shedding-fundamental eigenpairs of $\mathbf{A}$ for $\mppinn$ or scalar $\omega$ for $\qresh$ ($\times$) versus the finite-window DFT peak (gray dashed line); insets resolve the narrow trained bands ($[25.620, 25.696]\,\mathrm{rad/s}$ in Case~2; $[1.0645, 1.0647]\,\mathrm{rad/s}$ in Case~1). Right~(b, d): historical (dotted) and forecast (solid) velocity relative $L_2$ errors stratified by Euclidean distance to the nearest sensor, with mean held-out node counts shown along each horizontal axis.}
\label{fig:spectral_spatial}
\end{figure}

Figure~\ref{fig:spectral_spatial} illustrates two key mechanisms behind Class~I's forecast accuracy across Cases~1 and~2. First, continuous MF-OMP initialization followed by joint $\mathrm{SO}(C)$ optimization locks the shedding eigenpairs into narrow bands ($[25.620, 25.696]\,\mathrm{rad/s}$ in Case~2 and $[1.06454, 1.06468]\,\mathrm{rad/s}$ in Case~1), avoiding the coarse DFT bin offset shown by the dashed lines. Second, stratifying holdout error by distance to the nearest sensor shows that local $C^2$ spline planes coupled with PDE residuals keep forecast velocity error nearly uniform across wide sensor gaps ($6.03\%\text{--}6.32\%$ in Case~2 and $0.196\%\text{--}0.779\%$ in Case~1), whereas interpolation-based DMD degrades steeply away from sensors (climbing to $20.72\%$ in Case~2 and $13.96\%$ in Case~1).

\subsection{Sensor-Noise Sensitivity and Nonperiodic Startup Transient Boundary}
\label{sec:res_noise_transient}

\begin{figure}[!tbp]
\centering
\includegraphics[width=0.90\textwidth]{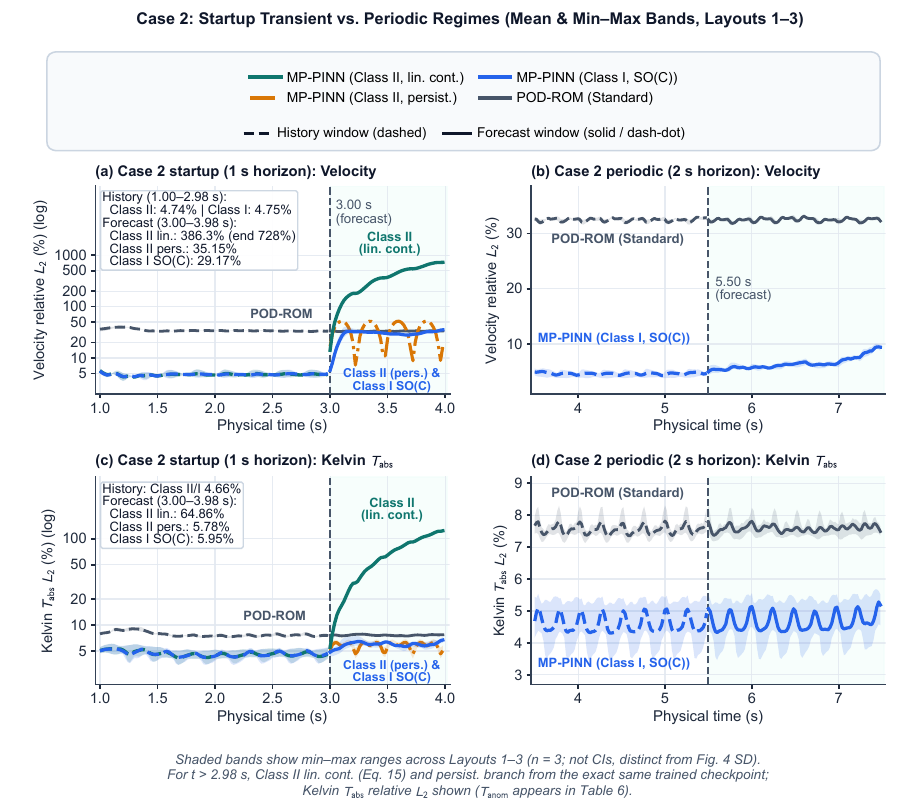}
\caption{Regime boundary contrasting the Case~2 nonperiodic startup transient ($1\,\mathrm{s}$ future horizon $[3.00, 3.98]\,\mathrm{s}$ after history $[1.00, 2.98]\,\mathrm{s}$; left panels a, c, log y-axes) against Case~2 periodic forecasting ($2\,\mathrm{s}$ future horizon $[5.50, 7.48]\,\mathrm{s}$ after history $[3.50, 5.48]\,\mathrm{s}$; right panels b, d, linear y-axes) across Layouts~1--3 ($n=3$). Curves show layout means (dashed: history; solid or dash-dot: forecast) and shaded bands denote \emph{min--max ranges} across the three layouts for Class~II nonperiodic $\mppinn$ ($239{,}047$ parameters) branching at $t=2.98\,\mathrm{s}$ from the exact same checkpoint into Eq.~\eqref{eq:lin_extrap} linear continuation (teal) and last-frame persistence (amber dash-dot), Class~I $\mathrm{SO}(C)$ $\mppinn$ ($222{,}023$ parameters, blue), and standard POD-ROM (slate gray). Temperature panels display Kelvin $T_{\mathrm{abs}}$ relative $L_2$ error ($T_{\mathrm{anom}}$ appears in Table~\ref{tab:noise_transient}).}
\label{fig:transient}
\end{figure}

We next evaluate Class~I and Class~II $\mppinn$ ($C^2$-Jet) under two practical perturbations of Case~2: synthetic Gaussian noise in historical training observations, evaluated over the $2\,\mathrm{s}$ periodic forecast horizon ($t\in[5.50, 7.48]\,\mathrm{s}$), and loss of periodicity during the $1\,\mathrm{s}$ startup-transient horizon ($t\in[3.00, 3.98]\,\mathrm{s}$), summarized in Table~\ref{tab:noise_transient} and Fig.~\ref{fig:transient}. In the startup-transient panel, Class~I is included alongside Class~II to contrast periodic and nonperiodic extrapolation during wake growth.
\FloatBarrier

\begin{table}[!hbp]
\centering
\caption{Case~2 sensor-noise sensitivity and startup-transient boundary for Class~I and Class~II $\mppinn$ ($C^2$-Jet). Panels~A1--A2 ($n=6$ layouts, $2\,\mathrm{s}$ periodic horizon $[5.50,7.48]\,\mathrm{s}$): future velocity and Kelvin $T_{\mathrm{abs}}$ errors under $\sigma\in\{0\%,2\%,5\%\}$ Gaussian noise in historical observations, scored against clean truth (parentheses give the noisy-to-clean error ratio for each method). Panel~B ($n=3$ layouts, $1\,\mathrm{s}$ startup $[3.00,3.98]\,\mathrm{s}$ after $[1.00,2.98]\,\mathrm{s}$, using the startup temperature scales in Section~\ref{sec:governing}): Class~II ($239.0\mathrm{k}$) evaluated under Eq.~\eqref{eq:lin_extrap} linear continuation and last-frame persistence from the same trained model (persistence's lower terminal velocity error $16.97\%$ reflects shedding-phase realignment near $t=3.98\,\mathrm{s}$), compared with Class~I ($222.0\mathrm{k}$) and POD-ROM.}
\label{tab:noise_transient}
{\fontsize{7.5}{9.0}\selectfont
\setlength{\tabcolsep}{3.6pt}
\begin{tabular}{lccc}
\toprule
\multicolumn{4}{l}{\textit{Panel A1: Case~2 Sensor-Noise Sensitivity: Future Velocity $L_2$ (\%) ($n=6$, $2\,\mathrm{s}$ horizon $[5.50, 7.48]\,\mathrm{s}$)}} \\
\midrule
Method & $\sigma = 0\%$ (Clean) & $\sigma = 2\%$ (Noisy/Clean GM) & $\sigma = 5\%$ (Noisy/Clean GM) \\
\midrule
$\mppinn$ ($\mathrm{SO}(C)$, $222.0\mathrm{k}$) & $\mathbf{6.21 \pm 0.42}$ & $\mathbf{6.23 \pm 0.43}$ ($1.003$) & $\mathbf{6.34 \pm 0.43}$ ($1.021$) \\
$\qresh$ (Harmonic QRes, $533.0\mathrm{k}$) & $8.04 \pm 0.70$ & $8.09 \pm 0.75$ ($1.006$) & $8.15 \pm 0.74$ ($1.013$) \\
POD-ROM (Standard) & $32.39 \pm 0.19$ & $32.40 \pm 0.19$ ($1.000$) & $32.39 \pm 0.19$ ($1.000$) \\
DMD (Standard) & $32.49 \pm 0.18$ & $32.49 \pm 0.18$ ($1.000$) & $32.48 \pm 0.17$ ($1.000$) \\
\midrule
\multicolumn{4}{l}{\textit{Panel A2: Case~2 Sensor-Noise Sensitivity: Future Kelvin Temperature $T_{\mathrm{abs}}$ $L_2$ (\%) ($n=6$; $T_{\mathrm{anom}}$ in text)}} \\
\midrule
Method & $\sigma = 0\%$ (Clean) & $\sigma = 2\%$ (Noisy/Clean GM) & $\sigma = 5\%$ (Noisy/Clean GM) \\
\midrule
$\mppinn$ ($\mathrm{SO}(C)$, $222.0\mathrm{k}$) & $\mathbf{4.43 \pm 0.65}$ & $\mathbf{4.43 \pm 0.67}$ ($0.999$) & $\mathbf{4.43 \pm 0.64}$ ($1.001$) \\
$\qresh$ (Harmonic QRes, $533.0\mathrm{k}$) & $5.08 \pm 0.59$ & $5.08 \pm 0.59$ ($1.000$) & $5.10 \pm 0.59$ ($1.002$) \\
POD-ROM (Standard) & $7.60 \pm 0.26$ & $7.60 \pm 0.26$ ($1.000$) & $7.60 \pm 0.25$ ($1.000$) \\
DMD (Standard) & $7.65 \pm 0.31$ & $7.65 \pm 0.31$ ($1.000$) & $7.64 \pm 0.31$ ($0.999$) \\
\bottomrule
\end{tabular}

\vspace{4pt}
\setlength{\tabcolsep}{2.1pt}
\begin{tabular}{lcccc}
\toprule
\multicolumn{5}{l}{\textit{Panel B: Case~2 Nonperiodic Startup Transient ($n=3$, History $[1.00,2.98]\,\mathrm{s}$, $1\,\mathrm{s}$ Future $[3.00,3.98]\,\mathrm{s}$)}} \\
\midrule
Method & \shortstack{History\\Velocity (\%)} & \shortstack{History\\$T_{\mathrm{abs}} / T_{\mathrm{anom}}$ (\%)} & \shortstack{Future Velocity\\(\%) [Terminal]} & \shortstack{Future\\$T_{\mathrm{abs}} / T_{\mathrm{anom}}$ (\%)} \\
\midrule
$\mppinn$ (Class~II, Eq.~\eqref{eq:lin_extrap}, $239.0\mathrm{k}$) & $\mathbf{4.74 \pm 0.46}$ & $\mathbf{4.66 \pm 0.57}$ / $49.30$ & $386.30 \pm 6.81$ [$727.9$] & $64.86 \pm 1.62$ / $702.63$ \\
$\mppinn$ (Class~II, persistence, same model) & $\mathbf{4.74 \pm 0.46}$ & $\mathbf{4.66 \pm 0.57}$ / $49.30$ & $35.15 \pm 0.04$ [$16.97$] & $\mathbf{5.78 \pm 0.51}$ / $\mathbf{62.69}$ \\
$\mppinn$ (Class~I, $\mathrm{SO}(C)$, $222.0\mathrm{k}$) & $4.75 \pm 0.48$ & $4.66 \pm 0.59$ / $49.32$ & $\mathbf{29.17 \pm 1.97}$ [$35.33$] & $5.95 \pm 0.45$ / $64.57$ \\
POD-ROM (Standard) & $34.60 \pm 0.34$ & $7.81 \pm 0.18$ / $82.60$ & $33.31 \pm 0.15$ [$33.69$] & $7.64 \pm 0.07$ / $82.84$ \\
\bottomrule
\end{tabular}}
\end{table}

\paragraph{Sensor-Noise Sensitivity}
Adding zero-mean Gaussian noise at $\sigma \in \{2\%, 5\%\}$ ($\approx 34$ and $26\,\mathrm{dB}$ SNR) to the historical training sensors while scoring against clean future reference fields barely perturbs Class~I $\mppinn$ (Table~\ref{tab:noise_transient}, Panels~A1--A2). Mean forecast velocity error rises from $6.21\%$ (clean) to $6.23\%$ at $\sigma=2\%$ and $6.34\%$ at $\sigma=5\%$, while Kelvin temperature error remains at $4.43\%$ ($47.92\%\text{--}47.98\%$ anomaly error). All evaluated models exhibit low relative sensitivity to $2\%\text{--}5\%$ zero-mean Gaussian noise at these SNRs ($1.000\text{--}1.021$ noisy/clean GM ratios), and $\mppinn$ preserves its direct accuracy margin and lower cross-layout dispersion ($\pm 0.43\%$ versus $\pm 0.75\%$ for $\qresh$) on all six layouts at every noise level.

\paragraph{Nonperiodic Startup Transient Boundary}
Panel~B of Table~\ref{tab:noise_transient} and Figure~\ref{fig:transient} test the physical boundary of periodic latent flows on the developing wake startup interval ($[1.00, 2.98]\,\mathrm{s}$ history extrapolated to $[3.00, 3.98]\,\mathrm{s}$ across Layouts~1--3). Inside the observed transient window, nonperiodic Class~II space--time planes ($239.0\mathrm{k}$ parameters, matching FP64 reverse-mode AD at a $32.3\times$ per-step speedup) and Class~I reconstruct the developing flow equally well ($4.74\%$ and $4.75\%$ velocity error, versus $34.60\%$ for POD-ROM). Past $t=2.98\,\mathrm{s}$, however, extrapolating an unsettled, growing wake exposes the structural limits of both representations: linear continuation of the Class~II time planes (Eq.~\eqref{eq:lin_extrap}) diverges rapidly ($386.30\%$ velocity error), whereas holding the final reconstructed state from the same checkpoint bounds error at $35.15\%$. Meanwhile, Class~I $\mathrm{SO}(C)$ remains bounded without divergence ($29.17\%$ velocity, $5.95\%$ $T_{\mathrm{abs}}$), but its nearly fivefold error increase relative to saturated periodic shedding ($6.21\%\to 29.17\%$) reflects the inherent mismatch between a norm-preserving orthogonal carrier and nonperiodic wake growth.

\subsection{Within-Window Reconstruction of Two-Dimensional Turbulence}
\label{sec:res_2dturb}

\begin{figure}[!hbp]
\centering
\includegraphics[width=0.96\textwidth]{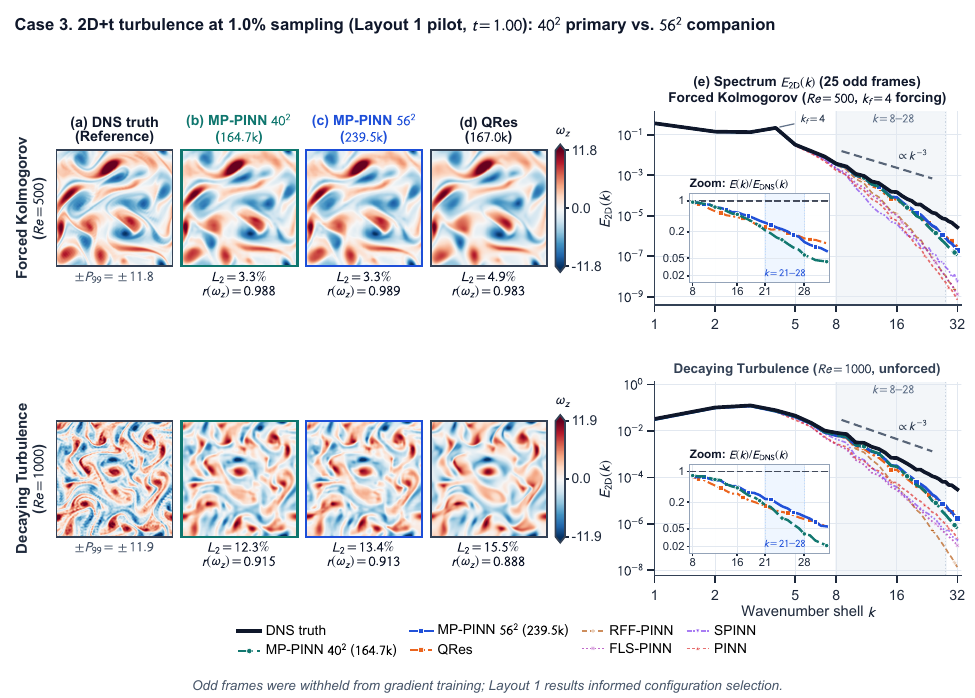}
\caption{Case~3 two-dimensional turbulence at $1.0\%$ sampling across two distinct DNS benchmarks: forced Kolmogorov flow (top; $Re=500$, $f_x=\sin(4y)$ forcing peak at $k_f=4$) and unforced decaying turbulence (bottom; $Re=1000$, broadband decay with higher high-wavenumber energy). All panels use Layout~1; spectra are averaged over the $25$ scored frames. Columns~(a--d) display instantaneous Layout~1 midpoint vorticity maps ($t=1.00$) for DNS (with single-frame $\pm P_{99}$ color limits below~(a)), the approximately QRes-sized $40^2$ Class~II $\mppinn$ ($C^2$-Jet, $164.7\mathrm{k}$), the higher-resolution $56^2$ configuration ($239.5\mathrm{k}$), and QRes ($167.0\mathrm{k}$); values beneath reconstructed maps~(b--d) report Layout~1 averages across all $25$ odd evaluation frames. Column~(e) compares each flow's full $k=1\text{--}32$ DNS and reconstructed energy spectra averaged over the $25$ odd frames across all models (shaded band: $k=8\text{--}28$; dashed guides mark the 2D enstrophy-cascade reference slope $k^{-3}$; insets zoom the relative energy ratio $E(k)/E_{\mathrm{DNS}}(k)$ for $40^2$, $56^2$, and QRes over $k=8\text{--}32$, with $k=21\text{--}28$ highlighted), illustrating how $56^2$ substantially narrows the $k=21\text{--}28$ roll-off relative to $40^2$ and approaches or exceeds QRes.}
\label{fig:case3_2dturb}
\end{figure}

Unlike the out-of-window wake forecasts in Cases~1 and~2, Case~3 evaluates \emph{within-window} spatiotemporal reconstruction on temporally aperiodic 2D forced Kolmogorov flow ($Re=500$) and decaying turbulence ($Re=1000$): $1.0\%$ spatial sensors are observed on $25$ even frames, and models are scored across the $25$ withheld odd frames ($24$ interpolated interior frames plus the terminal one-step frame $t=1.96$; Table~\ref{tab:2d_turbulence_batch} and Figure~\ref{fig:case3_2dturb}). We compare two Class~II space--time $C^2$-Jet resolutions against five coordinate baselines across five sensor layouts: a parameter-matched $40^2$ grid ($164.7\mathrm{k}$ parameters, matching QRes at $167.0\mathrm{k}$) and a finer $56^2$ grid ($239.5\mathrm{k}$ parameters) with stronger smoothness regularization ($\lambda_{\mathrm{TV}}=10^{-3}$).

\paragraph{Field Accuracy and the Resolution--Sparsity Trade-Off}
In physical space (Table~\ref{tab:2d_turbulence_batch}, Block~A), the $40^2$ spline configuration reduces withheld-frame velocity error to $3.34\%$ on forced Kolmogorov flow and $12.75\%$ on decaying turbulence (compared with $4.69\%$ and $15.98\%$ for QRes, and $6.47\%\text{--}37.08\%$ across RFF-PINN, SPINN, FLS-PINN, and standard PINN). Across all $50$ paired comparisons (two flows $\times$ five layouts $\times$ five baselines, including all $40$ unseen comparisons on Layouts~2--5), $40^2$ achieves lower velocity and vorticity errors and higher vorticity correlations in every case: relative to QRes, velocity error drops by $29\%$ on Kolmogorov flow ($\mathrm{GM}=0.709$, and $0.717$ on unseen Layouts~2--5) and by $20\%$ on decaying turbulence ($\mathrm{GM}=0.798$, unchanged on Layouts~2--5), while vorticity error drops by $12\%\text{--}16\%$ (Table~\ref{tab:2d_turbulence_batch}, Block~B).

Comparing the $40^2$ and $56^2$ energy spectra in Figure~\ref{fig:case3_2dturb}(e) reveals a clear physical trade-off between fine-scale spectral bandwidth and sensor density per spline cell. At $40^2$, $\mppinn$ matches DNS spectra more closely than QRes across intermediate wavenumbers $k=8\text{--}20$, but its energy rolls off smoothly across $k=21\text{--}28$ beyond the $40^2$ grid's axial Nyquist limit of $20$. Refining the spatial plane to $56^2$ (with $\lambda_{\mathrm{TV}}=10^{-3}$) extends the resolved wavenumber range toward the $k^{-3}$ enstrophy-cascade guide, cutting $k=8\text{--}28$ spectral RMSE by roughly $24\%\text{--}25\%$ in both flows ($0.628\to 0.472$ on Kolmogorov; $0.708\to 0.541$ on decaying turbulence, outperforming QRes on every metric in decaying turbulence across both all five layouts and unseen Layouts~2--5). Because refining to $56^2$ shrinks each $4h$ cubic spline support cell under fixed $1.0\%$ sensing while increasing $\lambda_{\mathrm{TV}}$ tenfold (Section~\ref{sec:ntk_analysis}), fewer sensors constrain each local knot neighborhood, trading this high-wavenumber spectral gain against a modest bulk velocity increase on decaying turbulence ($12.75\%\to 14.04\%$) while still achieving lower velocity and vorticity error than all five coordinate baselines on every layout.

\paragraph{Numerical Equivalence and Single-Run Timing}
Both $40^2$ and $56^2$ match identical-network reverse-mode AD to machine precision in FP64 ($\le 4.6\times 10^{-14}$ across initialized and trained states), preserving $10{,}000$-step trajectory parity. On Layout~1 (Table~\ref{tab:2d_turbulence_batch}, Block~B), compiled $C^2$-Jet finishes in $131\text{--}154\,\mathrm{s}$ ($7.5\text{--}8.7\times$ faster than identical-network AD, $2.5\text{--}2.6\times$ faster than uncompiled $C^2$-Jet, and $3.4\text{--}4.1\times$ faster than QRes).

\begin{table}[p]
\centering
\caption{Case~3 two-dimensional temporally aperiodic turbulence ($1.0\%$ sensors on $25$ even frames; scored on $25$ withheld odd frames: $24$ interior plus terminal $t=1.96$; mean $\pm 1$ sample SD). Block~A compares two operating points of Class~II $\mppinn$ ($C^2$-Jet), the approximately QRes-sized $40^2$ ($164.7\mathrm{k}$, $\lambda_{\mathrm{TV}}=10^{-4}$) and higher-resolution $56^2$ ($239.5\mathrm{k}$, $\lambda_{\mathrm{TV}}=10^{-3}$), against five coordinate baselines across all five layouts ($n=5$; unseen Layouts~2--5 summarized in the text). Block~B reports $n=5$ paired velocity/spectral ratios (both $40^2$ and $56^2$ also outperform all five baselines in vorticity $L_2$ and $r(\omega_z)$ on every layout; numerator/denominator stated explicitly in each row) and single-run same-device Layout~1 $10{,}000$-update training totals ($^*$includes $\approx 21\,\mathrm{s}$ cold compilation; $^\dagger$cross-session ratios against same-device baseline timings).}
\label{tab:2d_turbulence_batch}
{\fontsize{6.8}{7.8}\selectfont
\setlength{\tabcolsep}{1.5pt}
\renewcommand{\arraystretch}{1.00}
\begin{tabular}{@{}lccccc@{}}
\toprule
\multicolumn{6}{@{}l@{}}{\textit{Block A: Withheld odd-frame accuracy ($n=5$ layouts/flow; fixed-init $C^2$-Jet vs.\ coordinate baselines)}} \\
\midrule
Method & Params & Velocity $L_2$ (\%) $\downarrow$ & Vorticity $L_2$ (\%) $\downarrow$ & Vorticity $r(\omega_z)$ $\uparrow$ & \shortstack{Spectral RMSE\\($k=8\text{--}28$) $\downarrow$} \\
\midrule
\multicolumn{6}{@{}l@{}}{\textit{Forced Kolmogorov Flow ($Re=500$)}} \\
$\mppinn$ ($40^2$, $C^2$-Jet) & $164.7\mathrm{k}$ & $\mathbf{3.34 \pm 0.35}$ & $15.14 \pm 0.54$ & $0.9882 \pm 0.0009$ & $0.628 \pm 0.014$ \\
$\mppinn$ ($56^2$, $C^2$-Jet) & $239.5\mathrm{k}$ & $3.47 \pm 0.56$ & $\mathbf{14.80 \pm 0.85}$ & $\mathbf{0.9886 \pm 0.0013}$ & $\mathbf{0.472 \pm 0.016}$ \\
QRes~\cite{bu2021qres} & $167.0\mathrm{k}$ & $4.69 \pm 0.27$ & $18.09 \pm 0.54$ & $0.9834 \pm 0.0010$ & $0.527 \pm 0.051$ \\
RFF-PINN~\cite{tancik2020fourier,wang2021eigenvector} & $82.8\mathrm{k}$ & $6.47 \pm 0.42$ & $23.82 \pm 0.80$ & $0.9712 \pm 0.0019$ & $1.627 \pm 0.073$ \\
SPINN~\cite{cho2023separable} & $199.6\mathrm{k}$ & $11.25 \pm 0.31$ & $32.48 \pm 0.37$ & $0.9460 \pm 0.0013$ & $1.631 \pm 0.076$ \\
FLS-PINN~\cite{wong2024sinusoidal} & $83.7\mathrm{k}$ & $12.32 \pm 0.80$ & $33.36 \pm 1.28$ & $0.9428 \pm 0.0045$ & $1.815 \pm 0.182$ \\
Standard PINN~\cite{raissi2019pinn} & $83.7\mathrm{k}$ & $13.44 \pm 0.95$ & $35.01 \pm 1.54$ & $0.9368 \pm 0.0056$ & $1.808 \pm 0.173$ \\
\midrule
\multicolumn{6}{@{}l@{}}{\textit{Decaying Turbulence ($Re=1000$)}} \\
$\mppinn$ ($40^2$, $C^2$-Jet) & $164.7\mathrm{k}$ & $\mathbf{12.75 \pm 0.44}$ & $\mathbf{40.89 \pm 0.37}$ & $\mathbf{0.9131 \pm 0.0017}$ & $0.708 \pm 0.021$ \\
$\mppinn$ ($56^2$, $C^2$-Jet) & $239.5\mathrm{k}$ & $14.04 \pm 0.86$ & $41.41 \pm 0.71$ & $0.9108 \pm 0.0032$ & $\mathbf{0.541 \pm 0.026}$ \\
QRes~\cite{bu2021qres} & $167.0\mathrm{k}$ & $15.98 \pm 0.40$ & $46.44 \pm 0.43$ & $0.8861 \pm 0.0025$ & $0.655 \pm 0.036$ \\
RFF-PINN~\cite{tancik2020fourier,wang2021eigenvector} & $82.8\mathrm{k}$ & $19.48 \pm 0.43$ & $53.18 \pm 0.62$ & $0.8473 \pm 0.0043$ & $1.597 \pm 0.071$ \\
SPINN~\cite{cho2023separable} & $199.6\mathrm{k}$ & $25.85 \pm 0.51$ & $60.75 \pm 0.46$ & $0.7952 \pm 0.0034$ & $1.442 \pm 0.026$ \\
FLS-PINN~\cite{wong2024sinusoidal} & $83.7\mathrm{k}$ & $35.10 \pm 1.79$ & $68.08 \pm 1.36$ & $0.7320 \pm 0.0127$ & $1.952 \pm 0.288$ \\
Standard PINN~\cite{raissi2019pinn} & $83.7\mathrm{k}$ & $37.08 \pm 1.52$ & $69.38 \pm 1.26$ & $0.7196 \pm 0.0123$ & $1.840 \pm 0.532$ \\
\midrule
\multicolumn{6}{@{}l@{}}{\textit{Block B: Paired error ratios ($n=5$, numerator / denominator stated) and single-run same-device Layout~1 timing (s)}} \\
\midrule
Method & \multicolumn{3}{c}{Paired Error Ratio [95\% CI] (Favorable)} & Same-Device (s) & \shortstack{Time Ratio\\(Row / Ref.)} \\
\midrule
\multicolumn{6}{@{}l@{}}{\textit{Forced Kolmogorov Flow ($Re=500$)}} \\
$\mppinn$ ($40^2$, $C^2$-Jet) & \multicolumn{3}{c}{---} & $\mathbf{148.1}^*$ & $\mathbf{1.00\times}$ ($/40^2$) \\
\emph{Same-net $40^2$ (uncompiled / AD)} & \multicolumn{3}{c}{AD/$40^2$ Jet: metric diff.\ $\le 1.4\times 10^{-7}$} & $362.3$ / $1{,}127.8$ & $2.45$ / $7.61\times$ ($/40^2$) \\
$\mppinn$ ($56^2$, $C^2$-Jet) & \multicolumn{3}{c}{$56^2$/QRes: vel.\ $0.734\,[0.642, 0.839]$ ($5/5$); $k_{8\text{--}28}$: $0.899$ ($4/5$)} & $154.2^*$ & $1.00\times$ ($/56^2$) \\
\emph{Same-net $56^2$ (uncompiled / AD)} & \multicolumn{3}{c}{$56^2$/$40^2$: vel.\ $1.036\,[0.966, 1.110]$; $k_{8\text{--}28}$: $0.751$ ($5/5$)} & $398.3$ / $1{,}158.1$ & $2.58$ / $7.51\times$ ($/56^2$) \\
QRes~\cite{bu2021qres}$^\dagger$ & \multicolumn{3}{c}{$40^2$/QRes: vel.\ $0.709\;[0.659, 0.762]$ ($5/5$)} & $521.8$ & $3.52\times^\dagger$ ($/40^2$) \\
RFF-PINN~\cite{tancik2020fourier,wang2021eigenvector}$^\dagger$ & \multicolumn{3}{c}{$40^2$/RFF: vel.\ $0.514\;[0.471, 0.562]$ ($5/5$)} & $323.2$ & $2.18\times^\dagger$ ($/40^2$) \\
SPINN~\cite{cho2023separable}$^\dagger$ & \multicolumn{3}{c}{$40^2$/SPINN: vel.\ $0.295\;[0.267, 0.327]$ ($5/5$)} & $365.6$ & $2.47\times^\dagger$ ($/40^2$) \\
FLS-PINN~\cite{wong2024sinusoidal}$^\dagger$ & \multicolumn{3}{c}{$40^2$/FLS: vel.\ $0.270\;[0.229, 0.318]$ ($5/5$)} & $316.9$ & $2.14\times^\dagger$ ($/40^2$) \\
Standard PINN~\cite{raissi2019pinn}$^\dagger$ & \multicolumn{3}{c}{$40^2$/PINN: vel.\ $0.248\;[0.217, 0.282]$ ($5/5$)} & $306.9$ & $2.07\times^\dagger$ ($/40^2$) \\
\midrule
\multicolumn{6}{@{}l@{}}{\textit{Decaying Turbulence ($Re=1000$)}} \\
$\mppinn$ ($40^2$, $C^2$-Jet) & \multicolumn{3}{c}{---} & $147.4^*$ & $1.00\times$ ($/40^2$) \\
\emph{Same-net $40^2$ (uncompiled / AD)} & \multicolumn{3}{c}{AD/$40^2$ Jet: metric diff.\ $\le 1.4\times 10^{-7}$} & $381.5$ / $1{,}159.4$ & $2.59$ / $7.87\times$ ($/40^2$) \\
$\mppinn$ ($56^2$, $C^2$-Jet) & \multicolumn{3}{c}{$56^2$/QRes: vel.\ $0.877\,[0.833, 0.924]$; $k_{8\text{--}28}$: $0.826\,[0.772, 0.884]$} & $\mathbf{130.6}^*$ & $1.00\times$ ($/56^2$) \\
\emph{Same-net $56^2$ (uncompiled / AD)} & \multicolumn{3}{c}{$56^2$/$40^2$: vel.\ $1.100\,[1.056, 1.145]$; $k_{8\text{--}28}$: $0.764$ ($5/5$)} & $332.5$ / $1{,}130.8$ & $2.55$ / $8.66\times$ ($/56^2$) \\
QRes~\cite{bu2021qres}$^\dagger$ & \multicolumn{3}{c}{$40^2$/QRes: vel.\ $0.798\;[0.783, 0.812]$ ($5/5$)} & $531.5$ & $3.61\times^\dagger$ ($/40^2$) \\
RFF-PINN~\cite{tancik2020fourier,wang2021eigenvector}$^\dagger$ & \multicolumn{3}{c}{$40^2$/RFF: vel.\ $0.654\;[0.633, 0.677]$ ($5/5$)} & $303.2$ & $2.06\times^\dagger$ ($/40^2$) \\
SPINN~\cite{cho2023separable}$^\dagger$ & \multicolumn{3}{c}{$40^2$/SPINN: vel.\ $0.493\;[0.480, 0.506]$ ($5/5$)} & $375.9$ & $2.55\times^\dagger$ ($/40^2$) \\
FLS-PINN~\cite{wong2024sinusoidal}$^\dagger$ & \multicolumn{3}{c}{$40^2$/FLS: vel.\ $0.363\;[0.333, 0.396]$ ($5/5$)} & $306.7$ & $2.08\times^\dagger$ ($/40^2$) \\
Standard PINN~\cite{raissi2019pinn}$^\dagger$ & \multicolumn{3}{c}{$40^2$/PINN: vel.\ $0.344\;[0.328, 0.360]$ ($5/5$)} & $303.0$ & $2.06\times^\dagger$ ($/40^2$) \\
\bottomrule
\end{tabular}}
\end{table}
\FloatBarrier

\subsection{Within-Window Reconstruction of Three-Dimensional Isotropic Turbulence}
\label{sec:res_3dturb}

\begin{figure}[!tbp]
\centering
\includegraphics[width=0.90\textwidth]{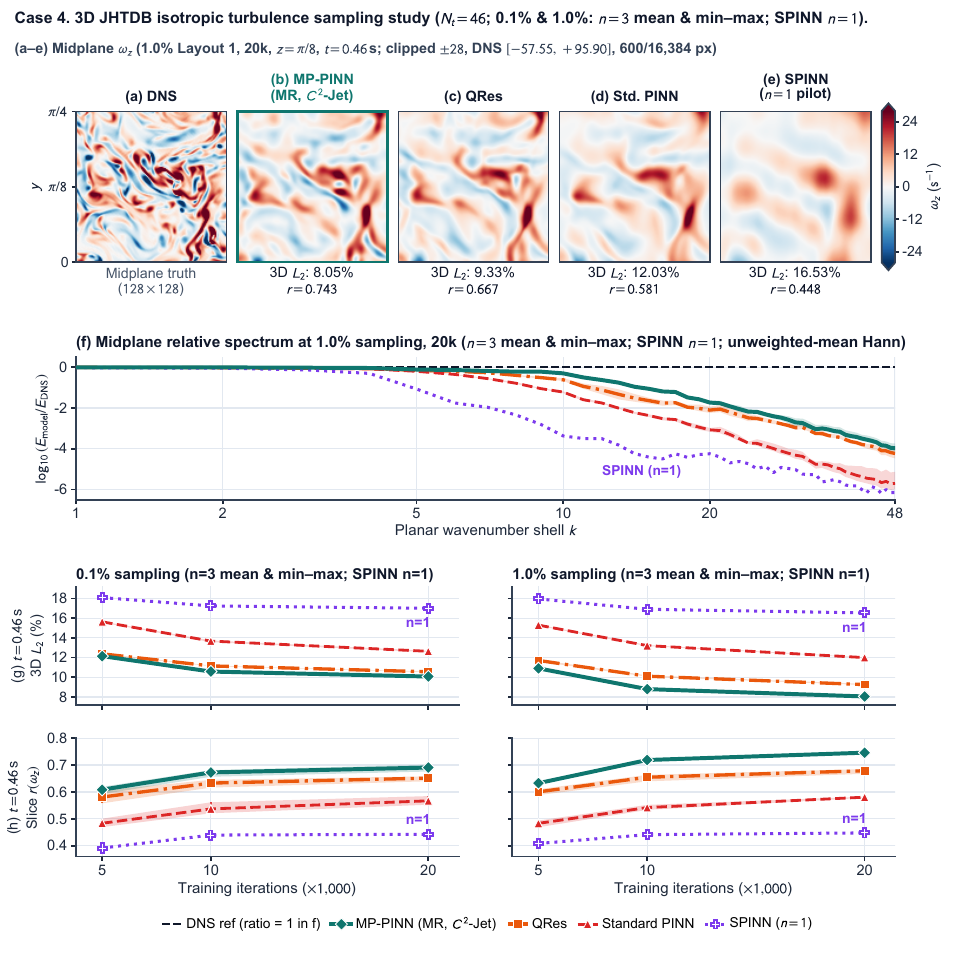}
\caption{Case~4 three-dimensional isotropic turbulence sampling study ($46$ frames over $0.90\,\mathrm{s}$, $20{,}000$ updates). (a--e)~Two-layer interpolated DNS reference and reconstructed $z=\pi/8$ midplane vorticity at $t=0.46\,\mathrm{s}$ on $1.0\%$ Layout~1 (with SPINN as an $n=1$ pilot); color limits clip to $\pm 28$ with saturation extensions to preserve vortex-filament contrast. Values below each panel give single-frame $t=0.46\,\mathrm{s}$ Layout~1 3D velocity error and midplane vorticity correlation. (f)~Relative shell energy $E_k/E_{\mathrm{DNS}}$ over $48$ shells at $1.0\%$ sampling (three-layout means and min--max bands for $\mppinn$ (MR, $C^2$-Jet), QRes, and standard PINN; SPINN $n=1$ pilot). (g, h)~Single-frame $t=0.46\,\mathrm{s}$ velocity error and midplane vorticity correlation across training iterations; both the $0.1\%$ (left) and $1.0\%$ (right) columns show three-layout means and min--max bands alongside open markers for the single-layout SPINN pilot ($n=1$).}
\label{fig:f3_s10}
\end{figure}

Case~4 extends within-window withheld-frame reconstruction to three-dimensional JHTDB forced isotropic turbulence ($128^3$ spatial volume over $46$ snapshots, $t\in[0,0.90]\,\mathrm{s}$) at $0.1\%$ and $1.0\%$ spatial sensor densities observed on the $23$ even frames (Table~\ref{tab:f3_s10} and Figure~\ref{fig:f3_s10}). Accuracy is evaluated on $232{,}768$ holdout spatial nodes across the $23$ withheld odd frames ($22$ interpolated interior frames plus the terminal one-step frame $t=0.90\,\mathrm{s}$) across three paired sensor layouts for multi-resolution 4D $\mppinn$ (MR, $C^2$-Jet; $791.7\mathrm{k}$ parameters), QRes ($529.9\mathrm{k}$), and standard PINN ($462.9\mathrm{k}$), alongside single-layout SPINN pilots ($10.27\mathrm{M}$ parameters, $\approx 27\text{--}29\,\mathrm{h}$ per run).

\paragraph{3D Field Accuracy and Fine-Scale Spectral Roll-Off}
At both sampling densities, $\mppinn$ (MR, $C^2$-Jet) attains the lowest 3D holdout velocity error and highest $z=\pi/8$ midplane vorticity correlation on every layout, together with the lowest three-layout mean $k=10\text{--}48$ spectral RMSE (beating QRes on all three layouts at $1.0\%$ and on two of three at $0.1\%$; Table~\ref{tab:f3_s10}, Blocks~A--B). At $1.0\%$ sensing, holdout velocity error drops to $8.35\%$ (versus $9.56\%$ for QRes, $12.51\%$ for standard PINN, and $16.50\%$ for SPINN) while midplane vorticity correlation rises to $0.746$ (versus $0.679$ for QRes and $0.581$ for PINN); the two unseen layouts (Layouts~2--3) confirm $8.34\%$ versus $9.52\%$ for QRes ($\mathrm{GM}=0.876$). At $0.1\%$ sensing ($2{,}097$ velocity vectors per observed frame), $\mppinn$ reaches $10.51\%$ velocity error ($\mathrm{GM}=0.957$ vs.\ QRes) and $r(\omega_z)=0.691$, remaining more accurate than QRes on both unseen Layouts~2--3 (3D velocity $\mathrm{GM}=0.960$; midplane velocity $0.933$ and vorticity correlation ratio $1.062$).

The relative shell-energy curves in Figure~\ref{fig:f3_s10}(f) clarify both the multiscale advantage and the physical resolution limit of sparse 3D assimilation. At $1.0\%$ sensing, the three-level 4D multi-plane pyramid preserves $50.3\%$ of DNS energy at wavenumber $k=10$ (more than twice QRes at $24.4\%$ and eight times standard PINN at $6.1\%$), yielding sharper vortex filaments in Figure~\ref{fig:f3_s10}(b). Beyond $k=10$, however, reconstructed energy rolls off steadily across the inertial and dissipation range (down to $\approx 1.15\times 10^{-4}$ of DNS at $k=48$, producing $k=10\text{--}48$ log-spectral RMSEs of $2.49$ at $0.1\%$ and $2.66$ at $1.0\%$; all methods show slightly lower high-$k$ log-RMSE at $0.1\%$ due to smoother tail decay under sparser data), reflecting the combined spatial resolution limits of $0.1\%\text{--}1.0\%$ Eulerian point measurements and an unforced Navier--Stokes prior without subgrid-scale modeling.

\paragraph{GPU-Server Timing and Gradient Verification}
Under $0.92\,\mathrm{GB}$ peak allocated GPU memory, $\mppinn$ (MR, $C^2$-Jet) completes $20{,}000$ updates in $0.51\,\mathrm{h}$ ($1.0\%$) and $0.56\,\mathrm{h}$ ($0.1\%$), achieving $5.6\text{--}7.3\times$ paired speedups over PINN and QRes at $1.0\%$ sensing ($4.9\text{--}6.6\times$ mean-time ratios at $0.1\%$) and $>50\times$ over SPINN (Table~\ref{tab:f3_s10}, Blocks~B--C; same-device projections also confirm $2.4\times$ over uncompiled $C^2$-Jet and $112.9\times$ over uncompiled 4D $C^2$-AD). Direct AD checks confirm FP64 gradient parity ($\le 1.7\times 10^{-14}$ across initialized and trained states) with smooth interior viscous residuals.

\begin{table}[p]
\centering
\caption{Case~4 three-dimensional JHTDB isotropic turbulence ($20{,}000$ updates, unforced Navier--Stokes prior $\nu=1.85\times 10^{-4}$, $\lambda_{\mathrm{PDE}}=10^{-3}$, $46$ frames over $0.90\,\mathrm{s}$). Primary endpoint is the equal-weight mean of framewise velocity relative $L_2$ error over $23$ withheld odd frames ($232{,}768$ holdout nodes/frame, including $t=0.90\,\mathrm{s}$); all-$46$ averages and $t=0.46\,\mathrm{s}$ 3D and $z=\pi/8$ midplane diagnostics are auxiliary metrics. At both $0.1\%$ and $1.0\%$ sampling, three methods complete $n=3$ paired layouts (mean $\pm 1$ sample SD; unseen Layouts~2--3 summaries in text), while SPINN runs a single-layout pilot ($n=1$) at both densities. All timings reflect GPU-server execution: Block~B reports accumulated training-update hours excluding checkpoint I/O and evaluation ($^\ddagger$three-layout mean); Block~C reports same-device projected $20{,}000$-update estimates (including cold compilation) and speedup ratios relative to the standard 4-batch and gradient-checked 8-batch $C^2$-Jet configurations.}
\label{tab:f3_s10}
{\fontsize{7.2}{8.5}\selectfont
\setlength{\tabcolsep}{2.5pt}
\begin{tabular}{@{}lcccc@{}}
\toprule
\multicolumn{5}{@{}l@{}}{\textit{Block A: Model size and 3D holdout velocity relative $L_2$ (\%)}} \\
\midrule
Method & Parameters & 23 Withheld $L_2$ (\%) $\downarrow$ & All 46 $L_2$ (\%) $\downarrow$ & $t=0.46\,\mathrm{s}$ 3D (\%) $\downarrow$ \\
\midrule
\multicolumn{5}{@{}l@{}}{\textit{1.0\% sampling ($20{,}972$ velocity vectors/frame; $n=3$ layouts, SPINN $n=1$ pilot)}} \\
$\mppinn$ (MR, $C^2$-Jet, $n=3$) & $791.7\mathrm{k}$ & $\mathbf{8.35 \pm 0.01}$ & $\mathbf{8.35 \pm 0.01}$ & $\mathbf{8.06 \pm 0.03}$ \\
QRes~\cite{bu2021qres} (AD, $n=3$) & $529.9\mathrm{k}$ & $9.56 \pm 0.07$ & $9.58 \pm 0.07$ & $9.26 \pm 0.06$ \\
Standard PINN~\cite{raissi2019pinn} (AD, $n=3$) & $462.9\mathrm{k}$ & $12.51 \pm 0.02$ & $12.53 \pm 0.02$ & $12.00 \pm 0.02$ \\
SPINN~\cite{cho2023separable} (AD, $n=1$ pilot) & $10.27\mathrm{M}$ & $16.50$ & $16.50$ & $16.53$ \\
\midrule
\multicolumn{5}{@{}l@{}}{\textit{0.1\% sampling ($2{,}097$ velocity vectors/frame; $n=3$ layouts, SPINN $n=1$ pilot)}} \\
$\mppinn$ (MR, $C^2$-Jet, $n=3$) & $791.7\mathrm{k}$ & $\mathbf{10.51 \pm 0.03}$ & $\mathbf{10.54 \pm 0.03}$ & $\mathbf{10.08 \pm 0.08}$ \\
QRes~\cite{bu2021qres} (AD, $n=3$) & $529.9\mathrm{k}$ & $10.98 \pm 0.05$ & $11.01 \pm 0.05$ & $10.56 \pm 0.03$ \\
Standard PINN~\cite{raissi2019pinn} (AD, $n=3$) & $462.9\mathrm{k}$ & $13.16 \pm 0.02$ & $13.19 \pm 0.03$ & $12.64 \pm 0.08$ \\
SPINN~\cite{cho2023separable} (AD, $n=1$ pilot) & $10.27\mathrm{M}$ & $16.95$ & $16.96$ & $17.00$ \\
\midrule
\multicolumn{5}{@{}l@{}}{\textit{Block B: Midplane diagnostics ($t=0.46\,\mathrm{s}$, $z=\pi/8$), high-$k$ spectrum, and GPU-server training time}} \\
\midrule
Method & Midplane $L_2$ (\%) $\downarrow$ & Midplane $r(\omega_z)$ $\uparrow$ & \shortstack{$k=10\text{--}48$\\Spec.\ RMSE $\downarrow$} & Server Time (h) \\
\midrule
\multicolumn{5}{@{}l@{}}{\textit{1.0\% sampling ($20{,}972$ velocity vectors/frame; $n=3$ layouts, SPINN $n=1$ pilot)}} \\
$\mppinn$ (MR, $C^2$-Jet, $n=3$) & $\mathbf{8.26 \pm 0.04}$ & $\mathbf{0.746 \pm 0.003}$ & $\mathbf{2.66 \pm 0.14}$ & $\mathbf{0.51 \pm 0.05}^\ddagger$ \\
QRes~\cite{bu2021qres} (AD, $n=3$) & $9.77 \pm 0.18$ & $0.679 \pm 0.010$ & $2.94 \pm 0.09$ & $3.69 \pm 0.18$ \\
Standard PINN~\cite{raissi2019pinn} (AD, $n=3$) & $12.53 \pm 0.07$ & $0.581 \pm 0.002$ & $4.22 \pm 0.16$ & $2.84 \pm 0.07$ \\
SPINN~\cite{cho2023separable} (AD, $n=1$ pilot) & $17.14$ & $0.448$ & $5.11$ & $27.25$ \\
\midrule
\multicolumn{5}{@{}l@{}}{\textit{0.1\% sampling ($2{,}097$ velocity vectors/frame; $n=3$ layouts, SPINN $n=1$ pilot)}} \\
$\mppinn$ (MR, $C^2$-Jet, $n=3$) & $\mathbf{10.10 \pm 0.16}$ & $\mathbf{0.691 \pm 0.013}$ & $\mathbf{2.49 \pm 0.31}$ & $\mathbf{0.561 \pm 0.003}^\ddagger$ \\
QRes~\cite{bu2021qres} (AD, $n=3$) & $10.89 \pm 0.13$ & $0.651 \pm 0.010$ & $2.65 \pm 0.41$ & $3.68 \pm 0.14$ \\
Standard PINN~\cite{raissi2019pinn} (AD, $n=3$) & $12.99 \pm 0.12$ & $0.567 \pm 0.016$ & $3.74 \pm 0.50$ & $2.77 \pm 0.04$ \\
SPINN~\cite{cho2023separable} (AD, $n=1$ pilot) & $17.30$ & $0.443$ & $3.03$ & $28.59$ \\
\midrule
\multicolumn{5}{@{}l@{}}{\textit{Block C: Projected runtime ratios on the GPU server ($20{,}000$ updates)}} \\
\midrule
\multicolumn{2}{@{}l}{Timed Configuration} & \shortstack{Projected\\Time (h)} & \shortstack{Ratio vs.\\4-Batch} & \shortstack{Ratio vs.\\8-Batch+Check} \\
\midrule
\multicolumn{2}{@{}l}{$\mppinn$ (MR, $C^2$-Jet, 4 / 8 batches)} & $0.563$ / $0.832$ & $1.00\times$ / $1.48\times$ & --- \\
\multicolumn{2}{@{}l}{$\mppinn$ (MR, $C^2$-Jet, 8-batch + check)} & $0.851$ & $1.51\times$ & $1.00\times$ \\
\multicolumn{2}{@{}l}{\emph{$\mppinn$ (MR, $C^2$-Jet, 4 batches, uncompiled)}} & $1.351$ & $2.40\times$ & $1.59\times$ \\
\multicolumn{2}{@{}l}{Standard PINN / QRes (matched opt.)} & $3.22$ / $3.47$ & $5.72\times$ / $6.16\times$ & $3.78\times$ / $4.07\times$ \\
\multicolumn{2}{@{}l}{SPINN / \emph{Same-net 4D $C^2$-AD (uncompiled)}} & $33.05$ / $63.56$ & $58.69\times$ / $112.85\times$ & $38.82\times$ / $74.65\times$ \\
\bottomrule
\end{tabular}}
\end{table}
\FloatBarrier

\section{Forward PDE Solving Without Interior Observations}
\label{sec:scope}

\begin{figure}[!tbp]
\centering
\includegraphics[width=0.97\textwidth]{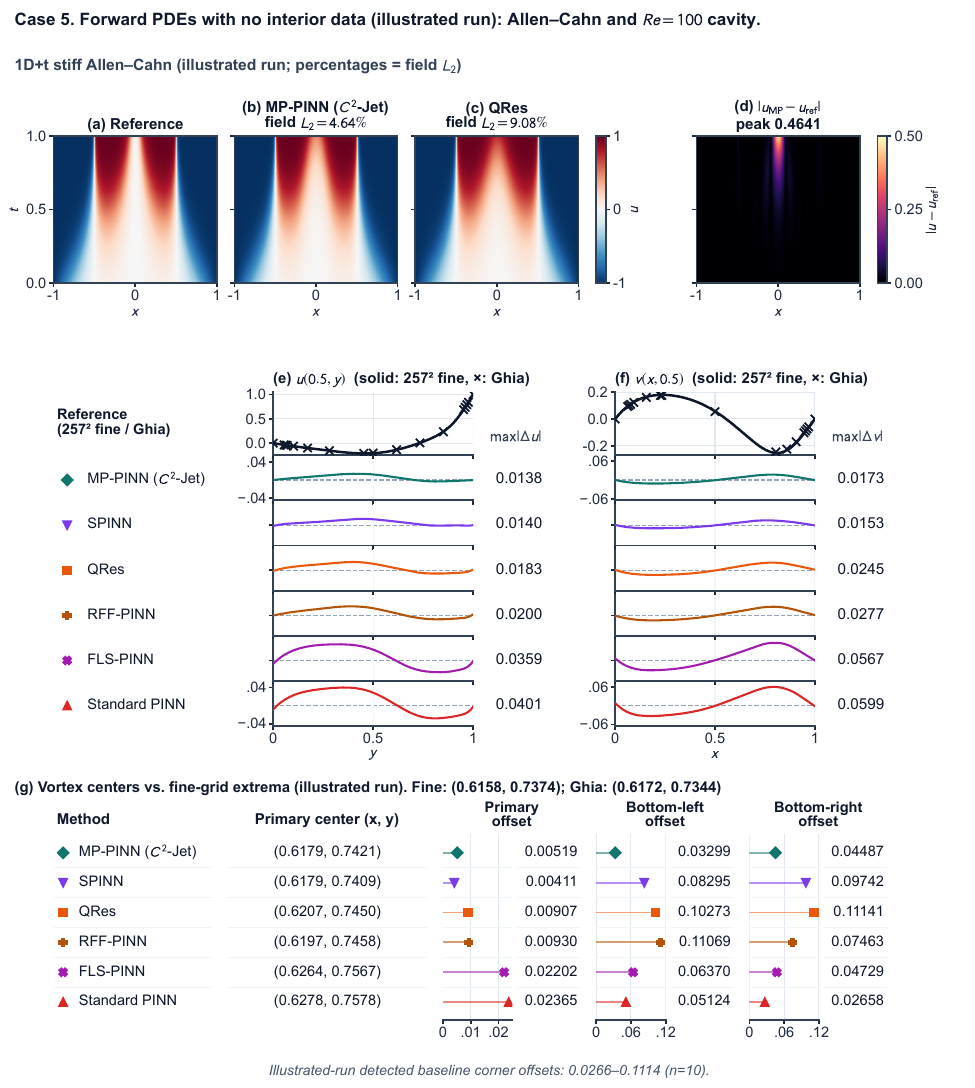}
\caption{Case~5 forward PDEs without interior observations (single representative initialization; three-run summaries appear in Table~\ref{tab:s11_forward}). (a--d)~Stiff Allen--Cahn reference, unified $\mppinn$ ($C^2$-Jet, $4.64\%$), QRes ($9.08\%$), and absolute $\mppinn$ error; at $(x,t)=(0,1)$, the reference is $0.030$ whereas $\mppinn$ predicts $0.494$ (peak error $0.4641$). (e, f)~Lid-driven cavity ($Re=100$) centerlines ($257^2$ finite-difference reference and Ghia et al.~\cite{ghia1982cavity} points) and signed deviations across all $257$ grid positions ($\max|\Delta u|=0.0138$, $\max|\Delta v|=0.0173$ for $\mppinn$). (g)~Primary vortex center coordinates and Euclidean distances to fine-grid primary and corner extrema. On the shown run, SPINN achieves the smallest primary-vortex fine-grid offset ($0.00411$ vs.\ $\mppinn$ $0.00519$), and although $\mppinn$ detects both corner extrema ($0.03299$ and $0.04487$), weak bottom-corner eddies remain markedly displaced across all tested neural methods.}
\label{fig:s11_p2}
\end{figure}

We now shift from sparse inverse assimilation (Section~\ref{sec:results}) to purely forward boundary- and initial-value PDEs with \emph{no interior solution observations} ($\mathcal{D}_{\mathrm{obs}}=\emptyset$). Table~\ref{tab:s11_forward} and Figure~\ref{fig:s11_p2} (supplemented by Appendix Figures~\ref{fig:app_p1} and~\ref{fig:app_p3}) evaluate six primary neural PDE architectures across four PDEs and three initializations alongside same-network $C^2$-AD and equal-parameter $C^0$ bilinear ablations under a fixed $20{,}000$-step pure-Adam protocol.

\begin{table}[!hbp]
\centering
\caption{Case~5 forward PDEs without interior observations across four PDEs (shared collocation batches, identical loss weights, and $20{,}000$ cosine-decayed pure-Adam updates). \textbf{Block~A}: three-run mean $\pm$ sample SD relative $L_2$ error (\%) for the six primary architectures (2D scalar parameter counts apply to Helmholtz and Allen--Cahn; three-output cavity counts are $190.3\mathrm{k}$ for $\mppinn$, $172.6\mathrm{k}$ RFF-PINN, $528.6\mathrm{k}$ QRes, $4.82\mathrm{M}$ SPINN, and $462.1\mathrm{k}$ FLS/Standard PINN; cavity scores joint velocity only; 4-Task Mean is the equal-weight arithmetic mean). \textbf{Block~B}: matched-optimizer projected $20{,}000$-update times (s) under identical vectorized Adam settings (median of three short-window trials; Ratio divides each four-task mean time by $\mppinn$ ($C^2$-Jet)'s $353.4\,\mathrm{s}$). \textbf{Block~C}: controlled internal ablations (error \% and matched four-task mean time; single-scale $C^0$ uses $287.1\text{--}438.7\mathrm{k}$ parameters in 2D and $2.07\mathrm{M}$ in 4D). $^\dagger$Under the shared $\{3\times 10^{-4}, 10^{-3}\}$ learning-rate grid, FLS-PINN and standard PINN collapse to near-zero amplitude on Helmholtz and Klein--Gordon. $^\S$Same-network $C^2$-AD is a single-run accuracy check on one representative initialization (paired $C^2$-Jet errors: $0.78\%$, $4.64\%$, $6.44\%$, and $0.050\%$); uncompiled $C^2$-AD projects to $8.08\text{--}14.04\times$ slower ($3{,}893.6\,\mathrm{s}$ mean) and uncompiled $C^2$-Jet to $2.71\times$ slower ($956.6\,\mathrm{s}$ mean). $^\ddagger$Equal-parameter $C^0$ ($n=3$, $187.2\text{--}190.3\mathrm{k}$) replaces $\mathcal{S}_{\mathrm{B3}}$ with bilinear $\mathcal{S}_{\mathrm{B1}}$ on the identical pyramid and QRes decoder.}
\label{tab:s11_forward}
{\fontsize{7.0}{8.4}\selectfont
\setlength{\tabcolsep}{3.0pt}
\begin{tabular}{@{}lcccccc@{}}
\toprule
\multicolumn{7}{@{}l@{}}{\textit{Block A: Primary Neural PDE Architectures (Relative $L_2$ Error \%, $\mathrm{mean}\pm\mathrm{SD}$, $n=3$)}} \\
\midrule
Method & \shortstack{Params\\(2D / 3D+t)} & \shortstack{Helmholtz\\(2D)} & \shortstack{Allen--Cahn\\(1D+t)} & \shortstack{Cavity\\($Re=100$)} & \shortstack{Klein--Gordon\\(3D+t)} & \shortstack{4-Task\\Mean} \\
\midrule
$\mppinn$ ($C^2$-Jet) & $190.1\mathrm{k} / 187.2\mathrm{k}$ & $\mathbf{1.02 \pm 0.21}$ & $\mathbf{4.44 \pm 0.37}$ & $\mathbf{6.53 \pm 0.08}$ & $\mathbf{0.049 \pm 0.003}$ & $\mathbf{3.01}$ \\
RFF-PINN~\cite{tancik2020fourier,wang2021eigenvector} & $172.2\mathrm{k} / 172.2\mathrm{k}$ & $2.16 \pm 0.73$ & $9.04 \pm 0.38$ & $8.11 \pm 0.06$ & $0.668 \pm 0.016$ & $4.99$ \\
QRes~\cite{bu2021qres} & $528.1\mathrm{k} / 529.2\mathrm{k}$ & $5.64 \pm 2.13$ & $7.89 \pm 1.17$ & $6.94 \pm 0.12$ & $0.206 \pm 0.013$ & $5.17$ \\
SPINN~\cite{cho2023separable} & $4.17\mathrm{M} / 8.35\mathrm{M}$ & $1.63 \pm 1.36$ & $65.32 \pm 8.15$ & $6.89 \pm 0.12$ & $0.055 \pm 0.005$ & $18.47$ \\
FLS-PINN~\cite{wong2024sinusoidal}$^\dagger$ & $461.6\mathrm{k} / 462.1\mathrm{k}$ & $100.00 \pm 0.00$ & $63.42 \pm 9.05$ & $12.76 \pm 0.40$ & $100.000 \pm 0.000$ & $69.05$ \\
Standard PINN~\cite{raissi2019pinn}$^\dagger$ & $461.6\mathrm{k} / 462.1\mathrm{k}$ & $100.00 \pm 0.00$ & $99.21 \pm 0.15$ & $13.26 \pm 0.33$ & $100.282 \pm 0.024$ & $78.19$ \\
\midrule
\multicolumn{7}{@{}l@{}}{\textit{Block B: Matched-Optimizer Projected $20{,}000$-Update Time (s) (Vectorized Adam, median of 3 short-window trials)}} \\
\midrule
Method & Ratio & \shortstack{Helmholtz\\(2D)} & \shortstack{Allen--Cahn\\(1D+t)} & \shortstack{Cavity\\($Re=100$)} & \shortstack{Klein--Gordon\\(3D+t)} & \shortstack{4-Task\\Mean} \\
\midrule
$\mppinn$ ($C^2$-Jet) & $\mathbf{1.00\times}$ & $\mathbf{267.9}$ & $\mathbf{346.4}$ & $\mathbf{281.2}$ & $\mathbf{518.3}$ & $\mathbf{353.4}$ \\
RFF-PINN & $1.71\times$ & $459.1$ & $588.4$ & $655.5$ & $719.5$ & $605.6$ \\
QRes & $2.38\times$ & $591.1$ & $796.8$ & $1{,}011.1$ & $967.9$ & $841.7$ \\
SPINN & $9.17\times$ & $1{,}639.5$ & $2{,}390.2$ & $3{,}155.9$ & $5{,}783.0$ & $3{,}242.2$ \\
FLS-PINN & $1.97\times$ & $517.8$ & $673.1$ & $796.9$ & $801.9$ & $697.4$ \\
Standard PINN & $1.96\times$ & $517.4$ & $667.4$ & $795.3$ & $796.0$ & $694.0$ \\
\midrule
\multicolumn{7}{@{}l@{}}{\textit{Block C: Controlled Internal Ablations: Differentiation Engine \& $C^2$ vs.\ $C^0$ Basis (Relative $L_2$ Error \% \& Matched Mean Time)}} \\
\midrule
Method & \shortstack{Mean Time\\(Ratio)} & \shortstack{Helmholtz\\(2D)} & \shortstack{Allen--Cahn\\(1D+t)} & \shortstack{Cavity\\($Re=100$)} & \shortstack{Klein--Gordon\\(3D+t)} & \shortstack{4-Task\\Mean} \\
\midrule
$\mppinn$ ($C^2$-Jet, $n=3$) & $\mathbf{353.4\,\mathrm{s}\;(1.00\times)}$ & $\mathbf{1.02 \pm 0.21}$ & $\mathbf{4.44 \pm 0.37}$ & $\mathbf{6.53 \pm 0.08}$ & $\mathbf{0.049 \pm 0.003}$ & $\mathbf{3.01}$ \\
Same-net $C^2$-AD (uncompiled)$^\S$ & $3{,}893.6\,\mathrm{s}\;(11.02\times)$ & $0.80$ & $4.73$ & $6.49$ & $0.050$ & $3.02$ \\
Equal-param $C^0$ ($\mathcal{S}_{\mathrm{B1}}$)$^\ddagger$ & $2{,}150.9\,\mathrm{s}\;(6.09\times)$ & $287.21 \pm 0.63$ & $7.83 \pm 0.45$ & $81.53 \pm 1.30$ & $7.721 \pm 2.230$ & $96.07$ \\
Single-scale $C^0$ ($n=3$) & $1{,}214.3\,\mathrm{s}\;(3.44\times)$ & $292.16 \pm 0.71$ & $99.25 \pm 0.01$ & $93.64 \pm 0.48$ & $37.841 \pm 17.431$ & $130.72$ \\
\bottomrule
\end{tabular}}
\end{table}

\paragraph{Direct Cubic Curvature versus Bilinear Grids}
Block~C of Table~\ref{tab:s11_forward} tests the curvature decomposition of Eq.~\eqref{eq:laplacian_chain} under exact parameter parity ($187.2\mathrm{k}\text{--}190.3\mathrm{k}$), shared collocation batches, and identical schedules. A single-scale $C^0$ grid fails across all four PDEs ($130.72\%$ mean error). Replacing cubic B-splines ($\mathcal{S}_{\mathrm{B3}}$) with piecewise bilinear interpolation ($\mathcal{S}_{\mathrm{B1}}$) on the exact same multiscale pyramid and QRes decoder produces a revealing split ($96.07\%$ mean error, $6.09\times$ slower): accuracy collapses on 2D oblique Helmholtz ($287.21\%$) and the steady lid-driven cavity ($81.53\%$), where elliptic and viscous operators depend directly on interior second derivatives ($\mathbf{K}_{\mathrm{plane},rr}^{\mathrm{direct}}\equiv\mathbf{0}$ for $C^0$ grids). On stiff Allen--Cahn (small diffusivity $\nu=10^{-4}$) and 3D+t Klein--Gordon, however, indirect curvature synthesized through the nonlinear QRes Hessian ($\sum_a\mathbf{H}_{\mathcal{D}}(\bm{f})[\partial_a\bm{f},\partial_a\bm{f}]$) sustains partial accuracy ($7.83\%$ and $7.721\%$). Restoring $C^2$ cubic splines with analytical $C^2$-Jet resolves both elliptic/viscous tasks and further lowers Allen--Cahn and Klein--Gordon errors to $4.44\%$ and $0.049\%$ at $5.1\text{--}7.1\times$ lower runtime.

\paragraph{Comparison Across Neural PDE Architectures}
Under the fixed $20{,}000$-update pure-Adam protocol (establishing a matched training budget without L-BFGS or adaptive causal reweighting), unified Class~III $\mppinn$ ($187.2\mathrm{k}\text{--}190.3\mathrm{k}$ parameters) achieves the lowest mean error among all six primary architectures on every task ($3.01\%$ four-task mean, compared with $4.99\%$ for RFF-PINN, $5.17\%$ for QRes, and $18.47\%$ for SPINN; under the shared two-point learning-rate grid, standard PINN and FLS-PINN collapse to near-zero amplitude on high-wavenumber Helmholtz and Klein--Gordon, Table~\ref{tab:s11_forward}, Block~A). On the $Re=100$ lid-driven cavity~\cite{ghia1982cavity}, $\mppinn$ reaches $6.53\%$ full-field velocity error and tracks the Ghia centerline benchmarks closely (RMSEs $0.00499$ for $u$ and $0.00483$ for $v$, Figure~\ref{fig:s11_p2}(e--f)); all three $\mppinn$ seeds recover the primary vortex and both weak bottom-corner eddies ($\mppinn$ corner-eddy offsets $0.0324\text{--}0.0466$, while weak corner eddies remain displaced across all tested neural solvers, Figure~\ref{fig:s11_p2}(g)). On stiff Allen--Cahn ($4.44\%$), residual error concentrates near the steep late-time interface at $(x,t)=(0,1)$ (Figure~\ref{fig:s11_p2}(a--d)). On oblique Helmholtz ($1.02\%$), $\mppinn$ outperforms all five baselines, and on 3D+t Klein--Gordon ($0.049\%$) it surpasses SPINN ($0.055\%$ at $8.35\mathrm{M}$ parameters) using $44.6\times$ fewer parameters and $11.2\times$ less matched runtime. Supplementary parameter-matched controls under the identical pure-Adam protocol (\ref{sec:appendix}, Table~\ref{tab:app_case5_ablations}) show that overlapping-subdomain FBPINN~\cite{moseley2023fbpinn} ($47.64\%$ mean) and finite-difference hash-encoded PINN-Hash~\cite{huang2024hash} ($56.09\%$ mean) avoid trivial collapse yet remain an order of magnitude less accurate than collision-free $C^2$ spline pyramids, while among the four tested Principle~H1 exponents $p\in\{0.00,0.50,0.75,1.00\}$, $p=0.50$ and $p=0.75$ yield the lowest four-task means ($3.00\%$ and $3.01\%$).

\paragraph{Numerical Verification and Runtime Comparisons for $C^2$-Jet}
Double-precision gradient checks against reverse-mode AD agree within $2.7\times 10^{-12}$ across all $12$ trained models, and full $20{,}000$-step $C^2$-AD runs match paired $C^2$-Jet accuracy ($3.02\%$ vs.\ $2.98\%$ mean on the same initialization). In formal $20{,}000$-update runs (fixed pure-Adam protocol including collocation sampling), $\mppinn$ averages $315\,\mathrm{s}$ ($237\text{--}453\,\mathrm{s}$) versus $3{,}986\,\mathrm{s}$ for uncompiled $C^2$-AD and $714\text{--}3{,}592\,\mathrm{s}$ across external baselines. Under matched vectorized-Adam timing projections (Table~\ref{tab:s11_forward}, Blocks~B--C; $353.4\,\mathrm{s}$ mean), $\mppinn$ attains $8.08\text{--}14.04\times$ ($11.02\times$ mean) speedups over uncompiled same-network $C^2$-AD ($2.74\text{--}4.92\times$ from analytical $C^2$-Jet alone and $2.57\text{--}2.95\times$ from compiler fusion).

\paragraph{Operator-Level Acceleration: Supplementary Triton Fused Pyramid and CUDA-Graph Verification}
As a supplementary operator-level extension on Case~5 (Table~\ref{tab:s11_triton}), the pure-Python/Triton four-point gather cubic B-spline backend (Section~\ref{sec:c2_jet}) matches FP64 references within $1.1\times 10^{-11}$ across all $12$ trained models. Pure encoder lookup under standard compilation (Protocol~1, \texttt{default}) accelerates $2.12\text{--}5.53\times$, peaking on 3D+t Klein--Gordon ($5.630 \to 1.019\,\mathrm{ms}$). On fixed-batch step timings (Protocol~2), Triton delivers $1.34\text{--}2.06\times$ speedups under standard compilation (\texttt{default}) and $1.04\text{--}1.33\times$ under CUDA-Graph replay (\texttt{reduce-overhead}).
\begin{table}[!tbp]
\centering
\setlength{\abovecaptionskip}{3pt}
\setlength{\belowcaptionskip}{2pt}
\caption{Supplementary Case~5 operator-acceleration check comparing the Triton fused cubic B-spline pyramid against the pure-PyTorch $C^2$-Jet backend on a single RTX~4090 GPU (deterministic zero-atomic backward accumulation). \textbf{Protocol~1}: encoder-only CUDA-event medians (\texttt{default}). \textbf{Protocol~2}: fixed-batch matched-optimizer $20{,}000$-step projections. \textbf{Protocol~3}: full $20{,}000$-update training runs including collocation sampling (single representative run).}
\label{tab:s11_triton}
{\fontsize{6.6}{7.5}\selectfont
\renewcommand{\arraystretch}{0.88}
\setlength{\tabcolsep}{2.2pt}
\begin{tabular}{@{}lccccc@{}}
\toprule
Protocol / Metric & \shortstack{Helmholtz\\(P1, 2D)} & \shortstack{Allen--Cahn\\(P2a, 1D+t)} & \shortstack{Cavity\\(P2b, 2D)} & \shortstack{Klein--Gordon\\(P3, 3D+t)} & \shortstack{Summary /\\Range} \\
\midrule
\multicolumn{6}{@{}l@{}}{\textit{Protocol 1: Encoder-only CUDA-event breakdown (\texttt{default}, ms/step, PyTorch orig $\to$ Triton pyramid)}} \\
\midrule
Lookup, ms (ratio) & $1.888{\to}0.872$ ($2.17\times$) & $2.370{\to}1.042$ ($2.28\times$) & $1.923{\to}0.906$ ($2.12\times$) & $5.630{\to}1.019$ ($5.53\times$) & $2.12\text{--}5.53\times$ \\
\midrule
\multicolumn{6}{@{}l@{}}{\textit{Protocol 2: Fixed-batch matched-optimizer 20k-step projections (s)}} \\
\midrule
Matched \texttt{default} (Tr/orig) & $70.3/95.5$ ($1.36\times$) & $86.9/124.1$ ($1.43\times$) & $75.1/100.5$ ($1.34\times$) & $92.3/190.0$ ($2.06\times$) & $1.34\text{--}2.06\times$ \\
Matched \texttt{reduce-oh} (Tr/orig) & $32.1/33.3$ ($1.04\times$) & $34.3/36.1$ ($1.05\times$) & $33.4/34.7$ ($1.04\times$) & $36.9/49.0$ ($1.33\times$) & $1.04\text{--}1.33\times$ \\
\midrule
\multicolumn{6}{@{}l@{}}{\textit{Protocol 3: Full 20,000-update runs including sampling (single representative run)}} \\
\midrule
Rel.\ $L_2$ \% (Tr/PyTorch) & $0.757/0.783$ & $4.522/4.641$ & $6.457/6.439$ & $0.050/0.050$ & $2.946/2.978$ \\
Time, s (PyTorch \texttt{default}) & $239.71$ & $313.93$ & $254.35$ & $454.13$ & $315.53$ (mean) \\
Time, s (Triton \texttt{default}) & $217.08$ & $233.10$ & $218.58$ & $287.50$ & $239.07$ (mean) \\
Time, s (Triton \texttt{reduce-oh})$^\dagger$ & $63.19$ ($3.79\times$) & $71.23$ ($4.41\times$) & $68.74$ ($3.70\times$) & $75.33$ ($6.03\times$) & $69.62$ ($4.53\times$) \\
\bottomrule
\end{tabular}}
\par\vspace{2pt}
\begin{minipage}{\textwidth}
\fontsize{6.5}{7.4}\selectfont
\noindent Abbreviations: Tr = Triton fused pyramid, orig = PyTorch original $C^2$-Jet, \texttt{reduce-oh} = \texttt{reduce-overhead}; Protocol~3 Rel.\ $L_2$ summary gives four-task means ($2.946\%$ vs.\ $2.978\%$). $^\dagger$Combined Triton fusion and CUDA-graph replay ratio vs.\ PyTorch \texttt{default}. Triton \texttt{default} and \texttt{reduce-overhead} produce bit-identical checkpoints and predictions.
\end{minipage}
\vspace{-8pt}
\end{table}

In full $20{,}000$-update training with collocation sampling (Protocol~3, representative run), the Triton backend matches PyTorch accuracy ($2.946\%$ vs.\ $2.978\%$ mean, bit-identical across compiler modes) while lowering mean wall time from $315.53\,\mathrm{s}$ (PyTorch standard compilation) to $239.07\,\mathrm{s}$ (Triton standard compilation) and $69.62\,\mathrm{s}$ (Triton with CUDA-Graph replay, a $4.53\times$ mean reduction).

\FloatBarrier
\section{Discussion}
\label{sec:discussion}

Table~\ref{tab:regime_guide} synthesizes the three $\mppinn$ configurations alongside their governing mechanisms and applicability limits. Viewed across all five benchmarks, our results are best understood not as claiming universal superiority over specialized numerical solvers or heavily tuned coordinate PINNs, but as clarifying how spline continuity, multi-resolution conditioning, and temporal structure match specific physical regimes.

First, each class is bounded by the physical regime it was tested on. Stable long-horizon \emph{out-of-window forecasting} is supported specifically by saturated oscillatory wakes (Cases~1 and~2), where the norm-preserving $\mathrm{SO}(C)$ temporal flow suppresses amplitude blow-up and keeps phase error small over the tested horizon; when wake flow is still growing nonperiodically during startup, forecast error jumps to $29.17\%$. Similarly, the Case~2 heated wake intentionally enforces a simplified constant-property effective transport prior to evaluate assimilation under model misspecification: this captures wake vortex shedding accurately ($6.21\%$) and yields consistent effective transport parameters ($Pr_{\mathrm{eff}}=0.388$), but leaves a localized $128.2\,\mathrm{K}$ near-cylinder temperature RMSE inside the thin $942.7\,\mathrm{K}$ thermal boundary layer. On temporally aperiodic 2D and 3D turbulence (Cases~3 and~4), Class~II space--time planes target \emph{within-window} reconstruction of withheld odd frames (including the terminal one-step frame) rather than chaotic long-horizon extrapolation, and Case~5 evaluates forward PDE performance under a fixed $20{,}000$-step pure-Adam budget rather than competing with second-order L-BFGS or adaptive causal-weighting pipelines.

Second, spline resolution interacts directly with sensor sparsity. As shown in Case~3, refining the spatial plane from $40^2$ to $56^2$ extends high-wavenumber spectral recovery across $k=21\text{--}28$ closer to the $k^{-3}$ enstrophy cascade, yet reduces the average number of sensors inside each $4h$ cubic support cell, causing a modest bulk velocity trade-off on decaying turbulence ($12.75\%\to 14.04\%$). Likewise, in 3D isotropic turbulence (Case~4), the 4D multi-plane pyramid retains more than twice QRes's shell energy at $k=10$ ($50.3\%$), but fine-scale energy beyond $k=10$ still rolls off toward $k=48$ under $0.1\%\text{--}1.0\%$ Eulerian sampling without explicit subgrid closure.

Third, three implementation boundaries merit attention in practice. Current $C^2$-Jet recurrences evaluate pure axial derivatives $(\partial_a, \partial_{aa})$ directly; equations with cross derivatives $\partial_{x_i x_j}$ ($i\ne j$) or curvilinear mappings require directional-derivative extensions. Nonperiodic Class~II time planes have no control knots past the final observed frame $t_H$, making out-of-window behavior sensitive to the chosen continuation rule. Finally, all main benchmarks were executed on an RTX~4090 GPU server, where $\mppinn$ uses \texttt{torch.compile} while external baselines run standard reverse-mode AD (with matched-optimizer timing projections reported in Tables~\ref{tab:f3_s10} and~\ref{tab:s11_forward}).

\begin{table}[p]
\centering
\caption{Regime-selection guide for $\mppinn$ across Cases~1--5, summarizing primary strengths, governing mechanisms, and key trade-offs.}
\label{tab:regime_guide}
{\fontsize{7.2}{8.6}\selectfont
\setlength{\tabcolsep}{2.6pt}
\renewcommand{\arraystretch}{1.14}
\begin{tabular}{>{\raggedright\arraybackslash}p{2.45cm}>{\raggedright\arraybackslash}p{2.35cm}>{\raggedright\arraybackslash}p{3.85cm}>{\raggedright\arraybackslash}p{3.35cm}>{\raggedright\arraybackslash}p{3.50cm}}
\toprule
Physical / Data Regime & Configuration & Primary Empirical Strengths & Governing Mechanism & Scope \& Trade-Offs \\
\midrule
Sparse oscillatory wakes (single- or multi-frequency out-of-window forecast) & \textbf{Class~I (Algorithm~\ref{alg:class1})} \newline $\mathrm{SO}(C)$ $C^2$-Jet $\mppinn$ ($222.0\text{--}230.5\mathrm{k}$) & Case~1: $0.392\%$ future velocity error ($4.2\times$ below $\qresh$; $3.0\,\mathrm{min}$). Case~2 periodic: $6.21\%$ velocity and $47.94\%$ $T_{\mathrm{anom}}$ ($10.2\,\mathrm{min}$), lower than $\qresh$ on all layouts; under $2\%\text{--}5\%$ noise, velocity stays at $6.23\%\text{--}6.34\%$ and $T_{\mathrm{abs}}$ at $4.43\%$. & Unwarped $L$-level $C^2$ planes + $\mathrm{SO}(C)$ flow $\exp(\tau\mathbf{A})$ from a skew-symmetric generator (Rayleigh MF-OMP, Daleckii--Krein $\operatorname{sinc}_{\pi}$ adjoint) + coord-aug.\ QRes $C^2$-Jet. & Unseen Layouts~2--6 confirm $0.396\%$ (Case~1) and $6.25\%$ (Case~2). Constant-property Case~2 prior retains a $128.2\,\mathrm{K}$ near-cylinder temperature RMSE; nonperiodic startup ($29.17\%$) falls outside the norm-preserving $\mathrm{SO}(C)$ regime. \\
\midrule
Sparse nonperiodic turbulence or in-window transients & \textbf{Class~II (Algorithm~\ref{alg:class2})} \newline Nonperiodic Space--Time $C^2$-Jet $\mppinn$ & Case~2 startup ($239.0\mathrm{k}$): $4.74\%$ history velocity and $4.66\%$ $T_{\mathrm{abs}}$. Case~3 ($40^2$, $164.7\mathrm{k}$): $3.34\%$ (Kolmogorov) and $12.75\%$ (decaying) velocity error, beating all five coordinate baselines on every layout ($7.6\text{--}7.9\times$ faster than AD); $56^2$ ($239.5\mathrm{k}$) cuts $k=8\text{--}28$ spectral RMSE to $0.472$ and $0.541$. Case~4 (4D, $791.7\mathrm{k}$, $0.51\text{--}0.56\,\mathrm{h}$): lowest 3D velocity ($8.35\%$ at $1.0\%$, $10.51\%$ at $0.1\%$) and highest $r(\omega_z)$ ($0.746$, $0.691$). & Nonperiodic $C^2$ planes omit the periodic carrier; coordinate-augmented QRes decoding with $C^2$-Jet eliminates nested coordinate AD; $56^2$ increases grid capacity with stronger $\lambda_{\mathrm{TV}}$. & Nonperiodic space--time planes target in-window reconstruction; Case~2 startup out-of-window forecasts depend on the continuation rule ($386.30\%$ Eq.~\eqref{eq:lin_extrap} vs.\ $35.15\%$ persistence). Case~3 balances $40^2$ velocity accuracy against $56^2$ high-wavenumber spectral fidelity; Case~4 high-$k$ shell energy rolls off toward $k=48$. \\
\midrule
Forward 2D/4D PDEs without interior data (pure-axis operators) & \textbf{Class~III (Algorithm~\ref{alg:class3})} \newline Unified QRes $\mppinn$ ($C^2$-Jet) & Case~5: lowest mean error on all four PDEs ($3.01\%$ mean, matching $C^2$-AD at $3.02\%$) with $187.2\text{--}190.3\mathrm{k}$ parameters ($22\text{--}45\times$ fewer than SPINN) and $8.08\text{--}14.04\times$ matched speedups over uncompiled AD ($315\,\mathrm{s}$ formal mean). & Tapered coarse-to-fine $C^2$ pyramids with multiscale initialization (Principle~H1, $p=0.75$) + unified two-bias QRes (no coord.\ skip) + $C^2$-Jet; $C^0$ control degrades severely on Helmholtz and cavity while indirect QRes curvature retains $7.83\%$ and $7.72\%$ on Allen--Cahn and Klein--Gordon. & Uses a $5\times$ plane-to-decoder LR ratio and pure axial derivatives $(\partial_a, \partial_{aa})$; weak cavity bottom-corner eddies remain challenging across all neural solvers ($\mppinn$ fine-grid displacement $0.0324\text{--}0.0466$). \\
\bottomrule
\end{tabular}}
\end{table}

\FloatBarrier
\section{Conclusions}
\label{sec:conclusions}

We presented \emph{Multi-Plane Decomposed Physics-Informed Neural Networks} ($\mppinn$), combining unwarped $C^2$ cubic B-spline feature planes, compact two-bias QRes decoders, and analytical forward second-order derivative propagation ($C^2$-Jet). Analyzing the linearized data and differential kernels (Section~\ref{sec:ntk_analysis}, derivations in \ref{sec:appendix_proofs}) clarifies why cubic B-splines supply continuous direct grid curvature whereas piecewise bilinear grids lose interior pure second derivatives, and motivates coarse-to-fine pyramid scaling against $O(R^4)$ single-grid curvature stiffness.

Because flow extrapolation, sparse turbulence reconstruction, and data-free PDE solving pose distinct physical and mathematical demands, our conclusions are bounded by the specific regime each configuration addresses (Table~\ref{tab:regime_guide}):
\begin{enumerate}\setlength{\itemsep}{2pt}\setlength{\topsep}{3pt}
\item \textbf{Long-horizon out-of-window forecasting on oscillatory wakes:} Stable temporal extrapolation beyond the sensor window is supported specifically by periodic and multi-frequency oscillatory wakes (Cases~1 and~2). Pairing spatial spline planes with an orthogonal $\mathrm{SO}(C)$ temporal flow initialized from historical sensor spectra lowers future velocity error to $0.392\%$ on the isothermal wake and $6.21\%$ on the heated channel wake across six sensor layouts, with minimal degradation under $2\%\text{--}5\%$ Case~2 Gaussian noise. Two physical boundaries apply: enforcing an intentionally simplified constant-property effective prior against variable-density Case~2 data captures coherent vortex shedding ($Pr_{\mathrm{eff}}=0.388$) yet leaves a $128.2\,\mathrm{K}$ near-cylinder temperature RMSE, and nonperiodic wake startup raises Class~I forecast error to $29.17\%$.
\item \textbf{Within-window sparse reconstruction of transients and turbulence:} On Case~2 developing startup flow (in-window historical reconstruction) and temporally aperiodic 2D and 3D turbulence (Cases~3 and~4, withheld odd frames including the terminal one-step frame), Class~II space--time spline planes target within-window reconstruction rather than chaotic long-horizon forecasting. At $1.0\%$ sensing on even frames, the $40^2$ configuration lowers withheld odd-frame velocity and vorticity errors across all $50$ paired 2D comparisons against five coordinate baselines, while $56^2$ (with $\lambda_{\mathrm{TV}}=10^{-3}$) improves $k=21\text{--}28$ spectral recovery with a modest bulk-velocity trade-off on decaying turbulence. In 3D isotropic turbulence ($0.1\%$ and $1.0\%$ sensing), 4D multi-resolution $\mppinn$ achieves the lowest holdout velocity errors ($10.51\%$ and $8.35\%$) and highest midplane vorticity correlations ($0.691$ and $0.746$) in $0.51\text{--}0.56\,\mathrm{h}$, though fine-scale energy past $k=10$ still rolls off under sparse Eulerian sampling.
\item \textbf{Forward PDE solving without interior observations:} Under a fixed $20{,}000$-step pure-Adam protocol (Case~5), Class~III cubic B-spline pyramids achieve the lowest error on all four tasks ($3.01\%$ mean) at $8.08\text{--}14.04\times$ matched-optimizer projected speedups over uncompiled AD ($315\,\mathrm{s}$ formal mean, lowered to $239.07\,\mathrm{s}$ with a supplementary fused Triton kernel and $69.62\,\mathrm{s}$ with Triton plus CUDA-Graph replay in the representative run), while controlled $C^0$ ablations align with the direct-curvature breakdown of bilinear grids on curvature-dominated tasks.
\end{enumerate}

Natural directions for future work include incorporating bounded growth/decay modes and variable-density transport priors into Class~I for transitional thermal wakes; extending analytical $C^2$-Jet recurrences to mixed partial derivatives ($\partial_{x_i x_j}$) and curvilinear domains; and deploying fused Triton multiplane kernels for higher-resolution 3D+t turbulent data assimilation.

\section*{CRediT authorship contribution statement}
\textbf{Yuanzhe He}: Conceptualization, Methodology, Software, Validation, Formal analysis, Investigation, Visualization, Writing -- original draft.
\textbf{Shijie Xu}: Investigation, Validation, Writing -- review \& editing.
\textbf{Yutao Zheng}: Data curation, Validation, Writing -- review \& editing.
\textbf{Ning Liu}: Formal analysis, Validation, Writing -- review \& editing.
\textbf{Weiwei Cai}: Supervision, Resources, Formal analysis, Writing -- review \& editing, Project administration.

\section*{Declaration of competing interest}
The authors declare that they have no known competing financial interests or personal relationships that could have appeared to influence the work reported in this paper.

\section*{Data and code availability}
Code, benchmark configurations, evaluation scripts, and archived experiment outputs will be released under the MIT license at \url{https://github.com/Hyz617/MP_PINNs} upon arXiv preprint release or paper acceptance, with permanent archive identifiers supplied in the final article.

\section*{Acknowledgments}
This work was supported by the Ministry of Education of the People's Republic of China, Scientific Research Innovation Capability Support Project for Young Faculty (Grant No.~ZYGXQNJSKYCXNLZCXM-E8), and the National Natural Science Foundation of China (NSFC) Innovative Research Group Project (Grant No.~12521002).

\FloatBarrier
\appendix
\setcounter{figure}{0}
\renewcommand{\thefigure}{A.\arabic{figure}}
\setcounter{table}{0}
\renewcommand{\thetable}{A.\arabic{table}}
\section{Supplementary Forward-PDE Visualizations and Controlled Ablations}
\label{sec:appendix}

\begin{figure}[!hbp]
\centering
\includegraphics[width=0.90\textwidth]{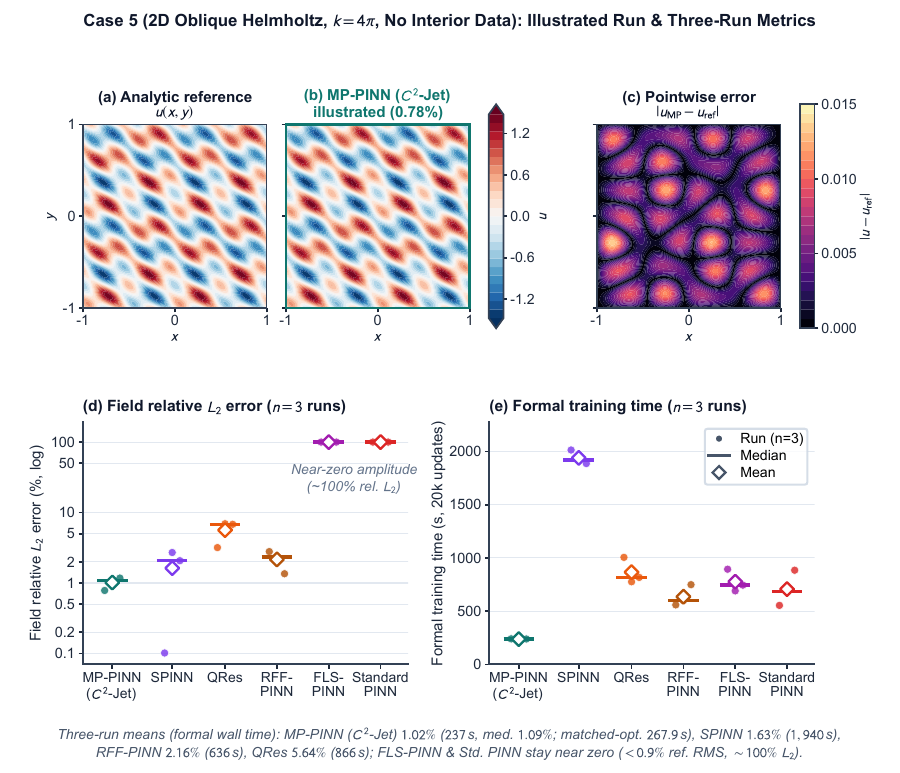}
\caption{Supplementary Case~5 2D oblique Helmholtz ($k=4\pi$; representative run shown, three-run summaries in Table~\ref{tab:s11_forward}). (a--c)~Exact reference, unified $\mppinn$ ($C^2$-Jet, $0.78\%$), and unclipped pointwise error $|u_{\mathrm{MP}}-u_{\mathrm{ref}}|$ on $[0,0.015]$. (d, e)~Three-run $L_2$ error and formal wall time (matched-optimizer projections in Table~\ref{tab:s11_forward}, Block~B).}
\label{fig:app_p1}
\end{figure}

\begin{figure}[!tbp]
\centering
\setlength{\abovecaptionskip}{5pt}
\includegraphics[width=0.90\textwidth]{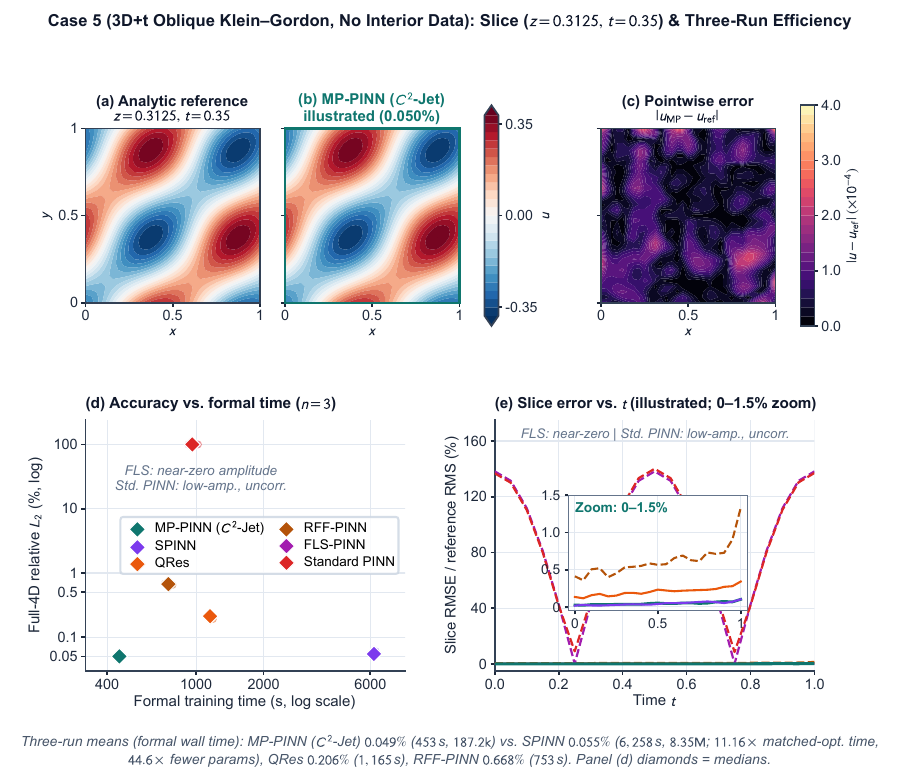}
\caption{Supplementary Case~5 3D+t oblique Klein--Gordon (representative run shown; three-run summaries in Table~\ref{tab:s11_forward}). (a--c)~Slice ($z=0.3125, t=0.35$) exact reference, unified $\mppinn$ ($C^2$-Jet, $0.050\%$), and unclipped error on $[0,4.0]\times 10^{-4}$. (d)~Full-4D $L_2$ error vs.\ formal wall time across three runs (coordinatewise medians). (e)~Normalized temporal-slice RMSE vs.\ $t$ with a $0\text{--}1.5\%$ inset resolving the four converged models.}
\label{fig:app_p3}
\end{figure}

Figures~\ref{fig:app_p1} and~\ref{fig:app_p3} supplement Section~\ref{sec:scope} and Table~\ref{tab:s11_forward} with the remaining two Case~5 forward PDEs: 2D oblique Helmholtz ($k=4\pi$; representative $\mppinn$ error $0.78\%$, max $0.0137$, formal mean wall time $237\,\mathrm{s}$) and 3D+t oblique Klein--Gordon (slice $z=0.3125, t=0.35$; representative 4D error $0.050\%$, slice max $3.65\times 10^{-4}$, formal mean $453\,\mathrm{s}$ vs.\ $6{,}258\,\mathrm{s}$ for SPINN). Table~\ref{tab:app_case5_ablations} reports two accuracy studies under the identical Case~5 protocol ($20{,}000$ pure-Adam updates on shared collocation batches in strict FP32, with hyperparameters chosen solely from physics residuals on a separate development initialization and evaluated across three independent runs; wall times are omitted because these supplementary runs executed on cloud NVIDIA~L4 GPUs). Block~A sweeps the Principle~H1 multilevel initialization exponent $p\in\{0.00,0.50,0.75,1.00\}$, while Block~B evaluates parameter-matched ($176.5\text{--}185.2\mathrm{k}$) localized-grid baselines: overlapping-subdomain FBPINN~\cite{moseley2023fbpinn} ($3\times 3$ in 2D and $2\times 2\times 2\times 1$ in 4D with $C^2$ partition-of-unity windows and local \texttt{tanh} MLPs), geometric multilinear hash encoding with central finite differences ($h_{\mathrm{FD}}=10^{-2}$) following official PINN-Hash~\cite{huang2024hash}, and an exact-derivative $C^2$ quintic-smoothstep hash control (analytical derivatives verified to $<10^{-12}$ against reverse-mode AD in FP64).

\begin{table}[!htbp]
\centering
\caption{Supplementary Case~5 accuracy-only ablations under the shared $20{,}000$-update pure-Adam protocol ($n=3$ independent runs, mean $\pm 1$ sample SD relative $L_2$ error in \%; hyperparameters selected strictly from physics residuals). \textbf{Block~A}: Principle~H1 multilevel initialization exponent $\sigma_{\mathrm{std}}(R_\ell)\propto R_\ell^{-p}$ on Class~III $\mppinn$ ($187.2\mathrm{k}\text{--}190.3\mathrm{k}$ parameters; $p=0.75$ row from Table~\ref{tab:s11_forward}). \textbf{Block~B}: Parameter-matched localized-grid baselines evaluated on identical collocation batches.}
\label{tab:app_case5_ablations}
{\fontsize{7.4}{8.8}\selectfont
\setlength{\tabcolsep}{3.4pt}
\begin{tabular}{@{}lcccccc@{}}
\toprule
Configuration / Method & Params & \shortstack{Helmholtz\\(P1, 2D)} & \shortstack{Allen--Cahn\\(P2a, 1D+t)} & \shortstack{Cavity\\(P2b, $Re{=}100$)} & \shortstack{Klein--Gordon\\(P3, 3D+t)} & \shortstack{4-Task\\Mean} \\
\midrule
\multicolumn{7}{@{}l@{}}{\textit{Block A: Principle H1 Multilevel Initialization Exponent Sweep ($\sigma_{\mathrm{std}}(R_\ell)\propto R_\ell^{-p}$, Class III $\mppinn$)}} \\
\midrule
$p = 0.00$ (Unscaled) & $187.2\text{--}190.3\mathrm{k}$ & $0.98 \pm 0.12$ & $4.83 \pm 0.60$ & $6.81 \pm 0.09$ & $0.051 \pm 0.000$ & $3.17$ \\
$p = 0.50$ & $187.2\text{--}190.3\mathrm{k}$ & $\mathbf{0.80 \pm 0.25}$ & $4.65 \pm 0.69$ & $\mathbf{6.50 \pm 0.08}$ & $\mathbf{0.049 \pm 0.002}$ & $\mathbf{3.00}$ \\
$p = 0.75$ (Default, Table~\ref{tab:s11_forward}) & $187.2\text{--}190.3\mathrm{k}$ & $1.02 \pm 0.21$ & $\mathbf{4.44 \pm 0.37}$ & $6.53 \pm 0.08$ & $\mathbf{0.049 \pm 0.003}$ & $3.01$ \\
$p = 1.00$ (Over-damped) & $187.2\text{--}190.3\mathrm{k}$ & $1.09 \pm 0.16$ & $4.89 \pm 0.30$ & $6.51 \pm 0.02$ & $\mathbf{0.049 \pm 0.004}$ & $3.14$ \\
\midrule
\multicolumn{7}{@{}l@{}}{\textit{Block B: Parameter-Matched Localized-Grid Baselines (Identical 20,000-Update Pure-Adam LHS Protocol)}} \\
\midrule
FBPINN~\cite{moseley2023fbpinn} ($C^2$ PoU subdomains) & $179.7\text{--}180.0\mathrm{k}$ & $58.79 \pm 11.58$ & $58.87 \pm 0.49$ & $38.10 \pm 2.63$ & $34.82 \pm 4.22$ & $47.64$ \\
PINN-Hash (FD)~\cite{huang2024hash} (Multilinear + central FD) & $176.5\text{--}185.2\mathrm{k}$ & $75.96 \pm 1.27$ & $53.49 \pm 0.83$ & $70.02 \pm 2.05$ & $24.91 \pm 0.26$ & $56.09$ \\
Hash-PINN ($C^2$ smoothstep, exact AD) & $176.5\text{--}185.2\mathrm{k}$ & $67.41 \pm 1.17$ & $98.77 \pm 0.01$ & $90.36 \pm 0.11$ & $79.43 \pm 0.04$ & $83.99$ \\
\bottomrule
\end{tabular}}
\end{table}

\FloatBarrier
\section{Mathematical Derivations for Grid Conditioning and Direct Curvature}
\label{sec:appendix_proofs}

Throughout these derivations, we consider finitely many observation and collocation points in a bounded domain $D\subset\mathbb{R}^d$ ($d\ge 2$, $d_{\mathrm{out}}\ge 1$), a fixed parameter vector $\theta$ in an open neighborhood $U\subset\mathbb{R}^{N_\theta}$ on which the stacked residual $\bm{r}:U\to\mathbb{R}^{N_r}$ is $C^1$, $\lambda_{\mathrm{PDE}}\ge 0$, positive block learning-rate weights $\alpha_b>0$, axis-aligned affine plane projections $\eta_m^{(p)}=a_m\xi_{i_m}+c_m$ ($i_1\ne i_2$, $a_m\ne 0$) with spacings $h_{p,m}>0$, no repeated plane within a single Hadamard product, $C^3$ parameter-independent auxiliary features, and a $C^3$ downstream decoder $\mathcal{D}_\psi$ on an open neighborhood of the compact feature range.

\subsection{Additive Parameter-Block Kernel Structure}
\label{sec:app_ntk_decomp}
Write $\bm r=[\bm r_u^\top,\sqrt{\lambda_{\mathrm{PDE}}}\bm r_r^\top]^\top\in\mathbb R^{N_r}$ and $N_\theta=\sum_b n_b$. The disjoint coordinate embeddings have block-diagonal coordinate Jacobian $\partial\theta/\partial(\theta_b)_b=\operatorname{diag}_b(\mathbf I_{n_b})$. The residual Jacobian itself is a horizontal block matrix, not generally block diagonal. Set $\mathbf J_b=\partial\bm r/\partial\theta_b\in\mathbb R^{N_r\times n_b}$ and factor
\begin{align*}
\mathbf J_0&=[\mathbf J_{\mathrm P},\mathbf J_{\mathrm D},
\mathbf J_{\mathrm G},\mathbf J_{\mathrm{phys}}],&
\mathbf J&=\mathbf J_0\operatorname{diag}_b(\sqrt{\alpha_b}\mathbf I_{n_b}),\\
\mathbf K_{\mathbf M_{\mathrm{opt}}}
&=\mathbf J_0\mathbf M_{\mathrm{opt}}\mathbf J_0^\top
=\mathbf J\mathbf J^\top
=\sum_b\alpha_b\mathbf J_b\mathbf J_b^\top .
\end{align*}
This proves Eq.~\eqref{eq:ntk_additive}: block-diagonality of the metric removes cross products between distinct parameter blocks. For every $\bm v\in\mathbb R^{N_r}$, each quadratic form is $\alpha_b\|\mathbf J_b^\top\bm v\|_2^2\ge0$, and their sum is $\|\mathbf J^\top\bm v\|_2^2\ge0$. This proves symmetry and PSD, including inactive zero blocks.

For the Case~2 physical parameters $\tilde{\theta}_{\mathrm{phys}}=(\beta_\alpha,\beta_\nu,\beta_\kappa)\in\mathbb{R}^3$ mapped via $\alpha=2\sigma(\beta_\alpha)$ ($\sigma(z)=(1+e^{-z})^{-1}$), $\hat{\nu}=10^{-6}+\mathrm{softplus}(\beta_\nu)$, and $\hat{\kappa}=10^{-6}+\mathrm{softplus}(\beta_\kappa)$, the identities $\sigma'(z)=\sigma(z)[1-\sigma(z)]$ and $[\log(1+e^z)]'=\sigma(z)$ give
\[
\begin{aligned}
\mathbf D_{\mathrm{phys}}
&=\frac{\partial(\alpha,\hat\nu,\hat\kappa)}
{\partial(\beta_\alpha,\beta_\nu,\beta_\kappa)}
=\operatorname{diag}(d_\alpha,d_\nu,d_\kappa),\\
d_\alpha&=2\sigma(\beta_\alpha)[1-\sigma(\beta_\alpha)]\in(0,1/2],\\
d_\nu&=\sigma(\beta_\nu)\in(0,1),\qquad
d_\kappa=\sigma(\beta_\kappa)\in(0,1).
\end{aligned}
\]
Thus $\mathbf D_{\mathrm{phys}}\succ0$ and $\mathbf D_{\mathrm{phys}}\mathbf D_{\mathrm{phys}}^\top=\operatorname{diag}(d_\alpha^2,d_\nu^2,d_\kappa^2)\succ0$ for all finite parameter values. Let $\mathbf H=\partial\bm r_r/\partial(\alpha,\hat\nu,\hat\kappa)$. Since predictions are independent of these three optimizer coordinates,
\[
\mathbf J_{\mathrm{phys}}
=\begin{bmatrix}\mathbf0\\ \sqrt{\lambda_{\mathrm{PDE}}}\mathbf H\mathbf D_{\mathrm{phys}}\end{bmatrix},
\qquad
\mathbf K_{\mathrm{phys}}
=\begin{bmatrix}
\mathbf0&\mathbf0\\
\mathbf0&\lambda_{\mathrm{PDE}}\alpha_{\mathrm{phys}}
\mathbf H\mathbf D_{\mathrm{phys}}^2\mathbf H^\top
\end{bmatrix}.
\]
The lower-right quadratic form is $\lambda_{\mathrm{PDE}}\alpha_{\mathrm{phys}}\|\mathbf D_{\mathrm{phys}}\mathbf H^\top\bm v_r\|_2^2\ge0$, and its rank is at most three.

Finally, put $C=C_{\mathrm{dyn}}$ and index the independent skew entries by $1\le a<b\le C$. The linear map $\bm\Pi:\mathbb R^{C^2}\to\mathbb R^{\binom C2}$ sends $\operatorname{vec}\mathbf M$ to $((M_{ab}-M_{ba})/2)_{a<b}$. The decoder depends on $\mathbf M$ only through this map and $\exp(\tau\mathbf A)$ (Eqs.~\eqref{eq:so2_rot}--\eqref{eq:class1_mp_detail}). Hence $\mathbf J_{\mathrm G}=\mathbf J_A\bm\Pi$, where $\mathbf J_A$ differentiates with respect to the independent skew entries. Consequently,
\[
\mathbf K_{\mathrm G}=\alpha_{\mathrm G}
(\mathbf J_A\bm\Pi)(\mathbf J_A\bm\Pi)^\top\succeq0,
\qquad
\operatorname{rank}\mathbf K_{\mathrm G}
\le\operatorname{rank}\bm\Pi=\binom C2 .
\]

\subsection{Localized Spline Support and Shift-Averaged Envelope}
\label{sec:app_ntk_support}
The centered cardinal bases have the explicit formulas
\[
B_1(s)=
\begin{cases}
1-|s|,& |s|<1,\\
0,& |s|\ge1,
\end{cases}
\qquad
B_3(s)=
\begin{cases}
\frac23-s^2+\frac12|s|^3,& |s|\le1,\\
\frac16(2-|s|)^3,&1<|s|<2,\\
0,&|s|\ge2.
\end{cases}
\]
These formulas give the stated regularity, support, and zero endpoint values. With $\bm e_c$ the $c$-th channel vector, linearity of one plane and the chain rule give
\begin{align*}
\frac{\partial\bm f^{(p)}}{\partial P^{(p)}_{c,j}}
&=\bm e_c\beta_{p,j},&
\frac{\partial\bm y_\theta}{\partial P^{(p)}_{c,j}}
&=\mathbf G^{(p)}_{:,c}\beta_{p,j},\\
\mathbf K_{\mathrm{plane},uu}(\bm\xi,\bm\xi')
&=\sum_{p,c,j}\alpha_{\mathrm P}
\mathbf G^{(p)}_{:,c}(\bm\xi)\mathbf G^{(p)}_{:,c}(\bm\xi')^\top
\beta_{p,j}(\bm\eta)\beta_{p,j}(\bm\eta').
\end{align*}
The finite sums over channels and nodes separate, proving Eq.~\eqref{eq:ntk_plane_uu}. For the infinite scalar basis, $j=(j_1,j_2)\in\mathbb Z^2$ and $\beta_{p,j}=\prod_{m=1}^2B_q(\eta_m/h_{p,m}-j_m)$. Its locally finite double sum separates by axes, proving Eq.~\eqref{eq:bspline_kernel}. If $|\eta_m-\eta_m'|\ge(q+1)h_{p,m}$, the two arguments cannot both belong to the open support of the same shifted basis. At equality the only possible contact is at zero-valued endpoints. Every product therefore vanishes.

To specify boundary replication exactly, use one axis with $N\ge2$ controls and dimensionless coordinate $t=\eta/h\in[0,N-1]$. Define $\rho(i)=\min(\max(i,0),N-1)$ and
\[
\widetilde B_j(t)=\sum_{\rho(i)=j}B_q(t-i),\qquad
\sum_{i\in\mathbb Z}P_{\rho(i)}B_q(t-i)
=\sum_{j=0}^{N-1}P_j\widetilde B_j(t).
\]
For $q=3$ at $t=0$, only $i=-1,0,1$ contribute, with weights $1/6,2/3,1/6$. Replication sends $i=-1,0$ to control zero, yielding $\widetilde B_0(0)=5/6$, $\widetilde B_1(0)=1/6$; reflection gives the opposite endpoint. Periodic identification instead uses $\widetilde B_j^{\mathrm{per}}(t)=\sum_{\ell\in\mathbb Z}B_q(t-j-\ell N)$. A nonzero kernel product then requires a pair of periodic images separated by less than $(q+1)h$, which gives the support statement in the shortest periodic distance.

At an interior cubic knot and half-cell midpoint, respectively,
\[
\begin{aligned}
\sum_iB_3(-i)^2&=(2/3)^2+2(1/6)^2=1/2,\\
B_3(\pm1/2)&=23/48,\qquad B_3(\pm3/2)=1/48,\\
\sum_iB_3(1/2-i)^2&=2(23^2+1)/48^2=265/576,\\
\widetilde B_0(0)^2+\widetilde B_1(0)^2&=(5/6)^2+(1/6)^2=26/36 .
\end{aligned}
\]
Their unequal diagonal values rule out translation invariance. To average the infinite-grid phase, set $t=\eta/h$, $\delta=(\eta'-\eta)/h$, and $u=\phi/h$. Nonnegativity permits interchange of the sum and integral. The intervals $[t-i,t+1-i)$ partition $\mathbb R$, so the change of variable $v=t+u-i$ gives
\begin{align*}
\frac1h\int_0^h\sum_i
B_3((\eta+\phi)/h-i)B_3((\eta'+\phi)/h-i)\,d\phi
&=\sum_i\int_{t-i}^{t+1-i}B_3(v)B_3(v+\delta)\,dv\\
&=\int_{\mathbb R}B_3(v)B_3(v+\delta)\,dv\\
&=(B_3*B_3)(\delta).
\end{align*}
The last equality uses evenness. For completeness, let $\chi=\mathbf1_{[-1/2,1/2]}$. Integrating convolutions of interval indicators gives $B_1=\chi*\chi$ and
\[
B_3=\chi*\chi*\chi*\chi
=\frac16\sum_{\ell=0}^4(-1)^\ell\binom4\ell(s+2-\ell)_+^3,
\qquad (x)_+=\max(x,0).
\]
Expanding this expression on the intervals separated by $-2,-1,0,1,2$ gives the piecewise cubic above. The Fourier transform of one interval indicator and the convolution theorem yield
\[
\widehat\chi(\xi)=\int_{-1/2}^{1/2}e^{-\mathrm i\xi s}\,ds
=\operatorname{sinc}_0(\xi/2),\qquad
\widehat B_3(\xi)=\widehat\chi(\xi)^4
=\operatorname{sinc}_0^4(\xi/2).
\]
Therefore the averaged physical-coordinate kernel has transform $h\operatorname{sinc}_0^8(hk/2)$. Independent shifts multiply the two axial kernels and their transforms, giving the stated two-dimensional envelope and the axial ratio $(2/\pi)^8$.

\subsection{Lattice Toeplitz Symbols and Curvature Spectral Ratio}
\label{sec:app_ntk_toeplitz}
Put $b_k=B_q(k)$. This sequence has finite support, so its autocorrelation $G_{m,n}^{(q)}=\sum_jb_{m-j}b_{n-j}$ depends only on $m-n$ and defines a bounded self-adjoint convolution operator. For a finitely supported sequence $\bm v$, define $\widehat v(\theta)=\sum_n v_ne^{-\mathrm i n\theta}$ and $\widehat b(\theta)=\sum_k b_ke^{-\mathrm i k\theta}$. Parseval's identity gives
\begin{align*}
\bm v^*\mathbf G^{(q)}\bm v
&=\sum_j\left|\sum_n b_{n-j}v_n\right|^2
=\frac1{2\pi}\int_{-\pi}^{\pi}
|\widehat b(\theta)|^2|\widehat v(\theta)|^2\,d\theta,\\
\|\bm v\|_2^2
&=\frac1{2\pi}\int_{-\pi}^{\pi}|\widehat v(\theta)|^2\,d\theta .
\end{align*}
Thus the symbol is $|\widehat b|^2$. The bounds extend by density to $\ell^2(\mathbb Z)$ and, by zero extension of $\bm v$, to finite principal sections indexed by pairwise distinct projected lattice knots, provided all unmodified infinite-lattice basis columns are retained (no clipping or boundary replication); repeated projected indices are excluded. For $q=1$, $b_0=1$ and all other $b_k=0$. For $q=3$, $b_0=2/3$, $b_{\pm1}=1/6$, and the other samples vanish, so $\widehat b(\theta)=(2+\cos\theta)/3$. This proves Eq.~\eqref{eq:ntk_spectrum}. Tensor-product sampling multiplies the one-dimensional symbols; applying Parseval in each coordinate yields $a_q\mathbf I\preceq\mathbf S\preceq b_q\mathbf I$ in dimension $d_p\in\{1,2\}$ with $(a_1,b_1)=(1,1)$ and $(a_3,b_3)=(9^{-d_p},1)$, including $[1/81,1]$ in two dimensions for $q=3$.

Twice differentiating the piecewise cubic gives
\[
B_3''(s)=
\begin{cases}
-2+3|s|,& |s|\le1,\\
2-|s|,&1<|s|<2,\\
0,&|s|\ge2.
\end{cases}
\qquad
B_3''(0)=-2,\quad B_3''(\pm1)=1,\quad
B_3''(k)=0\ (|k|\ge2).
\]
The values match at $|s|=1,2$, so the derivative is continuous. Differentiation in $\eta$ supplies $h^{-2}$, giving the multiplier $h^{-2}(e^{\mathrm i\theta}-2+e^{-\mathrm i\theta})=-4h^{-2}\sin^2(\theta/2)$. Its squared modulus proves Eq.~\eqref{eq:ntk_rr_symbol}. Moreover,
\[
\frac{d}{d\theta}\left[16h^{-4}\sin^4(\theta/2)\right]
=32h^{-4}\sin^3(\theta/2)\cos(\theta/2)>0
\quad(0<\theta<\pi).
\]
The minimum on $[\pi/R,\pi]$ is therefore attained at $\pi/R$ and the maximum at $\pi$. Their ratio and its expansion as $R\to\infty$ are
\[
\frac{\max\sigma_{rr}}{\min\sigma_{rr}}
=\sin^{-4}\!\left(\frac{\pi}{2R}\right)
=\left(\frac{2R}{\pi}\right)^4
\left[1+\frac{\pi^2}{6R^2}+O(R^{-4})\right].
\]
This verifies the leading constant; excluding the zero mode and specifying the retained frequency band are essential.

For transfer to one network block, assume pairwise distinct projected lattice indices, retention of all unmodified infinite-lattice basis columns (no clipping or boundary replication), and a constant full-row-rank downstream Jacobian $\mathbf G^{(p)}(\bm\xi_n)\equiv\mathbf G_0\in\mathbb R^{d_{\mathrm{out}}\times C_p}$ ($d_{\mathrm{out}}\le C_p$, $\sigma_{\min}(\mathbf G_0)>0$). Together the first two hypotheses make $\mathbf S$ a finite principal section, hence $a_q\mathbf I\preceq\mathbf S\preceq b_q\mathbf I$ with $(a_1,b_1)=(1,1)$ and $(a_3,b_3)=(9^{-d_p},1)$. Distinct projected knots alone do not ensure the basis-column hypothesis: at a replicated cubic endpoint knot the scalar diagonal is $26/36$, rather than the infinite-lattice value $1/2$. Write $\mathbf A_0=\mathbf G_0\mathbf G_0^\top$ and use output-major ordering of samples. Equation~\eqref{eq:ntk_plane_uu} gives $\mathbf K=\alpha_{\mathrm P}\mathbf A_0\otimes\mathbf S$. Let $\mathbf A_0\bm u_i=\mu_i\bm u_i$ and $\mathbf S\bm w_j=\lambda_j\bm w_j$ be orthonormal eigenbases. Then $\bm u_i\otimes\bm w_j$ is an eigenvector of $\mathbf K$ with eigenvalue $\alpha_{\mathrm P}\mu_i\lambda_j$. For $\bm z=\sum_{i,j}z_{ij}\bm u_i\otimes\bm w_j$, its Rayleigh quotient is
\[
\frac{\bm z^\top\mathbf K\bm z}{\|\bm z\|_2^2}
=\alpha_{\mathrm P}\frac{\sum_{i,j}\mu_i\lambda_j|z_{ij}|^2}
{\sum_{i,j}|z_{ij}|^2}
\in\left[\alpha_{\mathrm P}a_q\sigma_{\min}(\mathbf G_0)^2,\,
\alpha_{\mathrm P}b_q\sigma_{\max}(\mathbf G_0)^2\right].
\]
This proves both matrix bounds and $\kappa_2(\mathbf K)\le(b_q/a_q)[\sigma_{\max}(\mathbf G_0)/\sigma_{\min}(\mathbf G_0)]^2$; uniform conditioning across resolutions therefore holds whenever $\kappa_2(\mathbf G_0)$ remains uniformly bounded.

For an explicit counterexample without a uniform downstream lower bound, take one scalar output and channel at two adjacent one-dimensional cubic knots, $\alpha_{\mathrm P}=1$, and the smooth bounded modulation $g_\varepsilon(\eta)=\varepsilon+(1-\varepsilon)[1-\cos(\pi\eta/h)]/2$, $0\le\varepsilon<1$. It can be realized by $\bm y=g_\varepsilon(\eta)\bm f^{(p)}$. At $\eta=0,h$, the downstream factors are $\varepsilon,1$, and
\[
\mathbf S=\begin{pmatrix}1/2&2/9\\2/9&1/2\end{pmatrix},
\qquad
\mathbf K_\varepsilon
=\begin{pmatrix}\varepsilon^2/2&2\varepsilon/9\\
2\varepsilon/9&1/2\end{pmatrix}.
\]
For $0<\varepsilon<1$, both downstream factors are full row rank, but the unequal diagonal entries break Toeplitz structure. The coordinate Rayleigh quotients imply $\lambda_{\min}\le\varepsilon^2/2$ and $\lambda_{\max}\ge1/2$, so $\kappa_2(\mathbf K_\varepsilon)\ge\varepsilon^{-2}$. At $\varepsilon=0$ the first row and column vanish. A second coordinate fixed at a cubic knot multiplies this matrix by $1/2$, giving the same counterexample for a two-dimensional plane. Spatial variation alone does not force singularity; the missing quantitative lower bound is the issue.

\subsection{Direct versus Indirect Curvature on Bilinear and Cubic Grids}
\label{sec:app_ntk_vanish}
Fix a plane and abbreviate $s_m=(a_m\xi_{i_m}+c_m)/h_{p,m}-j_m$. Since $i_1\ne i_2$, its tensor-product basis satisfies
\begin{align*}
\beta_{p,j}&=B_q(s_1)B_q(s_2),\\
\partial_{\xi_{i_m}}\beta_{p,j}
&=\frac{a_m}{h_{p,m}}B_q'(s_m)B_q(s_{3-m}),\\
\partial_{\xi_{i_m}}^2\beta_{p,j}
&=\left(\frac{a_m}{h_{p,m}}\right)^2B_q''(s_m)B_q(s_{3-m}),\\
\Delta\beta_{p,j}
&=\sum_{\substack{m=1,2\\i_m\in\mathcal I}}
\left(\frac{a_m}{h_{p,m}}\right)^2B_q''(s_m)B_q(s_{3-m}).
\end{align*}
Derivatives along unused axes vanish. Finite replicated or periodic basis sums obey the same formulas term by term. The affine map has zero second derivative, so no additional coordinate-curvature term appears.

For output component $\ell=1,\ldots,d_{\mathrm{out}}$ and feature indices $i,j=1,\ldots,F$, the ordinary chain rule gives
\begin{align*}
\partial_a\mathcal D_{\psi,\ell}(\bm f)
&=\sum_i\mathcal D_{\psi,\ell,i}(\bm f)\,\partial_a f_i,\\
\partial_{aa}\mathcal D_{\psi,\ell}(\bm f)
&=\sum_i\mathcal D_{\psi,\ell,i}(\bm f)\,\partial_{aa}f_i
+\sum_{i,j}\mathcal D_{\psi,\ell,ij}(\bm f)\,
\partial_a f_i\,\partial_a f_j .
\end{align*}
Summing over $a\in\mathcal I$ proves Eq.~\eqref{eq:laplacian_chain}; $C^2$ regularity suffices for this step. For one fusion path write $\bm u=\bm f^{(p)}$, $\bm v=\bm f^{(\neg p)}$, and $\bm w=\bm u\odot\bm v$. Coordinatewise product differentiation gives
\begin{align*}
\partial_a\bm w&=\bm v\odot\partial_a\bm u+\bm u\odot\partial_a\bm v,\\
\partial_{aa}\bm w&=\bm v\odot\partial_{aa}\bm u
+\bm u\odot\partial_{aa}\bm v
+2\partial_a\bm u\odot\partial_a\bm v,\\
\Delta\bm w&=\bm v\odot\Delta\bm u+\bm u\odot\Delta\bm v
+2\sum_{a\in\mathcal I}\partial_a\bm u\odot\partial_a\bm v .
\end{align*}
If the coordinate sets are disjoint, one derivative in each cross product is zero. With shared axes the cross products generally remain. If all bilinear factors in a product use pairwise disjoint coordinate sets, each factor and the whole product have zero interior pure second derivatives; shared axes do not have this property.

For exact parameter differentiation, first treat this path as the decoder input, $\bm f=\bm w$; concatenated paths are handled by embedding each variation into its input block and summing. Define $\delta=\partial/\partial P^{(p)}_{c,j}$ and abbreviate $\beta=\beta_{p,j}$. Since $\bm v$ is independent of this plane, $\delta\bm u=\bm e_c\beta$ and $\delta\bm v=0$, so
\begin{align*}
\delta\bm f&=\bm e_c v_c\beta,\\
\partial_a\delta\bm f&=\bm e_c(v_c\partial_a\beta+\beta\partial_a v_c),\\
\Delta\delta\bm f&=\bm e_c\left(
v_c\Delta\beta+\beta\Delta v_c
+2\sum_{a\in\mathcal I}\partial_a v_c\,\partial_a\beta\right).
\end{align*}
With $\mathbf J_{\mathcal D}$, $\mathbf H_{\mathcal D}$, and $\mathbf T_{\mathcal D}$ denoting the first, second, and third decoder derivatives evaluated at $\bm f$, differentiating the complete output Laplacian gives
\begin{align*}
\delta[\Delta\mathcal D_\psi(\bm f)]
={}&\mathbf J_{\mathcal D}\Delta\delta\bm f
+\mathbf H_{\mathcal D}[\delta\bm f,\Delta\bm f]\\
&+\sum_{a\in\mathcal I}\left(
\mathbf T_{\mathcal D}[\delta\bm f,\partial_a\bm f,\partial_a\bm f]
+2\mathbf H_{\mathcal D}[\partial_a\delta\bm f,\partial_a\bm f]\right),\\
\mathbf J_{\mathcal D}\Delta\delta\bm f
={}&\underbrace{\mathbf J_{\mathcal D}\bm e_c v_c\Delta\beta}
_{\mathbf G^{(p)}_{:,c}\Delta\beta}
+\mathbf J_{\mathcal D}\bm e_c\beta\Delta v_c
+2\mathbf J_{\mathcal D}\bm e_c
\sum_{a\in\mathcal I}\partial_a v_c\,\partial_a\beta .
\end{align*}
The first underbraced term is the within-plane direct contribution. The next term differentiates the complementary-factor curvature, and the last term comes from shared-axis products. The Hessian and third-derivative terms account exactly for the parameter dependence of the decoder derivatives; this is why $C^3$ was assumed. For several fusion paths, their direct contributions sum into the total $\mathbf G^{(p)}_{:,c}\Delta\beta_{p,j}$ before forming a Gram. An unfused plane is recovered by taking $\bm v=\bm1$.

At sample points $\bm\xi_1,\ldots,\bm\xi_N$, define the matrix $\mathbf A$ with row index $(n,\ell)$ and column index $(p,c,j)$ by
\[
A_{(n,\ell),(p,c,j)}
=\sqrt{\alpha_{\mathrm P}}\,
G^{(p)}_{\ell,c}(\bm\xi_n)\Delta\beta_{p,j}(\bm\eta^{(p)}(\bm\xi_n)).
\]
Summing the column outer products gives Eq.~\eqref{eq:ntk_plane_rr} and the assembled identity $\mathbf K_{\mathrm{plane},rr}^{\mathrm{direct}}=\mathbf A\mathbf A^\top$. For $q=1$, the explicit hat formula has $B_1''=0$ off the knots; distributionally, $B_1''=\delta_{-1}-2\delta_0+\delta_1$. Thus every interior row of $\mathbf A$ on open cells avoiding projected knots is zero. For $q=3$, the piecewise formula for $B_3''$ is continuous, as are $\mathbf G^{(p)}$ and the composed basis derivatives, so the kernel is continuous.

Finally, because the full plane-parameter Jacobian of $\Delta\mathcal D_\psi(\bm f)$ sums the direct contribution and the complementary, shared-axis, and decoder-Hessian derivatives above, the block $\mathbf K_{\mathrm{plane},rr}^{\mathrm{direct}}$ isolates the Gram of the direct term, whose PSD property follows from
\[
\bm z^\top\mathbf K_{\mathrm{plane},rr}^{\mathrm{direct}}\bm z
=\|\mathbf A^\top\bm z\|_2^2\ge0
\qquad(\bm z\in\mathbb R^{Nd_{\mathrm{out}}}).
\]

\FloatBarrier
\bibliographystyle{elsarticle-num}
\bibliography{references_jcp}

\end{document}